\documentclass[11pt]{article}
\usepackage[dvipsnames]{xcolor}
\usepackage{framed}
\definecolor{shadecolor}{rgb}{0.9,0.9,0.9}
\usepackage{mathtools}
\usepackage{amsmath}
\usepackage[shortlabels]{enumitem}

\usepackage{graphicx,latexsym,amssymb,verbatim}

\usepackage{amsfonts}       
\usepackage{nicefrac}       

\usepackage{bbm}

\usepackage{float}
\usepackage{tikz}
\usetikzlibrary{chains}
\usetikzlibrary{fit}
\usetikzlibrary{arrows,decorations.pathmorphing}

\usetikzlibrary{shapes.symbols,patterns} 
\usepackage{pgfplots}

\usepackage[strict]{changepage}

\usepackage[marginal]{footmisc}
\usepackage{url}
\usepackage{theorem}

\theoremstyle{plain}
\newtheorem{proposition}{Proposition}
\newtheorem{lemma}{Lemma}
\newtheorem{theorem}{Theorem}
\newtheorem{corollary}{Corollary}

\theorembodyfont{\upshape}
\newtheorem{definition}{Definition}

\def\squareforqed{\hbox{\rlap{$\sqcap$}$\sqcup$}}
\def\qed{\ifmmode\squareforqed\else{\unskip\nobreak\hfil
\penalty50\hskip1em\null\nobreak\hfil\squareforqed
\parfillskip=0pt\finalhyphendemerits=0\endgraf}\fi}
\def\endenv{\ifmmode\;\else{\unskip\nobreak\hfil
\penalty50\hskip1em\null\nobreak\hfil\;
\parfillskip=0pt\finalhyphendemerits=0\endgraf}\fi}

\newenvironment{proof}[1][Proof]{\noindent \textbf{{#1} }}{\hfill $\blacksquare$}

\newcounter{remark}

\newtheorem{example}{Example}

\RequirePackage[framemethod=default]{mdframed}
\newmdenv[skipabove=7pt,
skipbelow=7pt,
backgroundcolor=darkblue!15,
innerleftmargin=5pt,
innerrightmargin=5pt,
innertopmargin=5pt,
leftmargin=0cm,
rummaging=0cm,
innerbottommargin=5pt,
linewidth=1pt]{tBox}

\newmdenv[skipabove=7pt,
skipbelow=7pt,
backgroundcolor=red!15,
innerleftmargin=5pt,
innerrightmargin=5pt,
innertopmargin=5pt,
leftmargin=0cm,
rightmargin=0cm,
innerbottommargin=5pt,
linewidth=1pt]{rBox}

\newmdenv[skipabove=7pt,
skipbelow=7pt,
backgroundcolor=blue2!25,
innerleftmargin=5pt,
innerrightmargin=5pt,
innertopmargin=5pt,
leftmargin=0cm,
rightmargin=0cm,
innerbottommargin=5pt,
linewidth=1pt]{dBox}
\newmdenv[skipabove=7pt,
skipbelow=7pt,
backgroundcolor=darkkblue!15,
innerleftmargin=5pt,
innerrightmargin=5pt,
innertopmargin=5pt,
leftmargin=0cm,
rightmargin=0cm,
innerbottommargin=5pt,
linewidth=1pt]{sBox}
\definecolor{darkblue}{RGB}{0,76,156}
\definecolor{darkkblue}{RGB}{0,0,153}
\definecolor{blue2}{RGB}{102,178,255}
\definecolor{darkred}{RGB}{195,0,0}

\newcommand{\nc}{\newcommand}
\nc{\rnc}{\renewcommand}
\nc{\lbar}[1]{\overline{#1}}
\nc{\bra}[1]{\langle#1|}
\nc{\ket}[1]{|#1\rangle}
\nc{\ketbra}[2]{|#1\rangle\!\langle#2|}
\nc{\braket}[2]{\langle#1|#2\rangle}

\nc{\proj}[1]{| #1\rangle\!\langle #1 |}
\nc{\avg}[1]{\langle#1\rangle}
\nc{\rank}{\operatorname{Rank}}
\nc{\smfrac}[2]{\mbox{$\frac{#1}{#2}$}}
\nc{\tr}{\operatorname{Tr}}
\nc{\ox}{\otimes}
\nc{\dg}{\dagger}
\nc{\dn}{\downarrow}
\nc{\cA}{{\cal A}}
\nc{\cB}{{\cal B}}
\nc{\cC}{{\cal C}}
\nc{\cD}{{\cal D}}
\nc{\cE}{{\cal E}}
\nc{\cF}{{\cal F}}
\nc{\cG}{{\cal G}}
\nc{\cH}{{\cal H}}
\nc{\cI}{{\cal I}}
\nc{\cJ}{{\cal J}}
\nc{\cK}{{\cal K}}
\nc{\cL}{{\cal L}}
\nc{\cM}{{\cal M}}
\nc{\cN}{{\cal N}}
\nc{\cO}{{\cal O}}
\nc{\cP}{{\cal P}}
\nc{\cQ}{{\cal Q}}
\nc{\cR}{{\cal R}}
\nc{\cS}{{\cal S}}
\nc{\cT}{{\cal T}}
\nc{\cU}{{\cal U}}
\nc{\cV}{{\cal V}}
\nc{\cX}{{\cal X}}
\nc{\cY}{{\cal Y}}
\nc{\cZ}{{\cal Z}}
\nc{\cW}{{\cal W}}
\nc{\ip}{{\mathit{p}}}
\nc{\iq}{{\mathit{q}}}
\nc{\csupp}{{\operatorname{csupp}}}
\nc{\qsupp}{{\operatorname{qsupp}}}
\nc{\var}{{\operatorname{var}}}
\nc{\rar}{\rightarrow}
\nc{\lrar}{\longrightarrow}
\nc{\polylog}{{\operatorname{polylog}}}
\nc{\wt}{{\operatorname{wt}}}
\nc{\av}[1]{{\left\langle {#1} \right\rangle}}
\nc{\supp}{{\operatorname{supp}}}

\nc{\argmin}{{\operatorname{argmin}}}

\nc{\RR}{{{\mathbb R}}}
\nc{\CC}{{{\mathbb C}}}
\nc{\FF}{{{\mathbb F}}}
\nc{\NN}{{{\mathbb N}}}
\nc{\ZZ}{{{\mathbb Z}}}
\nc{\PP}{{{\mathbb P}}}
\nc{\QQ}{{{\mathbb Q}}}
\nc{\UU}{{{\mathbb U}}}
\nc{\EE}{{{\mathbb E}}}
\nc{\id}{{\operatorname{id}}}

\nc{\CHSH}{{\operatorname{CHSH}}}

\nc{\be}{\begin{equation}}
\nc{\ee}{{\end{equation}}}
\nc{\bea}{\begin{eqnarray}}
\nc{\eea}{\end{eqnarray}}
\nc{\rU}{\mbox{U}}

\nc{\ob}[1]{#1}

\nc{\SEP}{{\text{\rm SEP}}}
\nc{\NS}{{\text{\rm NS}}}
\nc{\LOCC}{{\text{\rm LOCC}}}
\nc{\PPT}{{\text{\rm PPT}}}
\nc{\EXT}{{\text{\rm EXT}}}
\nc{\Sym}{{\operatorname{Sym}}}

\nc{\ERLO}{{E_{\text{r,LO}}}}
\nc{\ERLOCC}{{E_{\text{r,LOCC}}}}
\nc{\ERPPT}{{E_{\text{r,PPT}}}}
\nc{\ERLOCCinfty}{{E^{\infty}_{\text{r,LOCC}}}}
\nc{\Aram}{{\operatorname{\sf A}}}

\newcommand{\CPTP}{\text{\rm CPTP}}

\makeatletter
\def\grd@save@target#1{%
  \def\grd@target{#1}}
\def\grd@save@start#1{%
  \def\grd@start{#1}}
\tikzset{
  grid with coordinates/.style={
    to path={%
      \pgfextra{%
        \edef\grd@@target{(\tikztotarget)}%
        \tikz@scan@one@point\grd@save@target\grd@@target\relax
        \edef\grd@@start{(\tikztostart)}%
        \tikz@scan@one@point\grd@save@start\grd@@start\relax
        \draw[minor help lines,magenta] (\tikztostart) grid (\tikztotarget);
        \draw[major help lines] (\tikztostart) grid (\tikztotarget);
        \grd@start
        \pgfmathsetmacro{\grd@xa}{\the\pgf@x/1cm}
        \pgfmathsetmacro{\grd@ya}{\the\pgf@y/1cm}
        \grd@target
        \pgfmathsetmacro{\grd@xb}{\the\pgf@x/1cm}
        \pgfmathsetmacro{\grd@yb}{\the\pgf@y/1cm}
        \pgfmathsetmacro{\grd@xc}{\grd@xa + \pgfkeysvalueof{/tikz/grid with coordinates/major step}}
        \pgfmathsetmacro{\grd@yc}{\grd@ya + \pgfkeysvalueof{/tikz/grid with coordinates/major step}}
        \foreach \x in {\grd@xa,\grd@xc,...,\grd@xb}
        \node[anchor=north] at (\x,\grd@ya) {\pgfmathprintnumber{\x}};
        \foreach \y in {\grd@ya,\grd@yc,...,\grd@yb}
        \node[anchor=east] at (\grd@xa,\y) {\pgfmathprintnumber{\y}};
      }
    }
  },
  minor help lines/.style={
    help lines,
    step=\pgfkeysvalueof{/tikz/grid with coordinates/minor step}
  },
  major help lines/.style={
    help lines,
    line width=\pgfkeysvalueof{/tikz/grid with coordinates/major line width},
    step=\pgfkeysvalueof{/tikz/grid with coordinates/major step}
  },
  grid with coordinates/.cd,
  minor step/.initial=.2,
  major step/.initial=1,
  major line width/.initial=2pt,
}
\makeatother

\usepackage{thmtools}
\usepackage{thm-restate}
\usepackage{etoolbox}
\makeatletter
\def\problem@s{}
\newcounter{problems@cnt}

\newcommand{\allproblems}{\problem@s}
\makeatother

\usepackage{array,multirow,bm,times,tcolorbox,relsize,booktabs,mathrsfs}
\usepackage[utf8]{inputenc}
\usepackage[T1]{fontenc}
\usepackage{microtype}
\usepackage{qcircuit}
\usepackage{authblk} 
\usepackage[paperwidth=199.8mm,paperheight=297mm,centering,hmargin=20mm,vmargin=2cm]{geometry}
\usepackage[ruled, vlined, linesnumbered]{algorithm2e}
\usepackage{pifont} 
\usepackage{optidef} 
\usepackage[caption=false]{subfig} 

\definecolor{colortwo}{rgb}{0.4,0.77,0.17}
\definecolor{colorthree}{rgb}{0.01,0.51,0.93}

\pgfplotsset{compat=1.18}

\newcommand{\op}{\operatorname}
\nc{\EPPT}{E_{\op{PPT}}}

\newcommand{\density}[1]{\op{D} \left( #1 \right)}

\nc\bmu{{ \mathbf{u} }}
\nc\bmv{{ \mathbf{v} }}
\nc\bmp{{ \mathbf{p} }}
\nc\bmq{{ \mathbf{q} }}
\nc\bmone{{ \mathbf{1} }}
\allowdisplaybreaks

\usepackage{hyperref}
\hypersetup{
  colorlinks=true,
  citecolor=blue,
  linkcolor=blue,
  filecolor=blue,
  urlcolor=blue,
  breaklinks=true,
  pdftitle={Conjugate-channel discrimination and one-shot manipulation of dynamical imaginarity},
  pdfauthor={Yu Luo, Mingfei Ye, Chen-Ming Bai, Xiangzhen Zhou},
  pdfsubject={One-shot dynamical imaginarity and conjugate-channel discrimination}
}
\usepackage{cleveref}

\newcommand{\RO}{\mathrm{RO}}
\newcommand{\RPO}{\mathrm{RPO}}
\newcommand{\RSC}{\mathrm{RSC}}
\newcommand{\CCSC}{\mathrm{CCSC}}
\newcommand{\CCSCCPTP}{\mathrm{CCSC}_{\mathrm{CPTP}}}
\newcommand{\MRSC}{\mathrm{MRSC}}
\newcommand{\opid}{\mathbf{I}}
\newcommand{\dd}{d_{\diamond}}
\newcommand{\chan}[1]{\mathcal{#1}}
\newcommand{\conj}[1]{\overline{#1}}

\begin{document}
\title{Conjugate-channel discrimination and one-shot manipulation of dynamical imaginarity}
\author[1]{Yu Luo\thanks{\href{mailto:penroseluoyu@gmail.com}{penroseluoyu@gmail.com}}}
\affil[1]{\small School of Artificial Intelligence and Computer Science,
Shaanxi Normal University, Xi'an, 710062, China}
\author[2]{Mingfei Ye\thanks{\href{mailto:yemingfei1223@163.com}{yemingfei1223@163.com}}}
\author[3]{Chen-Ming Bai\thanks{\href{mailto:baichm@stdu.edu.cn}{baichm@stdu.edu.cn}}}
\author[4,5]{Xiangzhen Zhou}
\affil[2]{\small School of Mathematics and Statistics, Ankang University,
Ankang, 725000, China}
\affil[3]{\small Department of Mathematics and Physics, Shijiazhuang
Tiedao University, Shijiazhuang, 050043, China}
\affil[4]{\small Arclight Quantum Computing Inc., Beijing, China}
\affil[5]{\small College of Artificial Intelligence, Nanjing Tech University,
No.~30 Puzhu South Road, Pukou District, Nanjing 211800, China}
\date{\today}

\maketitle

\begin{abstract}
We investigate the extent to which discrimination between a quantum channel
and its complex conjugate characterizes one-shot resource conversion in the
resource theory of dynamical imaginarity. We establish that the optimal
deterministic distillation strength under real superchannels and maximal
real-channel-preserving superchannels equals the diamond-distance
distinguishability between a channel and its conjugate. Although these two
classes of superchannels are generally distinct, they induce identical
reachable sets from a standard reference channel of arbitrary strength. The
full biased discrimination profile determines both the optimal distillation
strength and the exact dilution cost, and provides operational lower bounds on
approximate dilution. We derive two-sided bounds on the optimal dilution error
and the corresponding smoothed cost, and prove that the upper bounds are
worst-case tight when the two exact resource strengths are specified. For
qubit phase rotations, we obtain an exact geometric characterization of the
optimal synthesis error through an ellipse-projection problem, demonstrating
that simple attenuation of the conjugation-odd component can be strictly
suboptimal. Nevertheless, even the full discrimination profile fails to
characterize general resource conversion. We construct a parameterized family
of entanglement-breaking channels of identical input and output dimensions
that have identical discrimination profiles at every prior but strictly
different optimal dilution errors and smoothed costs. These channels exhibit a
strict one-way free conversion order. Our results establish the operational
power of conjugate-channel discrimination while identifying its fundamental
limitations in characterizing dynamical resource conversion.
\end{abstract}

\section{Introduction}
\label{sec:intro}

Quantum resource theories characterize which physical transformations
are enabled by a resource~\cite{Chitambar2019}. For a quantum channel,
unlike a state, the transformation must be valid on arbitrary inputs,
including those entangled with an auxiliary system. This requirement
is central to dynamical resource theories and channel comparison
~\cite{Gour2019,Jencova2021general,SaxenaChitambarGour}.
Here we study dynamical imaginarity and ask: to what extent does
optimized discrimination between a channel and its complex conjugate
characterize its one-shot resource conversion capabilities?
In particular, can discrimination at every prior determine the cost
of simulating the channel?

Static imaginarity theory studies state transformations under real
operations in fixed bases
~\cite{HickeyGour,WuStatic,WuStateConversion,KondraDattaStreltsov}.
Channel-level studies quantify generation and detection capabilities
~\cite{ZhangLuoLi,WuOperations}, Choi-based resources
~\cite{ChenLei,FuDongLi,Zanoni2024choi}, and channel divergences
~\cite{TianSun}. Coherence and imaginarity have also been studied as
resources in Shor's algorithm~\cite{Ahnefeld2022,YeShorImaginarity}.
Our task is to simulate the entire target channel, rather than quantify
its ability to generate a state resource or contribute to a particular
algorithm.

Tian and Sun~\cite{TianSun} introduced optimized and Choi-based
conjugate-channel trace-norm measures and their equal-prior
discrimination interpretations. Wu \emph{et al.}~\cite{WuDynamic}
established exact reference distillation under an additional
normalized Choi-space CPTP constraint and exact dilution under both
that model and full real superchannels. Building on these results,
we examine how the choice of free superchannels affects reference
conversion, and how far exact discrimination criteria extend to
approximate synthesis.

We compare physical real superchannels (\(\RSC\)), realized by real
pre- and postprocessing with finite memory, with the larger class
preserving real channels on an isolated slot (\(\MRSC\)), and with
the Choi-CPTP real subclass. The standard reference is
\(\chan F_t=p_t\chan F+q_t\conj{\chan F}\), with
\(p_t=(1+t)/2\), \(q_t=(1-t)/2\), and \(t\in[0,1]\).
Here \(F=SH\), with \(S=\operatorname{diag}(1,i)\) and Hadamard
\(H\), so our reference is equivalent to that of Ref.~\cite{WuDynamic}
by real Hadamard precomposition. Reference conversions use one source
invocation and simulation errors are measured in half the diamond norm.

\paragraph{Exact conversion and discrimination.}
For a channel \(\chan N\), define its biased conjugate-discrimination
profile by
\[
 f_{\chan N}(x)=\tfrac12\|(1+x)\chan N
                -(1-x)\conj{\chan N}\|_\diamond,
 \qquad 0\leq x\leq1.
\]
The optimal unrestricted discrimination success probability at prior
bias \(x\) is \((1+f_{\chan N}(x))/2\), whereas guessing the more
likely hypothesis without a channel invocation succeeds with
probability \((1+x)/2\). We show that two features of this profile
have exact resource-conversion interpretations:
\[
 \begin{aligned}
 \delta(\chan N)&=f_{\chan N}(0),\\
 c(\chan N)&=\min\{x\in[0,1]:f_{\chan N}(x)=x\}.
 \end{aligned}
\]
These are the largest deterministically extractable reference strength
and the least strength for exact synthesis, respectively, in both classes.
A real flagged probe attains the optimized diamond bias without the
additional Choi-CPTP constraint (Theorem~\ref{thm:dist}); the dilution
result extends the known real-superchannel cone criterion to
\(\MRSC\) (Theorem~\ref{thm:dilution}). The profile is monotonic even
under noncovariant \(\MRSC\), and its pointwise ordering is sufficient
for exact conversion whenever either channel belongs to the reference
family. More generally, Theorem~\ref{thm:disc-conversion} relates optimal
real-superchannel conversion to common-superchannel simulation of
conjugate pairs, in the spirit of quantum statistical comparison and
symmetric distinguishability~\cite{SalzmannSD,WangWildeChannelBoxes}.

\paragraph{Quantitative theory of approximate synthesis.}
The exact strengths can differ, with \(\delta(\chan N)\leq c(\chan N)\).
Let \(e_t(\chan N)\) be the minimum diamond error from \(\chan F_t\)
and \(c_\varepsilon(\chan N)\) the least strength attaining error
at most \(\varepsilon\). For a nonreal channel, writing
\(d=\delta(\chan N)\) and \(c=c(\chan N)\), we establish
\[
 \frac{f_{\chan N}(t)-t}{2}
 \leq e_t(\chan N)\leq\frac{d}{2}(1-t/c)_+,
\]
where \((u)_+=\max\{u,0\}\). The lower bound is the discrimination
advantage over blind guessing. Flagged preparations attain the upper
bounds on error and smoothed cost over all finite-dimensional channel
types at fixed \((d,c)\), although these strengths do not determine
individual-channel performance (Propositions~\ref{prop:dil-bounds} and
\ref{prop:strength-incompleteness}). For qubit phase rotations, we
solve the optimization over arbitrary CPTP approximants by reducing
it to a Euclidean projection onto a filled ellipse, and show that
attenuating only the conjugation-odd component can be strictly
suboptimal (Proposition~\ref{prop:phase-synthesis}).

\paragraph{Limits of the full discrimination profile.}
Binary statistical tests are known to be incomplete for general
quantum statistical comparison~\cite{JencovaBinary,Matsumoto,VanLuijkWilming}.
We identify a quantitative manifestation of this limitation within
the constrained setting of conjugate-channel resource conversion.
For every \(0<d,s<1\), we construct two entanglement-breaking channels
\(\chan A\) and \(\chan B\) of the same type, both with distillation
strength \(d\) and identical profiles at every prior, but
\[
 e_s(\chan A)<e_s(\chan B),\qquad
 c_{\varepsilon_*}(\chan A)<c_{\varepsilon_*}(\chan B)
\]
where \(s\) is the reference strength and
\(\varepsilon_*=(\sqrt{d^2+(1-d^2)s^2}-s)/2\).
Moreover, \(\chan B\) can be converted into \(\chan A\) by \(\RSC\),
whereas the reverse conversion is impossible even under \(\MRSC\)
(Proposition~\ref{prop:profile-incompleteness}). The separation arises
because an input branch that never improves optimized discrimination
can nevertheless determine the uniform simulation error. Thus even
the complete family of optimized biased binary tests cannot
characterize general free channel conversion.

\paragraph{Further operational characterizations.}
The distillation strength also equals the generalized robustness
(Proposition~\ref{prop:robustness}); its diamond-smoothed version is
\((\delta(\chan N)-2\varepsilon)_+\) (Corollary~\ref{cor:smoothed-robustness}),
within the smoothing framework of Ref.~\cite{LuoEpsilon}. We derive
an exact distillation threshold from composite hypothesis testing
(Proposition~\ref{prop:hypothesis}) and a criterion for nonzero-probability
heralded exact distillation (Proposition~\ref{prop:heralded-exact}).
In a separate equal-prior task using real preparations and measurements,
one parallel invocation each of the unknown channel \(\chan N\) and
consumable reference \(\chan C\) yields optimal discrimination bias
\(\delta(\chan N)\delta(\chan C)\) (Theorem~\ref{thm:reference-test}).

Table~\ref{tab:one-shot-models} summarizes the exact reference
conversions in the three operation models. For input dimension
\(d_{\rm in}\), let \(J_{\chan N}\) be the unnormalized Choi operator
and \(j_{\chan N}=J_{\chan N}/d_{\rm in}\). We write
\(d_J=\delta_{\rm Choi}(\chan N)=\|j_{\chan N}-j_{\conj{\chan N}}\|_1/2\).
In the notation of Tian and Sun~\cite{TianSun},
\(d=\mathcal N_{\rm tr}^{\rm TS}(\chan N)/2\) and
\(d_J=\widetilde{\mathcal N}_{\rm tr}^{\rm TS}(\chan N)/2\).
Their minimum unhalved Choi trace-norm distance to real channels,
\(\widetilde{\mathcal M}_{\rm tr}^{\rm TS}(\chan N)\), equals \(d_J\)
by the real midpoint argument. As Appendix~\ref{app:classes} explains,
monotonicity of these Choi quantities under physical real superchannels
requires care: the normalized Choi-space CPTP constraint is additional
to physical causality. Let \(\mathcal C_t\) be the set of target-type
channels whose Choi operators satisfy
\(t(J+\bar J)/2+(J-\bar J)/2\succeq0\).

\begin{table}[htbp]
\centering\small
\renewcommand{\arraystretch}{1.15}
\begin{tabular}{@{}lccc@{}}
\hline
Task & Choi-CPTP real subclass & \(\RSC\) & \(\MRSC\)\\
\hline
Exact distillation from \(\chan N\) & \(d_J\) & \(d\) & \(d\)\\
Exact dilution of \(\chan N\) & \(c\) & \(c\) & \(c\)\\
Reachable set from \(\chan F_t\) & \(\mathcal C_t\) & \(\mathcal C_t\) & \(\mathcal C_t\)\\
\hline
\end{tabular}
\caption{One-shot reference conversions in the three operation models.
Wu \emph{et al.}~\cite{WuDynamic}
established the Choi-CPTP results and the full-\(\RSC\) dilution
criterion. Theorems~\ref{thm:dist} and~\ref{thm:dilution} establish
full-model distillation and the \(\MRSC\) reachable set, respectively.
Example~\ref{ex:choi} exhibits an \(n\)-dimensional unitary family
with \(d=1\) but \(d_J=2\sqrt{n-1}/n\).}
\label{tab:one-shot-models}
\end{table}

Sections~\ref{sec:model}--\ref{sec:discrimination} develop the
free-superchannel framework, exact reference conversions and
operational resource quantifiers. Section~\ref{sec:dilution-bounds}
establishes the approximate theory and the limits of discrimination.
Section~\ref{sec:conclusion} concludes; proofs and computational
details are provided in the appendices.

\section{Real superchannels and conjugate-pair simulation}
\label{sec:model}

A one-slot converter must work on an unknown target input and on any
correlations it has with a reference. The input--output types specify
this task and allow us to compare the same circuit on the two conjugate
insertions.

\subsection{Notation and Choi representation}
\label{sec:notation}

A quantum system \(X\) is described by a finite-dimensional Hilbert space with a fixed orthonormal reference basis. We write \(\mathsf L(X)\) for its operator space, \(\mathsf D(X)\) for its positive semidefinite unit-trace operators, and \(d_X\) for its dimension. The basis of a composite system \(XY\) is the product of the individual reference bases. The bar and superscript \(\mathsf T\) denote entrywise conjugation and transpose in these bases. The identity operator is \(\opid_X\), and the identity channel is \(\id_X\). We use
\(\ket{\pm i}=(\ket0\pm i\ket1)/\sqrt2\) and \(\omega_\pm=\proj{\pm i}\).

In the qubit computational basis,
\(\sigma_x=\ket0\!\bra1+\ket1\!\bra0\),
\(\sigma_y=i\ket1\!\bra0-i\ket0\!\bra1\), and
\(\sigma_z=\proj0-\proj1\). Write \(\ket+=(\ket0+\ket1)/\sqrt2\).
We use \(S_\theta=\operatorname{diag}(1,e^{i\theta})\) for the phase
rotation and \(\chan S_\theta(Z)=S_\theta ZS_\theta^\dagger\) for its
channel. In particular, \(\chan Z(Z')=\sigma_z Z'\sigma_z\) denotes
Pauli-\(Z\) conjugation.

Calligraphic letters denote linear maps. For two quantum systems \(X,Y\), \(\mathsf L(X\to Y)\) is the space of linear maps \(\mathsf L(X)\to\mathsf L(Y)\). Write CP for completely positive and CPTP for completely positive and trace preserving. The CPTP maps form \(\CPTP(X\to Y)\). We write \(\chan N(Z)\) for the action of \(\chan N\) on an operator \(Z\). Its conjugate and its unnormalized Choi operator are
\[
\conj{\chan N}(Z)=\conj{\chan N(\bar Z)},\qquad
J_{\chan N}=\sum_{a,b}\ket a\!\bra b\otimes\chan N(\ket a\!\bra b).
\]
Thus \(J_{\conj{\chan N}}=\conj{J_{\chan N}}\), and \(\chan N\) is a channel exactly when \(J_{\chan N}\succeq0\) and \(\tr_Y J_{\chan N}=\opid_X\).

For supermaps we follow the input--output notation of Ref.~\cite{LuoCoherence}. We distinguish ordinary quantum systems, denoted generically by \(X,Y\), from dynamical systems, which are specified by ordered pairs of input and output systems. In particular, we write \(A=(A_0,A_1)\) and \(B=(B_0,B_1)\), where \(A_0,B_0\) are the input systems and \(A_1,B_1\) are the corresponding output systems. We use \(\mathsf L(A)=\mathsf L(A_0\to A_1)\) and \(\CPTP(A)=\CPTP(A_0\to A_1)\), with the analogous notation for \(B\). For a source channel \(\chan N\in\CPTP(A)\) and a target channel \(\chan M\in\CPTP(B)\), their unnormalized Choi operators satisfy
\[
J_{\chan N}\in\mathsf L(A_0A_1),\qquad
J_{\chan M}\in\mathsf L(B_0B_1),\qquad
\tr_{A_1}J_{\chan N}=\opid_{A_0},\qquad
\tr_{B_1}J_{\chan M}=\opid_{B_0}.
\]
More generally, the Choi isomorphism sends each linear map \(\chan N\in\mathsf L(A)\) to an operator in \(\mathsf L(A_0A_1)\). Thus \(\mathsf L(A)\) denotes a space of maps, whereas \(\mathsf L(A_0A_1)\) denotes a space of operators. The space of linear supermaps \(\mathsf L(A)\to\mathsf L(B)\) is denoted by \(\mathsf L(A\to B)\), with deterministic superchannels \(\mathsf{SC}(A\to B)\). For a supermap \(\Theta_{A\to B}\), square brackets denote its action \(\Theta_{A\to B}[\chan N_A]\). A deterministic superchannel has the realization~\cite{Chiribella,LuoCoherence}
\begin{equation}
\chan M_{B_0\to B_1}
=\Theta_{A\to B}[\chan N_{A_0\to A_1}]
=\chan Q_{A_1 E\to B_1}
 \circ(\chan N_{A_0\to A_1}\otimes\id_E)
 \circ\chan P_{B_0\to A_0 E}.
\label{eq:superchannel}
\end{equation}
The preprocessing \(\chan P\in\CPTP(B_0\to A_0E)\) sends \(A_0\) to the inserted channel and stores \(E\). The postprocessing \(\chan Q\in\CPTP(A_1E\to B_1)\) receives \(A_1\) and the memory. We suppress system subscripts when the types are clear. Although a superchannel takes channels to channels, Eq.~\eqref{eq:superchannel} defines its action on the full space \(\mathsf L(A)\). Its induced CP map on Choi operators is denoted by \(\widehat\Theta\), so that \(\widehat\Theta(J_{\chan N})=J_{\Theta[\chan N]}\). We write \(\mathrm{Id}_C\) for the identity supermap on \(\mathsf L(C)\).

For an operator \(K\), let \(\|K\|_1=\tr\sqrt{K^\dagger K}\) and let
\(\|K\|_\infty\) be its largest singular value. For a real scalar \(x\),
\(x_+=\max\{x,0\}\). For Hermitian \(K\), \(K_+\) keeps the positive
eigenvalues and sets the rest to zero. Its support
\(\operatorname{supp}K\) is \((\ker K)^\perp\). We write \(P_{\mathcal S}\)
for the orthogonal projector onto a subspace \(\mathcal S\). For \(K\succeq0\), its
Moore--Penrose pseudoinverse \(K^+\) inverts it on its support and
vanishes on its kernel.

For a linear map \(\chan L\in\mathsf L(A)\), the diamond norm is
\begin{equation}
 \|\chan L\|_\diamond
 :=\max_{0\ne Z\in\mathsf L(RA_0)}
   \frac{\|(\id_R\otimes\chan L)(Z)\|_1}{\|Z\|_1},
 \qquad d_R=d_{A_0}.
\label{eq:diamond-norm-definition}
\end{equation}
Here \(\id_R\) acts on an untouched reference. For
Hermiticity-preserving \(\chan L\), the same value is attained on a
normalized pure joint input~\cite{watrous2018}. Appendix~\ref{app:diamond}
gives the SDP used below.

For channels of the same type, define
\[
\dd(\chan N,\chan M)=\tfrac12\|\chan N-\chan M\|_\diamond,\qquad
\delta(\chan N)=\dd(\chan N,\conj{\chan N}).
\]
Throughout, the terms diamond distance and diamond error refer to
\(\dd\), including the factor \(1/2\); diamond norm refers to the
unhalved norm \(\|\cdot\|_\diamond\). For states, trace distance means
\(\tfrac12\|\rho-\sigma\|_1\).
For \(j_{\chan N}=J_{\chan N}/d_{A_0}\), the normalized Choi-space
action is
\(\mathcal E_\Theta=(d_{A_0}/d_{B_0})\widehat\Theta\), so
\(j_{\Theta[\chan N]}=\mathcal E_\Theta(j_{\chan N})\).
The Choi-CPTP condition means that \(\mathcal E_\Theta\) is CPTP on
the entire operator space. Complete positivity is automatic for a
deterministic superchannel; trace preservation on that full space is
the additional condition. Physical causality alone ensures unit trace
on normalized channel Choi operators. In this work, the Choi-CPTP
real subclass means those \(\Theta\in\RSC\) satisfying this additional
condition.
In particular, the normalized Choi strength used in the introduction is
\(\delta_{\rm Choi}(\chan N)=\tfrac12\|j_{\chan N}
-j_{\conj{\chan N}}\|_1\).

For states \(\rho,\sigma\), use the squared Uhlmann fidelity
\[
 F(\rho,\sigma):=\|\sqrt{\rho}\sqrt{\sigma}\|_1^2.
\]
The arguments distinguish the state fidelity from the gate operator
\(F\) in Sec.~\ref{sec:distillation}. For channels
\(\chan N,\chan M\in\CPTP(A)\) of the same type, define
\begin{equation}
 F_{\min}(\chan N,\chan M)
 :=\min_{\substack{\psi_{RA_0}\in\mathsf D(RA_0)\\
                   \psi_{RA_0}\ {\rm pure}}}
 F\!\left((\id_R\otimes\chan N)(\psi_{RA_0}),
          (\id_R\otimes\chan M)(\psi_{RA_0})\right).
\label{eq:worst-case-channel-fidelity}
\end{equation}
Both channels act on the same normalized pure-state density operator
\(\psi_{RA_0}\). By Schmidt decomposition the reference can be taken
to have \(d_R=d_{A_0}\), and compactness gives a minimum.
The worst-case infidelity is \(1-F_{\min}\).

\subsection{Real states and channels}
\label{sec:static}
Real states satisfy \(\rho=\bar\rho\). A channel belongs to \(\RO\)
when it has real Kraus operators, equivalently a real Choi operator
or complete real preservation~\cite{HickeyGour}.
We write \(\RPO(X\to Y)\) for channels that send every real state of \(X\) to a real state of \(Y\). We use real Kraus operators for each outcome map of a real instrument
~\cite{WuStatic,WuStateConversion,KondraDattaStreltsov}.
Proposition~\ref{prop:static-selective} gives the distinct isolated
criterion for a single-Kraus outcome~\cite{HickeyGour}.
Write \(\chan R_\rho\) for the trivial-input preparation of \(\rho\).

\subsection{Dynamical free channels and superchannels}
\label{sec:imag-disc}

At the channel level the free set is
\(\widehat{\mathfrak F}(A)=\RO(A_0\to A_1)\).
For \(\chan N\in\CPTP(A)\) use the conjugation-even and
conjugation-odd slot maps
\begin{equation}
 \chan N_{\mathrm r}=(\chan N+\conj{\chan N})/2,\qquad
 \chan N_{\mathrm i}=(\chan N-\conj{\chan N})/2.
\label{eq:channel-conjugation-decomposition}
\end{equation}
Their Choi operators are \(X_{\chan N}=(J_{\chan N}+\bar J_{\chan N})/2\)
and \(Y_{\chan N}=(J_{\chan N}-\bar J_{\chan N})/2\).
The odd part retains the imaginary factor, so \(\chan N_{\mathrm i}\)
is Hermiticity preserving and
\(\overline{\chan N_{\mathrm i}}=-\chan N_{\mathrm i}\).
On channels, put \(\Pi_A[\chan N]=\chan N_{\mathrm r}\).
Its complex-linear extension to all slots is
\(J_{\Pi_A[\chan L]}=(J_{\chan L}+J_{\chan L}^{\mathsf T})/2\) for
\(\chan L\in\mathsf L(A)\). The fixed channels are the real ones.

Conjugation covariance plays the role that dephasing covariance
plays in dynamical coherence~\cite{SaxenaChitambarGour}.

\begin{description}
\item[\(\MRSC(A\to B)\)] A maximally real-preserving superchannel (MRSC) maps each \(\chan N\in\widehat{\mathfrak F}(A)\) into \(\widehat{\mathfrak F}(B)\). This is the single-slot counterpart of \(\RPO\).
\item[\(\CCSC(A\to B)\)] A conjugation-covariant superchannel (CCSC) satisfies
\begin{equation}
\Pi_B\circ\Theta_{A\to B}=\Theta_{A\to B}\circ\Pi_A
\qquad\text{on } \mathsf L(A).
\label{eq:imag-disc}
\end{equation}
\item[\(\RSC(A\to B)\)] A real superchannel (RSC) admits Eq.~\eqref{eq:superchannel} with \(\chan P\in\RO(B_0\to A_0E)\) and \(\chan Q\in\RO(A_1E\to B_1)\).
\end{description}

Chen and Lei use the condition that real channels are sent to real
channels~\cite{ChenLei}. We use this preservation
condition for \(\MRSC\) within the deterministic superchannel model of
Eq.~\eqref{eq:superchannel}. The condition alone does not specify a
trace-preserving extension on normalized Choi operators.
In Wu \emph{et al.}~\cite{WuDynamic} such trace
preservation imposes a further constraint on the preprocessing.
Their covariance condition applies to all CP insertions, including
trace-decreasing branches~\cite{WuDynamic}.

Unless stated otherwise, \(\mathsf O\in\{\RSC,\MRSC\}\) denotes a
free-superchannel class with source and target types fixed by the
conversion under consideration. We write
\(\chan N\xrightarrow{\mathsf O}\chan M\) for exact conversion by a
superchannel in this class, and \(\simeq_{\mathsf O}\) for mutual
exact conversion. The Choi-CPTP real subclass is an additional
restriction of \(\RSC\), not another name for \(\CCSCCPTP\).

A superchannel is completely real-preserving if its extension
\(\Theta\otimes\mathrm{Id}_C\) preserves real channels on each joint
type \(AC\), for every spectator \(C=(C_0,C_1)\). Conjugation and
\(\Pi_{AC}\) use the product basis of all joint wires. The conjugate
superchannel is \(\conj{\Theta}[\chan N]=\overline{\Theta[\conj{\chan N}]}\).

There are several ways to test whether a deterministic superchannel
has a real implementation. Real pre- and postprocessing specify a
physical circuit. Complete preservation tests the circuit beside an
untouched spectator, while a real induced Choi operator and full-slot
covariance describe its action on the linear slot space. The equivalence
of real circuits and full-slot covariance follows the formulation of
Wu \emph{et al.}~\cite{WuDynamic}; the complete
preservation test connects it to the resource-preservation picture.

\begin{proposition}[Real implementation and conjugation covariance]
\label{prop:classes}
For each \(A\to B\), the following conditions on a deterministic superchannel are equivalent:
\begin{enumerate}
\item \(\Theta\in\RSC(A\to B)\).
\item \(\Theta\) is completely real-preserving.
\item The Choi operator of \(\widehat\Theta\) is real.
\item \(\Theta\in\CCSC(A\to B)\), or equivalently \(\Theta=\conj{\Theta}\) on \(\mathsf L(A)\).
\end{enumerate}
Consequently, \(\RSC(A\to B)=\CCSC(A\to B)\subseteq\MRSC(A\to B)\), with strict inclusion for some types.
\end{proposition}

The proof uses an extended swap channel as a real probe of the whole
superchannel Choi operator. This connects testing with a spectator to
the full-slot covariance condition. Appendix~\ref{app:classes} gives
the proof and the wire permutation explicitly.

Checking covariance on CPTP insertions alone can conceal what the
same circuit does on a trace-decreasing branch. The following circuit
makes the missing information accessible with a spectator flag.

\begin{example}[Covariance on isolated channels can miss a CP branch]
\label{ex:channel-only-covariance}
Use the input qubit of a channel \(\chan N\), with a trivial target input. With equal probabilities prepare \(\proj0\) or \(\proj1\) on the slot input. Discard the slot output and prepare \(\omega_+\) in the first branch and \(\omega_-\) in the second. For each CPTP \(\chan N\) the output is \(\opid_2/2\), so covariance holds when tested on isolated channels. For the real trace-nonincreasing map \(\chan L(Z)=\langle0|Z|0\rangle\,\sigma\), with \(\sigma\) a real state of the slot output, the output on the same circuit is \(\omega_+/2\). This violates Eq.~\eqref{eq:imag-disc}. Equivalently, supply a real channel with a spectator flag that records the two maps \(\chan L\) and \(Z\mapsto\langle1|Z|1\rangle\,\sigma\). The output is \((\omega_+\otimes\proj0+\omega_-\otimes\proj1)/2\), which is nonreal. A circuit that simply prepares \(\opid_2/2\) is indistinguishable from this circuit on the bare channel type but differs when the spectator is kept.
\end{example}
For deterministic superchannels, Tian and Sun's Definition~1 and
Eq.~(3)~\cite{TianSun} require conjugation covariance on the CPTP slots.
Write \(\CCSCCPTP\) for this class. On full physical
supermaps,
\[
 \RSC=\CCSC\ \subseteq\ \CCSCCPTP
 \ \subseteq\ \MRSC .
\]
Example~\ref{ex:channel-only-covariance} witnesses the first inclusion
strictly, and the \(\Theta_*\) construction in Appendix~\ref{app:classes}
witnesses the second using conjugate CPTP replacement channels.
For any \(\Theta\in\CCSCCPTP\), its average with
\(\conj{\Theta}\) is a full-slot \(\RSC\) by
Proposition~\ref{prop:classes}. The average agrees with \(\Theta\) on
every CPTP slot, so these two covariant classes have the same
deterministic single-slot reachability on channels.

\subsection{Simultaneous simulation of conjugate pairs}
\label{sec:conversion-disc}

Simultaneous conversion of a finite family by one superchannel
is covered by Gour's comparison theorem~\cite{Gour2019}. General conversion distances and criteria using
auxiliary systems are developed in Ref.~\cite{Jencova2021general}.
Here the family has two conjugate members. Averaging the simulator
with its conjugate gives a real circuit and equates two natural
error criteria for this family.

\begin{theorem}[General one-shot conversion under
conjugation covariance]
\label{thm:disc-conversion}
For two quantum channels
\(\chan N\in\CPTP(A_0\to A_1)\) and
\(\chan M\in\CPTP(B_0\to B_1)\),
the optimal diamond error under
Eq.~\eqref{eq:imag-disc} satisfies
\begin{equation}
\begin{aligned}
\min_{\Theta\in\RSC}
\dd(\Theta[\chan N],\chan M)
&=
\min_{\Phi}
\max\Big\{
\dd(\Phi[\chan N],\chan M),
\dd(\Phi[\conj{\chan N}],\conj{\chan M})
\Big\}
\\
&=
\min_{\Phi}
\frac12\Big[
\dd(\Phi[\chan N],\chan M)
+
\dd(\Phi[\conj{\chan N}],\conj{\chan M})
\Big],
\end{aligned}
\label{eq:pair-conversion}
\end{equation}
where both minimizations over \(\Phi\) are taken over
all deterministic superchannels
\(\Phi\in\mathsf{SC}(A\to B)\). The minima are attained because the deterministic combs of fixed type form a compact set and their real subset is closed.

Thus the optimal conversion error under real
superchannels is equal to both the optimal worst-case
error and the optimal equal-prior average error for
simulating the conjugate channel pair
\((\chan M,\conj{\chan M})\) from
\((\chan N,\conj{\chan N})\).

In particular, exact conversion under real
superchannels is possible if and only if there exists
a single deterministic superchannel
\(\Phi\in\mathsf{SC}(A\to B)\) satisfying
\[
\Phi[\chan N]=\chan M,\qquad
\Phi[\conj{\chan N}]=\conj{\chan M}.
\]
When both types are preparation channels, this
exact-conversion condition reduces to the static
conjugate-pair criterion of
Ref.~\cite{KondraDattaStreltsov}.
\end{theorem}

For any \(\Phi\) write \(e_\pm(\Phi)\) for its two arm errors and
\(\Theta=(\Phi+\conj\Phi)/2\in\RSC\). Convexity and conjugation
invariance give
\[
 \dd(\Theta[\chan N],\chan M)\leq
 \tfrac12(e_+(\Phi)+e_-(\Phi))\leq\max\{e_+(\Phi),e_-(\Phi)\}.
\]
Minimizing gives one chain. Restricting the two right-hand
optimizations to \(\RSC\), where both arm errors are equal,
closes the reverse chain. Appendix~\ref{app:pair} gives the comb SDP.

\section{Golden references and exact one-shot manipulation}
\label{sec:distillation}

We use a standard phase reference to compare extraction and synthesis
on the same scale. A continuous parameter \(t\) describes a mixture of
two conjugate gates, from the real midpoint at \(t=0\) to the ideal
phase reference at \(t=1\). We first calibrate this scale and show how
the reference programs a target. We then ask how much reference
strength a source yields and how much a target requires.

Let \(S=\operatorname{diag}(1,i)\), let \(H\) be the real Hadamard gate,
and put \(F=SH\). The ideal reference channel is
\(\chan F(X)=FXF^\dagger\). For \(0\leq t\leq1\), set
\begin{equation}
p_t=\frac{1+t}{2},\qquad q_t=\frac{1-t}{2},
\qquad
\begin{aligned}
\chan F_t&=p_t\chan F+q_t\conj{\chan F},\\
\tau_t&=p_t\omega_++q_t\omega_-.
\end{aligned}
\label{eq:reference}
\end{equation}

The weights satisfy \(p_t+q_t=1\) and \(p_t-q_t=t\).
The endpoints are the real reference \(\chan F_0\) and the ideal
reference \(\chan F_1=\chan F\). The corresponding program states
satisfy \(\tau_t=(\opid_2+t\sigma_y)/2\).

In the phase basis the probabilities of \(\tau_t\) and \(\bar\tau_t\)
are the two reversed distributions of the symmetric distinguishability
unit~\cite{SalzmannSD}. Its first distribution is
\((1-1/(2M),1/(2M))\), so \(t=1-1/M\), with \(M=\infty\) at \(t=1\).
The statistical identification uses the probabilities in the phase basis.

The mixture parameter is useful as a resource strength if it can be
read off from the reference channel itself. The conjugate-pair distance
provides this calibration and fixes the error incurred when one
reference strength is substituted for another.

\begin{lemma}[Resource strength and diamond geometry
of the reference family]
\label{lem:reference-strength}
The reference family in Eq.~\eqref{eq:reference} satisfies
\begin{equation}
\delta(\chan F_t)=t
\label{eq:reference-strength}
\end{equation}
for every \(t\in[0,1]\).
Moreover, for any \(s,t\in[0,1]\),
\begin{equation}
\dd(\chan F_t,\chan F_s)=\frac{|t-s|}{2}.
\label{eq:reference-diamond-distance}
\end{equation}
\end{lemma}

The proof is given in Appendix~\ref{app:reference-geometry}.

\subsection{Programming target channels}

The real processor of Wu \emph{et al.}
~\cite{WuDynamic} uses the program
register in the phase basis to implement the target or its conjugate.
Lemma~\ref{lem:real-program} gives the Kraus representation and verifies
trace preservation in Appendix~\ref{app:reference-processor}.

A fixed real probe converts the supplied reference into a program
state. Its two conjugate phase states instruct the processor to
apply the target channel or its conjugate to data held in memory.
For the noisy program, linearity gives the corresponding mixture on
the same unknown input.

\begin{proposition}[Golden-channel simulation by a real superchannel]
\label{prop:gold}
Let \(A_0,A_1\) be the input and output qubits of
\(\chan F\).
For any finite-dimensional channel
\(\chan M\in\CPTP(B_0\to B_1)\), there exists a
real superchannel \(\Theta_{\chan M}\in\RSC(A\to B)\),
independent of \(t\), such that
\begin{equation}
\Theta_{\chan M}[\chan F_t]
=
p_t\chan M+(1-p_t)\conj{\chan M},
\qquad 0\leq t\leq1.
\label{eq:golden-simulation}
\end{equation}
In particular, \(\Theta_{\chan M}[\chan F]=\chan M\),
and the target dimensions are arbitrary.
Moreover,
\begin{equation}
\chan F_t\simeq_{\RSC}\chan R_{\tau_t}
\qquad
\text{for every }t\in[0,1],
\label{eq:reference-program-equivalence}
\end{equation}
and
\begin{equation}
\chan F^{\otimes m}\simeq_{\RSC}\chan F
\qquad
\text{for every }m\geq1.
\label{eq:golden-tensor-equivalence}
\end{equation}
\end{proposition}

The proof is given in Appendix~\ref{app:reference-processor}.

For a state target \(\rho\), take \(B_0\) to be trivial and \(\chan M=\chan R_\rho\). The preprocessing then prepares only \(\ket0\), and the real postprocessing sends \(\omega_+\) to \(\rho\) and \(\omega_-\) to \(\bar\rho\).
Every finite positive tensor power \(\chan F^{\otimes m}\) is
freely equivalent to one ideal reference as a single joint target.
Its optimal error after one source call is independent of \(m\).
Appendix~\ref{app:copy-counting} gives the ideal-copy thresholds
and distinguishes shared-program errors from independent noise.

\subsection{Optimal deterministic distillation}

Given one call to \(\chan N\), the deterministic distillation task is
to maximize \(t\in[0,1]\) subject to \(\Theta[\chan N]=\chan F_t\).
For a prescribed \(s\in[0,1]\), the approximate task minimizes
\(\dd(\Theta[\chan N],\chan F_s)\). In both optimizations,
\(\Theta\) ranges over either the \(\RSC\) or \(\MRSC\) superchannels
from the type of \(\chan N\) to the reference qubit type. An upper
bound on exact distillation follows if the calibrated strength
\(\delta\) cannot increase under this processing.

\begin{lemma}[Monotonicity under \(\MRSC\)]
\label{lem:delta-monotonicity}
For any quantum channel
\(\chan N\in\CPTP(A_0\to A_1)\) and any
superchannel \(\Theta\in\MRSC(A\to B)\), we have
\begin{equation}
\delta(\Theta[\chan N])
\leq
\delta(\chan N).
\label{eq:delta-monotonicity}
\end{equation}
Consequently, \(\delta\) is a dynamical
imaginarity monotone under both
\(\MRSC\) and \(\RSC\).
\end{lemma}

Since \(\delta(\chan F_t)=t\) by Lemma~\ref{lem:reference-strength},
any exact distiller must have \(t\leq\delta(\chan N)\).
A real circuit attains this bound, and the same construction
determines the optimum when the requested strength exceeds it.
The fidelity statement uses the squared convention of
Eq.~\eqref{eq:worst-case-channel-fidelity}. Appendix~\ref{app:distillation}
gives the monotonicity proof and the distillation circuit.

\begin{theorem}[One-shot distillation]
\label{thm:dist}
Let \(\chan N\in\CPTP(A_0\to A_1)\) be an
arbitrary quantum channel, and let \(\mathsf O\)
be either \(\RSC\) or \(\MRSC\).
The largest \(t\in[0,1]\) such that
\(\Theta[\chan N]=\chan F_t\) for some
\(\Theta\in\mathsf O\) is \(\delta(\chan N)\).
For \(0\leq s\leq1\),
\begin{equation}
\min_{\Theta\in\mathsf O}\dd(\Theta[\chan N],\chan F_s)
=\tfrac12\big(s-\delta(\chan N)\big)_+.
\label{eq:dist-error}
\end{equation}
For distillation to the ideal reference channel, the minimum diamond distance and the minimum worst-case infidelity coincide.
\begin{equation}
\min_{\Theta\in\mathsf O}\big(1-F_{\min}(\Theta[\chan N],\chan F)\big)
=\tfrac12\big(1-\delta(\chan N)\big).
\label{eq:fidelity}
\end{equation}
\end{theorem}

The bias \(\delta\) is half the trace-distance measure of
Tian and Sun~\cite{TianSun}. To realize
it as a reference strength, combine a diamond-optimal probe with its
conjugate using two conjugate orthogonal flags. A sign observable and a
real CPTP extraction channel encode the bias into a phase program.
The processor applies this program to the unknown target input held
in memory. Appendix~\ref{app:distillation} gives the circuit and the
\(\MRSC\) converses for diamond error and fidelity.

A source that can produce the ideal reference can use its output
to program any target via Proposition~\ref{prop:gold}. Universality
also requires the source to produce that reference. The exact
distillation criterion therefore gives a test for a golden channel.

\begin{corollary}[Characterization of golden channels]
\label{cor:gold}
A channel is universal for exact one-shot simulation by real superchannels if and only if it is perfectly distinguishable from its conjugate with a single call. Every such channel is freely equivalent to \(\chan F\).
\end{corollary}
\begin{proof}
A universal channel yields \(\chan F\) and must have \(\delta=1\) by Theorem~\ref{thm:dist}. Conversely, \(\delta=1\) yields \(\chan F\), from which Proposition~\ref{prop:gold} implements any channel.
\end{proof}

The optimal distiller can choose a probe adapted to the source.
In the Choi-CPTP subclass, the strength is instead set by the fixed
maximally entangled probe~\cite{WuDynamic}. The unitary family
below shows how these two operational optima depend on dimension.

\begingroup

\begin{example}[Dimension-dependent separation between optimized and Choi probes]
\label{ex:choi}
For \(n\geq2\), let \(\chan U_n\) be the unitary channel
on \(\mathbb C^n\) defined by
\(U_n=\operatorname{diag}(1,i,1,\ldots,1)\).
Tian and Sun~\cite{TianSun}
already obtain \(d=1\) and \(d_J=1/2\) for a measure-and-prepare
channel in our normalization. The unitary construction below gives
an explicit dimension-dependent separation of optimal distillation
strengths on a non-preparation channel. The real probe \(\ket\psi=(\ket0+\ket1)/\sqrt2\)
produces \(U_n\ket\psi=\ket{+i}\) and
\(\bar U_n\ket\psi=\ket{-i}\) under the two hypotheses.
The outputs are orthogonal, so
\(\|\chan U_n-\conj{\chan U_n}\|_\diamond=2\)
and \(\delta(\chan U_n)=1\).
By Theorem~\ref{thm:dist} and Corollary~\ref{cor:gold},
\(\chan U_n\) is golden.

A real distiller prepares \(\ket\psi\) at the source input
and holds the input intended for \(\chan F\) in a qubit
memory. To obtain a qubit program, decode the source
output using the real Kraus operators
\(V=\ket0\bra0+\ket1\bra1\) and
\(\ket0\bra j\) for \(2\leq j\leq n-1\), all mapping
\(\mathbb C^n\) to \(\mathbb C^2\).
Their adjoint products sum to the identity on
\(\mathbb C^n\). Thus the decoder identifies the first
two basis states with the program basis and sends
population outside their span to \(\ket0\).
It preserves the two phase states produced by the
probe. Applying the real processor of
Lemma~\ref{lem:real-program} to the decoded program
and the stored input implements \(\chan F\) exactly
when the source is \(\chan U_n\).

With a normalized maximally entangled probe, the
normalized Choi states \(J_{\chan U_n}/n\) and
\(J_{\conj{\chan U_n}}/n\) are the projectors onto
\[
\ket{u_\pm^{(n)}}
=\frac{\ket{00}\pm i\ket{11}+\sum_{j=2}^{n-1}\ket{jj}}
{\sqrt n},
\]
respectively. Their overlap is \((n-2)/n\), since the
\(j=1\) contribution to the inner product is \(-1/n\)
and each of the other \(n-1\) terms contributes \(1/n\).
The normalized Choi trace distance is therefore
\[
\delta_{\rm Choi}(\chan U_n)
\mathrel{=}\tfrac12\left\|J_{\chan U_n}/n-J_{\conj{\chan U_n}}/n\right\|_1
=\sqrt{1-\left(\frac{n-2}{n}\right)^2}
=\frac{2\sqrt{n-1}}{n}.
\]
This gives \(1\) for \(n=2\) and \(2\sqrt2/3\) for \(n=3\).

Theorem~4 of Ref.~\cite{WuDynamic} identifies the
normalized Choi trace distance with the optimal
one-shot exact distillation strength under their
free superchannels whose induced map on the
normalized Choi operator space is CPTP.
Their noisy phase reference differs from \(\chan F_t\)
by composition with the real Hadamard. The induced
unitary conjugation on the normalized Choi space
preserves the Choi-CPTP restriction and the reference
strength. In the general \(\RSC\) and \(\MRSC\) models,
Theorem~\ref{thm:dist} gives strength \(1\) for the
same source throughout this family.
As \(n\) grows, \(\delta_{\rm Choi}(\chan U_n)\) tends
to zero while \(\delta(\chan U_n)=1\), and their ratio
\(\delta(\chan U_n)/\delta_{\rm Choi}(\chan U_n)
=n/(2\sqrt{n-1})\) diverges. Consequently no finite
dimension-independent constant \(C\) can bound the
optimized bias by \(C\) times the normalized Choi
bias for all channels.
\end{example}
\endgroup

The small-subspace mechanism behind the distance gap has precedents.
Ding, Hayden, and Walter~\cite{DingHaydenWalter}
use a bipartite unitary that differs from the identity on a small
subspace to separate normalized Choi trace distance from diamond
distance. Haah \emph{et al.}~\cite{HaahKothariODonnellTang}
compare the multiply controlled NOT gate with the identity. The relative
unitary \(U_n^\dagger\bar U_n\) has the same single negative eigenvalue
as that gate when \(n\) is a power of two. In dynamical imaginarity,
Tian and Sun's Example~3 gives the measure-and-prepare precedent noted
above. Example~\ref{ex:choi} gives this gap an operational meaning
for a unitary family: the optimal strength stays one under full
\(\RSC\) or \(\MRSC\), and vanishes with dimension under the additional
Choi-CPTP restriction.

\subsection{Exact dilution}
\label{sec:dilution}

Resource dilution constitutes an important class of resource
manipulation tasks. In the resource theory of dynamical imaginarity,
dilution aims to transform a noisy reference channel \(\chan F_t\)
into a desired target channel \(\chan N\) using free superchannels.
The optimal performance of this task is quantified by the one-shot
dynamical imaginarity cost, which specifies the minimum reference
strength required to simulate the target channel within a
prescribed error tolerance. Formally, we introduce the following
definition.

\begin{definition}[One-shot dilution]
\label{def:one-shot-dilution}
Let \(\chan M\in\CPTP(B)\) be a target channel,
and let \(\mathsf O\in\{\RSC,\MRSC\}\) be a
class of free superchannels.
The exact one-shot dilution cost of \(\chan M\)
under \(\mathsf O\) is defined as
\begin{equation}
c_{\mathsf O}(\chan M)
:=
\min\left\{
t\in[0,1]:
\exists\,\Theta\in\mathsf O,\ 
\Theta[\chan F_t]=\chan M
\right\}.
\label{eq:exact-dilution-definition}
\end{equation}
For an error tolerance \(\varepsilon\geq0\),
the \(\varepsilon\)-approximate one-shot dilution
cost is defined as

\begin{equation}
c_{\mathsf O,\varepsilon}(\chan M)
:=
\min\left\{
t\in[0,1]:
\exists\,\Theta\in\mathsf O,
\dd(\Theta[\chan F_t],\chan M)
\leq\varepsilon
\right\}.
\label{eq:approximate-dilution-definition}
\end{equation}

In particular,
\(c_{\mathsf O,0}(\chan M)
=c_{\mathsf O}(\chan M)\).
\end{definition}

Operationally, these quantities measure the minimum
reference strength required to simulate the target
channel exactly or within a prescribed diamond-distance
error, using a single invocation of the reference
channel and free superchannel processing.
Since the ideal reference \(\chan F_1=\chan F\)
can simulate every target channel, both optimization
problems are feasible.

For fixed channel types the deterministic combs form a compact set,
and the real-implementation and real-preservation conditions are
closed. The reference channel depends continuously on \(t\), so the
feasible sets in Definition~\ref{def:one-shot-dilution} are compact
and the minima are attained.

For a target channel \(\chan M\in\CPTP(B)\), let
\[
X_{\chan M}
=\tfrac12(J_{\chan M}+\conj{J_{\chan M}}),
\qquad
Y_{\chan M}
=\tfrac12(J_{\chan M}-\conj{J_{\chan M}}).
\]
Both operators belong to \(\mathsf L(B_0B_1)\)
and are Hermitian, with
\[
\tr_{B_1}X_{\chan M}=\opid_{B_0},
\qquad
\tr_{B_1}Y_{\chan M}=0.
\]
The operators \(X_{\chan M}\) and \(Y_{\chan M}\)
represent the conjugation-even and conjugation-odd
parts of the target Choi operator, respectively.

With these preparations in place, the following theorem provides an SDP characterization of one-shot dilution, together with its equivalent formulations.

\begin{theorem}[One-shot dilution]
\label{thm:dilution}
Let \(\chan M\in\CPTP(B)\) and \(t\in[0,1]\). For \(\mathsf O\in\{\RSC,\MRSC\}\), the target \(\chan M\) is obtainable from \(\chan F_t\) by \(\mathsf O\) if and only if
\begin{equation}
tX_{\chan M}+Y_{\chan M}\succeq0.
\label{eq:dilution-cone}
\end{equation}
Thus the two classes have the same reachable set for every \(t\). We write \(c(\chan M)\) for their common exact cost \(c_{\mathsf O}(\chan M)\).
\begin{equation}
c(\chan M)=\min\{t\in[0,1]:tX_{\chan M}+Y_{\chan M}\succeq0\}.
\label{eq:cost}
\end{equation}
Equivalently, the exact dilution cost admits
the explicit spectral characterization
\begin{equation}
c(\chan M)
=
\left\|
(X_{\chan M}^{+})^{1/2}
Y_{\chan M}
(X_{\chan M}^{+})^{1/2}
\right\|_\infty,
\label{eq:cost-spectral}
\end{equation}
where \(X_{\chan M}^{+}\) denotes the
Moore--Penrose pseudoinverse of \(X_{\chan M}\).
The same reachable-set equality gives a common approximate cost \(c_\varepsilon(\chan M)=c_{\mathsf O,\varepsilon}(\chan M)\) for every \(\varepsilon\geq0\). It is given by
\begin{equation}
c_\varepsilon(\chan M)
=\min_{\substack{\chan L\in\CPTP(B)\\\dd(\chan L,\chan M)\leq\varepsilon}}c(\chan L).
\label{eq:smooth-cost}
\end{equation}
\end{theorem}

The proof is given in Appendix~\ref{app:exact-dilution}.

Wu \emph{et al.}~\cite{WuDynamic}
established the cone for their Choi-CPTP subclass and full \(\RSC\).
The extension here is the converse for \(\MRSC\), which uses only
real preservation at the midpoint of the two reference branches.
Real programming then attains the same cone. The spectral formula
and the smoothed-cost formulation follow from this reachable-set
characterization. In particular, the smoothed costs also agree in
all three models because the reachable sets at every strength agree. We also have the following corollary:

\begin{corollary}[Ideal-gate cost and the distillation--dilution gap]
\label{cor:cost}
The minimum error of implementing \(\chan M\) with real processing and zero ideal golden-gate calls is \(\delta(\chan M)/2\). Thus the minimum number of such calls at error \(\varepsilon\) is zero when \(\delta(\chan M)\leq2\varepsilon\) and one otherwise. For the continuous family, \(\delta(\chan M)\leq c(\chan M)\), and the inequality can be strict.
\end{corollary}

\begin{proof}
For any real \(\chan G\), the triangle inequality implies \(\delta(\chan M)\leq2\dd(\chan M,\chan G)\). The real midpoint of \(\chan M,\conj{\chan M}\) attains the bound, and one ideal call is universally sufficient. The inequality \(\delta(\chan M)\leq c(\chan M)\) follows from monotonicity of \(\delta\) and \(\delta(\chan F_t)=t\). To see strictness, let \(S_\theta=\operatorname{diag}(1,e^{i\theta})\) with \(0<\theta<\pi/2\). The overlap of the two pure outputs for an arbitrary pure joint input is \(\tr(\rho S_\theta^\dagger\bar S_\theta)\), with \(\rho\) the reduced input. Its smallest modulus is the distance of the line segment from \(1\) to \(e^{-2i\theta}\) to the origin, which is \(\cos\theta\). Thus \(\delta(\chan S_\theta)=\sin\theta\). The Choi operator is rank one and nonreal. A positive mixture of channels can yield a rank-one Choi operator only if all its constituent channels coincide with it. A conjugate pair with both weights positive thus cannot produce \(\chan S_\theta\), so \(c(\chan S_\theta)=1\).
\end{proof}

For either \(\mathsf O=\RSC\) or \(\mathsf O=\MRSC\), the two exact
deterministic conversions with one call are
\[
\begin{aligned}
\chan N\xrightarrow{\mathsf O}\chan F_t
 &\quad\Longleftrightarrow\quad t\leq\delta(\chan N),\\
\chan F_t\xrightarrow{\mathsf O}\chan N
 &\quad\Longleftrightarrow\quad t\geq c(\chan N).
\end{aligned}
\]
The distillation protocol sends a real probe through the source and
stores the unknown target input in memory. In dilution, the midpoint of
the two conjugate reference branches is a real channel, which gives the
converse even under isolated real preservation. The explicit real
processor realizes every target in the resulting Choi cone.

\subsection{Heralded one-shot exact distillation}
\label{sec:heralded}
When deterministic distillation cannot yield the ideal reference
channel, it is natural to ask whether exact distillation is still
possible with a nonzero probability of success. In particular,
we consider heralded distillation protocols, in which a classical
flag indicates whether the exact implementation of the ideal
reference channel has succeeded.

A real superinstrument consists of real preprocessing and a
real postprocessing instrument, with the success and failure
outcomes recorded in a classical flag register \(C\).
The corresponding branches, denoted by
\(\Theta_{\mathrm{succ}}\) and \(\Theta_{\mathrm{fail}}\),
have completely positive induced maps on the full Choi operator
space and are covariant under conjugation on the full slot space.
Their sum constitutes a deterministic real superchannel, i.e.,
\begin{equation}
\Theta_{\mathrm{succ}}+\Theta_{\mathrm{fail}}\in\RSC.
\end{equation}

For heralded exact distillation from a source channel \(\chan N\),
we require that
\begin{equation}
\Theta_{\mathrm{succ}}[\chan N]=p\chan F,
\qquad p>0,
\end{equation}
where the success probability \(p\) is independent of the
unknown target input. The overall transformation, including
the classical flag register, can therefore be expressed as
\begin{equation}
\begin{aligned}
\widetilde{\Theta}[\chan N](\rho)
={}&p\chan F(\rho)\otimes\ket{0}\bra{0}_C\\
&+(1-p)\chan L(\rho)\otimes\ket{1}\bra{1}_C,
\end{aligned}
\label{eq:heralded-flag}
\end{equation}
where the orthogonal real states \(\ket{0}_C\) and \(\ket{1}_C\)
indicate success and failure, respectively, and \(\chan L\)
is an arbitrary conditional channel in the failure branch
whenever \(p<1\).
Upon observing the success flag, the normalized conditional
output is exactly \(\chan F(\rho)\) for every input state
\(\rho\). Thus, the protocol not only implements the ideal
reference channel with a nonzero probability but also
unambiguously identifies its successful implementation.
Moreover, since the superinstrument is real, conjugating
the source channel conjugates the corresponding branch maps
while leaving the classical flags unchanged.

The following proposition establishes necessary and sufficient
conditions for heralded one-shot exact distillation and reveals
its connection with the exact dilution cost.

\begin{proposition}[Heralded one-shot exact distillation]
\label{prop:heralded-exact}
The following conditions are equivalent for a channel
\(\chan N\in\CPTP(A)\).
\begin{enumerate}
\item A real superinstrument distills \(\chan F\) exactly with strictly
positive success probability in one call to \(\chan N\), independently
of the target input.
\item \(\operatorname{supp}J_{\chan N}\ne
\operatorname{supp}J_{\conj{\chan N}}\).
\item \(c(\chan N)=1\), where \(c\) is the exact dilution cost in
Eq.~\eqref{eq:cost}.
\end{enumerate}
\end{proposition}

The supports of the conjugate Choi operators have the same dimension,
so inequality of supports gives the mutual noncontainment criterion of
Wang and Ying~\cite{WangYingUnambiguous}. The real flag and
processor convert that test into a distillation instrument. The
deterministic criterion is \(\delta(\chan N)=1\) by
Theorem~\ref{thm:dist}. For example, the phase rotation in
Corollary~\ref{cor:cost} has \(c=1\) and \(\delta<1\).

The proof is given in Appendix~\ref{app:heralded}.

\section{Conjugate-channel discrimination and resource quantification}
\label{sec:discrimination}
We now relate exact reference conversion to biased conjugate-channel
discrimination, generalized robustness, composite hypothesis testing,
and discrimination assisted by a consumable reference.

\subsection{The biased discrimination profile}
\label{sec:discrimination-profile}
To test \(\chan N\in\CPTP(A)\) against \(\conj{\chan N}\), choose a
prior bias \(x\in[0,1]\) and assign probabilities \(p_x=(1+x)/2\)
and \(q_x=(1-x)/2\), respectively. Using the even and odd maps of
Eq.~\eqref{eq:channel-conjugation-decomposition}, define
the optimized profile

\begin{equation}
f_{\chan N}(x)
:=\|x\chan N_{\mathrm r}+\chan N_{\mathrm i}\|_\diamond
=\tfrac12\|(1+x)\chan N-(1-x)\conj{\chan N}\|_\diamond,
\qquad 0\leq x\leq1.
\label{eq:discrimination-profile}
\end{equation}
For a fixed joint input state \(\rho\)
on \(A_0R\), the weighted output difference is
\(
W=[(p_x\chan N-q_x\conj{\chan N})\otimes\id_R](\rho).
\)
The optimal final measurement accepts the first
hypothesis on the positive spectral subspace of \(W\).
Its success probability is
\(q_x+\tr(W_+)=(1+\|W\|_1)/2\), since \(\tr W=x\).
Optimizing over probe states and reference systems
gives the diamond norm because the weighted difference
is Hermiticity preserving~\cite{watrous2018}. Thus the unrestricted
single-use success probability is
\begin{equation}
P_{\rm succ}(x;\chan N)=\tfrac12\bigl(1+f_{\chan N}(x)\bigr).
\label{eq:profile-discrimination}
\end{equation}
At \(x=0\), Eq.~\eqref{eq:profile-discrimination} is the equal-prior formula
of Tian and Sun~\cite{TianSun}. Restricting the probe to the
normalized maximally entangled state gives \((1+d_J)/2\), also in their
Proposition~8.
This experiment optimizes over unrestricted preparations and measurements. The real tester with a parallel
reference in Theorem~\ref{thm:reference-test} has
different processing constraints.

For a fixed probe these weighted norms give support values of the binary testing
region~\cite{BuscemiGourLorenz}. For the hockey-stick divergence, let
\(E_\gamma(\rho\Vert\sigma)=\tr[(\rho-\gamma\sigma)_+]\) for
\(\gamma\geq1\), and take the supremum over common probes with a
reference for its channel version~\cite{HircheTomamichel}.
For \(0\leq x<1\),
\begin{equation}
 \tfrac12[f_{\chan N}(x)-x]
 =q_x E_{p_x/q_x}(\conj{\chan N}\Vert\chan N).
\label{eq:profile-hockey}
\end{equation}
Indeed, \((\|W\|_1-x)/2\) is the trace of the negative part of
\(W\), which fixes the order of the arguments. At \(x=1\) the gain
is zero directly, without taking a ratio with \(q_x=0\).

The endpoints are \(f_{\chan N}(0)=\delta(\chan N)\)
and \(f_{\chan N}(1)=\|\chan N\|_\diamond=1\).
The same norm formula extends to \([-1,1]\).
Conjugation sends \(x\chan N_{\mathrm r}+\chan N_{\mathrm i}\)
to \(x\chan N_{\mathrm r}-\chan N_{\mathrm i}\).
Lemma~\ref{lem:diamond-conjugation} and invariance of
the norm under an overall minus sign give
\(f_{\chan N}(-x)=f_{\chan N}(x)\).
Convexity follows from the norm of an affine map.
For \(0\leq x\leq y\), \(y>0\), write \(x\) as a
convex combination of \(-y\) and \(y\).
Evenness then gives \(f_{\chan N}(x)\leq f_{\chan N}(y)\).
The reverse triangle inequality gives
\[
|f_{\chan N}(x)-f_{\chan N}(y)|
\leq |x-y|\|\chan N_{\mathrm r}\|_\diamond=|x-y|,
\]
because \(\chan N_{\mathrm r}\) is a channel.
On any density operator,
\(x\chan N_{\mathrm r}+\chan N_{\mathrm i}\)
has output trace \(x\), so its diamond norm is at
least \(x\) for \(x\geq0\). Write \(d=\delta(\chan N)\).
Monotonicity gives \(f_{\chan N}(x)\geq f_{\chan N}(0)=d\).
By convexity the graph lies below the chord from
\((0,d)\) to \((1,1)\). Hence, for every \(x\in[0,1]\),
\[
\max\{d,x\}\leq f_{\chan N}(x)\leq d+(1-d)x.
\]
The two bounds coincide for real channels (\(d=0\))
and for golden channels (\(d=1\), by
Corollary~\ref{cor:gold}).

\paragraph{Exact dilution as a discrimination threshold.}
For a Hermiticity-preserving and trace-preserving
linear map \(\chan K\), complete positivity is equivalent
to \(\|\chan K\|_\diamond=1\). The forward implication is
the unit diamond norm of a channel. For the converse,
take any joint input state \(\rho\) and any reference
\(R\). The operator \(Q=(\chan K\otimes\id_R)(\rho)\)
is Hermitian with trace one. The diamond norm bound
gives \(1=\tr Q\leq\|Q\|_1\leq1\).
A Hermitian operator has trace norm equal to its trace
only if its negative part vanishes. Hence \(Q\succeq0\).
This holds for every reference and every joint state, so
\(\chan K\) is completely positive.

For \(t>0\), the map
\(\chan K_t=\chan N_{\mathrm r}+t^{-1}\chan N_{\mathrm i}\)
is Hermiticity and trace preserving. Its Choi operator
is \(X_{\chan N}+t^{-1}Y_{\chan N}\), so
Theorem~\ref{thm:dilution} makes exact conversion from
\(\chan F_t\) equivalent to complete positivity of
\(\chan K_t\). The norm criterion just proved and
\(\|\chan K_t\|_\diamond=f_{\chan N}(t)/t\)
give the equivalent profile criterion. At \(t=0\),
\(f_{\chan N}(0)=0\) exactly when \(\chan N\) is real,
which is the reachable set of the real reference
\(\chan F_0\) in both classes. Thus
\begin{equation}
\chan F_t\xrightarrow{\mathsf O}\chan N
\quad\Longleftrightarrow\quad f_{\chan N}(t)=t,
\qquad \mathsf O\in\{\RSC,\MRSC\},\quad 0\leq t\leq1.
\label{eq:profile-dilution}
\end{equation}

The distillation and exact dilution strengths are
therefore two features of a common profile.
\begin{equation}
\delta(\chan N)=f_{\chan N}(0),
\qquad
c(\chan N)=\min\{x\in[0,1]:f_{\chan N}(x)=x\}.
\label{eq:profile-strengths}
\end{equation}
The nonnegative excess \(f_{\chan N}(x)-x\) is
nonincreasing by the \(1\)-Lipschitz bound. It is
strictly positive for \(x<c(\chan N)\) and zero
on \([c(\chan N),1]\).
Always guessing the more likely hypothesis succeeds
with probability \(p_x\) without querying the channel.
With one query the gain is
\(P_{\rm succ}(x;\chan N)-p_x=(f_{\chan N}(x)-x)/2\).
Thus the exact dilution cost is the smallest prior
bias at which an optimal test offers no improvement
over this guessing strategy:
\[
c(\chan N)=\min\{x\in[0,1]:P_{\rm succ}(x;\chan N)=p_x\}.
\]
The threshold refers to the gain at the specified prior.
For a nonreal channel, the gain at equal priors is
still \(\delta(\chan N)/2>0\).

For conjugation-covariant operations, weighted diamond-norm data processing
already gives profile monotonicity. The following argument uses only
isolated real preservation and handles each prior separately.

\begin{proposition}[Monotonicity of the conjugate-discrimination profile]

\label{prop:profile-monotonicity}
For any \(\chan N\in\CPTP(A)\),
\(\Theta\in\MRSC(A\to B)\), and \(x\in[0,1]\),
\[
f_{\Theta[\chan N]}(x)\leq f_{\chan N}(x).
\]
The same inequality holds for \(\RSC(A\to B)\).
\end{proposition}
\begin{proof}
Put \(p=p_x,\ q=q_x\), define
\(D_x(\chan K)=p\chan K-q\conj{\chan K}\), and recall
\(\bar\Theta[\chan K]=\overline{\Theta[\conj{\chan K}]}\).
Write \(P=\Theta[\chan N]\), \(Q=\Theta[\conj{\chan N}]\).
The midpoint of the input pair is real, so \(P+Q=\bar P+\bar Q\).
Consequently,
\begin{equation}
\begin{aligned}
 (p\Theta+q\bar\Theta)[D_x(\chan N)]
 &=p^2P-pqQ+pq\bar Q-q^2\bar P\\
 &=pP-q\bar P+pq(\bar P+\bar Q-P-Q)\\
 &=D_x(\Theta[\chan N]).
\end{aligned}
\label{eq:profile-mrsc-identity}
\end{equation}
The convex combination is a deterministic superchannel. Every such
superchannel contracts the diamond norm of an arbitrary linear slot
map by Eq.~\eqref{eq:superchannel}, since both processing channels have
unit diamond norm and tensoring with an identity preserves that norm.
Taking norms gives the claim. The combination can depend on \(x\).
The identity implies neither covariance of \(\Theta\) nor the existence
of one simulator for both hypotheses at all biases.
\end{proof}

Pointwise profile ordering is a necessary condition
for general \(\MRSC\) and \(\RSC\) conversion.
The condition at \(x=0\) recovers monotonicity of
\(\delta\). At \(x=c(\chan N)\), the output profile
lies between \(x\) and the input value \(x\), so
\(c(\Theta[\chan N])\leq c(\chan N)\).
Sufficiency below concerns conversions involving
the reference family.

\paragraph{The profile of a reference channel.}
For a reference of strength \(s\), the map defining
the profile is
\[
x(\chan F_s)_{\mathrm r}+(\chan F_s)_{\mathrm i}
=\tfrac{x+s}{2}\chan F+\tfrac{x-s}{2}\conj{\chan F}.
\]
The triangle inequality bounds its diamond norm by
\((|x+s|+|x-s|)/2\).
On input \(\proj0\), the two outputs \(\omega_\pm\)
are orthogonal, so their weighted difference has trace
norm equal to this upper bound. Thus
\begin{equation}
f_{\chan F_s}(x)=\max\{s,x\},
\qquad s,x\in[0,1].
\label{eq:reference-profile}
\end{equation}
For either choice of \(\mathsf O\in\{\RSC,\MRSC\}\),
this gives
\[
\begin{aligned}
\chan N\xrightarrow{\mathsf O}\chan F_s
&\quad\Longleftrightarrow\quad
 f_{\chan N}(x)\geq\max\{s,x\}\quad\text{for all }x\in[0,1],\\
\chan F_s\xrightarrow{\mathsf O}\chan N
&\quad\Longleftrightarrow\quad
 \max\{s,x\}\geq f_{\chan N}(x)\quad\text{for all }x\in[0,1].
\end{aligned}
\]
Both forward implications follow from
Proposition~\ref{prop:profile-monotonicity}.
For the first reverse implication, the inequality at
\(x=0\) gives \(\delta(\chan N)\geq s\), which suffices
by Theorem~\ref{thm:dist}. For the second, the inequality
at \(x=s\) and \(f_{\chan N}(s)\geq s\) give equality,
so Eq.~\eqref{eq:profile-dilution} applies.

At fixed distillable strength \(d=\delta(\chan N)\),
the reference \(\chan F_d\) attains the universal
lower bound on the profile. If \(c(\chan N)=d\),
then \(f_{\chan N}(d)=d\) by Eq.~\eqref{eq:profile-strengths}.
Monotonicity and \(f_{\chan N}(0)=d\) make the
profile constant on \([0,d]\). The exact dilution
threshold gives \(f_{\chan N}(x)=x\) on \([d,1]\).
Conversely, the profile \(\max\{d,x\}\) first
meets the line \(x\) at \(d\). Thus
\[
c(\chan N)=d
\quad\Longleftrightarrow\quad
f_{\chan N}(x)=\max\{d,x\}\ \text{for all }x\in[0,1]
\quad\Longleftrightarrow\quad
\chan N\simeq_{\RSC}\chan F_d.
\]
The last equivalence follows from the two reference
conversion criteria with \(s=d\). The argument also
covers \(d=0,1\), when one of the intervals above
is a singleton. Proposition~\ref{prop:strength-incompleteness}
gives a preparation channel attaining the upper bound
at each fixed \(0<d<1\).

The same threshold can be expressed through the channel
max-relative entropy for the conjugate pair, as given in
Eq.~\eqref{eq:cost-max-divergence} in Appendix~\ref{app:exact-dilution}.

\paragraph{Two preparation channels.}
To illustrate that the optimal distillation strength alone does
not determine the exact dilution cost, we consider two state
preparation channels with the same value of \(\delta\) but
different discrimination profiles and exact dilution costs.

For a state preparation channel, the diamond norm of the
weighted channel difference equals the trace norm of its
weighted output operator. Indeed, any probe on the trivial
input has only a reference state, whose tensor factor has
trace norm one.
The mixed reference state
\(\tau_d=(\opid_2+d\sigma_y)/2\) gives the
weighted output \((x\opid_2+d\sigma_y)/2\).
Its eigenvalues are \((x\pm d)/2\), so
\[
f_{\chan R_{\tau_d}}(x)=\max\{d,x\},
\]
and consequently,
\[
\delta(\chan R_{\tau_d})
=c(\chan R_{\tau_d})=d.
\]

Now let \(\psi_\theta\) be the projector onto
\(\ket{\psi_\theta}=\cos\theta\ket0+i\sin\theta\ket1\),
with \(0<\theta\leq\pi/4\), and put \(d=\sin2\theta\).
For the preparation of this projector, the weighted
output operator is
\[
\begin{pmatrix}
x\cos^2\theta & -i\cos\theta\sin\theta\\
i\cos\theta\sin\theta & x\sin^2\theta
\end{pmatrix}.
\]
Its eigenvalues are
\((x\pm\sqrt{d^2+(1-d^2)x^2})/2\).
They have opposite signs for \(0\leq x<1\),
with a zero eigenvalue at \(x=1\). Hence,
\[
f_{\chan R_{\psi_\theta}}(x)
=\sqrt{d^2+(1-d^2)x^2}.
\]
This profile starts at \(d\) and first meets the
blind-guessing line \(f(x)=x\) at \(x=1\), so
\[
\delta(\chan R_{\psi_\theta})=d,
\qquad
c(\chan R_{\psi_\theta})=1.
\]
At \(\theta=0\), the state is real and its profile
reduces to \(f(x)=x\), giving zero dilution cost.

Thus, for \(0<d<1\), although both preparation channels
have the same optimal distillation strength \(d\), their
exact dilution costs are \(d\) and \(1\), respectively.
This example demonstrates that the full discrimination
profile captures resource conversion information beyond
the optimal distillation strength alone.

\subsection{Generalized robustness}
\label{sec:robustness}

We next quantify dynamical imaginarity by the amount of noise needed
to make a channel real, and relate this quantity to distillation.

\begin{definition}[Generalized robustness of dynamical imaginarity]
\label{def:robustness}
For a quantum channel \(\chan N\in\CPTP(A)\), its generalized
robustness of dynamical imaginarity is defined as
\begin{equation}
R_{\mathrm g}(\chan N)
:=
\min\left\{
r\geq 0:
\frac{\chan N+r\chan L}{1+r}
\in\widehat{\mathfrak F}(A),\
\chan L\in\CPTP(A)
\right\}.
\label{eq:robustness-definition}
\end{equation}
\end{definition}

Equivalently, \(R_{\mathrm g}(\chan N)\) is the minimum
\(r\geq 0\) such that
\begin{equation}
\chan N+r\chan L=(1+r)\chan G
\end{equation}
for some \(\chan L\in\CPTP(A)\) and
\(\chan G\in\widehat{\mathfrak F}(A)\).
Note that the mixing channel \(\chan L\) is an arbitrary
quantum channel and is not required to be real.
Operationally, the generalized robustness quantifies the
minimum amount of channel noise required to eliminate the
imaginarity of the source channel.

The following proposition provides equivalent characterizations
of the generalized robustness, establishes its equality with
the optimal distillation strength, and gives an SDP formulation
for its computation.

\begin{proposition}[Generalized robustness and its
SDP characterization]
\label{prop:robustness}
For every \(\chan N\in\CPTP(A)\),
\begin{equation}
R_{\mathrm g}(\chan N)=\delta(\chan N).
\label{eq:robustness-equality}
\end{equation}
Moreover, defining the conjugation-odd part
of the Choi operator by
\[
Y=\tfrac12
(J_{\chan N}-\conj{J_{\chan N}}),
\]
both quantities admit the semidefinite
representation
\begin{equation}
\begin{aligned}
\delta(\chan N)
=
\min_{\substack{
\lambda\in\mathbb R\\
Z=Z^\dagger\in\mathsf L(A_0A_1)}}
\big\{\lambda:\;&
Z\succeq Y,\quad
Z\succeq-Y,\\
&
\tr_{A_1} Z\preceq\lambda\opid_{A_0}
\big\}.
\end{aligned}
\label{eq:diamond-sdp}
\end{equation}
\end{proposition}

The proof is given in Appendix~\ref{app:robustness}.

With the unhalved trace-norm convention adopted by Tian and
Sun~\cite{TianSun}, the real midpoint
and the triangle inequality give
\begin{equation}
\min_{\chan G\in\widehat{\mathfrak F}(A)}
\|\chan N-\chan G\|_\diamond
=\mathcal M_{\rm tr}^{\rm TS}(\chan N)
=\delta(\chan N)
=\tfrac12\mathcal N_{\rm tr}^{\rm TS}(\chan N).
\label{eq:trace-norm-imaginarity-equivalence}
\end{equation}
Here, \(\mathcal M_{\rm tr}^{\rm TS}\) and
\(\mathcal N_{\rm tr}^{\rm TS}\) denote the two dynamical
imaginarity measures introduced by Tian and Sun, defined as
\begin{align}
\mathcal M_{\rm tr}^{\rm TS}(\chan N)
&:=
\min_{\chan G\in\widehat{\mathfrak F}(A)}
\|\chan N-\chan G\|_\diamond,
\label{eq:TS-free-set-measure}\\
\mathcal N_{\rm tr}^{\rm TS}(\chan N)
&:=
\|\chan N-\conj{\chan N}\|_\diamond.
\label{eq:TS-conjugate-measure}
\end{align}
The former quantifies the minimum distance from \(\chan N\)
to the set of real channels, whereas the latter quantifies
the distance between \(\chan N\) and its conjugate.
Both measures are based on the channel divergence induced
by the unhalved trace norm.

Their relation in
Eq.~\eqref{eq:trace-norm-imaginarity-equivalence}
follows from the triangle inequality and the fact that the
real midpoint channel
\(
\chan N_{\mathrm r}
=\tfrac12(\chan N+\conj{\chan N})
\)
attains the minimum distance to the set of real channels.

Combining this relation with Eq.~\eqref{eq:robustness-equality}
and Theorem~\ref{thm:dist}, we obtain
\begin{equation}
R_{\mathrm g}(\chan N)
=\delta(\chan N)
=\mathcal M_{\rm tr}^{\rm TS}(\chan N)
=\tfrac12\mathcal N_{\rm tr}^{\rm TS}(\chan N).
\label{eq:imaginarity-measures-equivalence}
\end{equation}
Thus, the generalized robustness, the optimal one-shot
distillation strength, and the two trace-norm-based
dynamical imaginarity measures, with the appropriate
normalization, admit a unified characterization.
The state case agrees with
Ref.~\cite{WuStateConversion}.
Moreover, for a nonreal source channel, every optimal
mixing channel has unit distillable strength.
The noise in Eq.~\eqref{eq:robustness-definition} is an arbitrary
CPTP channel, as in the generalized robustness convention.
In contrast, the displayed definition in Sec.~4.1 of
arXiv:2405.06222v2~\cite{ChenLei}, read literally, restricts the
mixing channel to real channels. With that restriction, no finite
mixing ratio can make a nonreal source real: the odd part of the
numerator remains unchanged. This distinction concerns the displayed
definition, not a claim about a possible intended noise convention.

\subsection{Composite hypothesis testing}
\label{sec:hypothesis-testing}

Composite hypothesis testing distinguishes a null hypothesis from a
set of alternatives, with a bound on type-I error and an optimization
of type-II error~\cite{BertaBrandaoHirche}. Unlike the biased binary
task in Sec.~\ref{sec:discrimination-profile}, the alternative here is
the set of real channels. Tian and Sun~\cite{TianSun}
relate their trace-norm measure to equal-prior discrimination involving
real alternatives. We instead constrain null acceptance and minimize
the worst-case acceptance over all real alternatives with a common
one-shot tester, obtaining a quantitative trade-off and distillation
threshold (Proposition~\ref{prop:hypothesis}).

Specifically, let the null hypothesis be a given channel
\(\chan N\in\CPTP(A)\), and let the composite alternative
hypothesis be the set \(\widehat{\mathfrak F}(A)\) of real
channels of the same type. An unrestricted one-shot tester
consists of a preparation of a joint input state
\(\rho_{RA_0}\), a single invocation of the unknown channel,
and a binary measurement
\(\{M,\opid_{RA_1}-M\}\) on the output and reference systems,
where \(0\preceq M\preceq\opid_{RA_1}\).

The measurement outcome associated with \(M\) corresponds
to accepting the null hypothesis. Thus, for a tested channel
\(\chan L\in\CPTP(A)\), the acceptance probability is
\begin{equation}
a(\chan L)
=
\tr\!\left[
M(\id_R\otimes\chan L)(\rho_{RA_0})
\right].
\label{eq:composite-tester-acceptance}
\end{equation}
We call an acceptance function \(a\) admissible if it can
be realized by such a one-shot tester.

The type-I error is the probability of incorrectly rejecting
the null hypothesis, given by
\begin{equation}
\alpha(a;\chan N)=1-a(\chan N).
\end{equation}
For a real alternative channel
\(\chan G\in\widehat{\mathfrak F}(A)\), the type-II error
is the probability of incorrectly accepting the null
hypothesis, given by
\begin{equation}
\beta(a;\chan G)=a(\chan G).
\end{equation}
Since the alternative hypothesis is composite, we consider
the worst-case type-II error over all real channels.

\begin{definition}[One-shot composite channel hypothesis testing]
\label{def:composite-hypothesis-testing}
For a quantum channel \(\chan N\in\CPTP(A)\) and a type-I
error tolerance \(0\leq\varepsilon<1\), the optimal
worst-case type-II error for distinguishing \(\chan N\)
from the set of real channels is defined as
\begin{equation}
\beta_\varepsilon(\chan N)
:=
\min_{\substack{
a\ \mathrm{admissible}\\
a(\chan N)\geq1-\varepsilon}}
\max_{\chan G\in\widehat{\mathfrak F}(A)}
a(\chan G).
\label{eq:composite-testing-definition}
\end{equation}
The corresponding hypothesis-testing quantity is defined as
\begin{equation}
H_\varepsilon(\chan N)
:=-\log_2\beta_\varepsilon(\chan N).
\label{eq:hypothesis-testing-quantity}
\end{equation}
\end{definition}

The restriction to unrestricted testers is essential for
obtaining a nontrivial resource characterization.
Indeed, for any tester constructed entirely from real
preparations and measurements, conjugation invariance gives
\(a(\chan N)=a(\conj{\chan N})\).
By linearity, it follows that
\(a(\chan N_{\mathrm r})=a(\chan N)\), where
\(\chan N_{\mathrm r}=(\chan N+\conj{\chan N})/2\)
is a real channel. Consequently, the worst-case type-II
error is at least \(1-\varepsilon\).
This bound is attained by the trivial tester that accepts
the null hypothesis with probability \(1-\varepsilon\),
independently of the tested channel.
Thus, restricting the optimization to real testers would
yield a resource-independent optimal type-II error.

The minimax structure in
Eq.~\eqref{eq:composite-testing-definition} requires a single
tester to distinguish the source channel from all possible
real alternatives. In particular, the tester cannot be
independently optimized for each alternative channel.

Having established the equality between the generalized
robustness and the optimal distillation strength in
Proposition~\ref{prop:robustness}, we now investigate how
these resource quantifiers determine the optimal performance
of composite hypothesis testing. The following proposition
provides an exact characterization of the optimal type-II
error in a specified parameter regime, establishes two-sided
bounds in the remaining regime, and identifies a necessary
and sufficient hypothesis-testing condition for one-shot
distillation of the ideal reference channel.

\begin{proposition}[Composite hypothesis testing and distillation threshold]
\label{prop:hypothesis}
Let \(\chan N\in\CPTP(A)\) and \(0\leq\varepsilon<1\).
Write
\[
p=1-\varepsilon,\qquad
d=\delta(\chan N),\qquad
p_*=\frac{1+d}{2}.
\]
Then
\begin{align}
\beta_\varepsilon(\chan N)
&=\frac{p}{1+d},
&&0<p\leq p_*,
\label{eq:hyp-exact}\\
\frac{p}{1+d}
\leq\beta_\varepsilon(\chan N)
&\leq\frac{p-d}{1-d},
&&p>p_*.
\label{eq:hyp-bounds}
\end{align}
The second regime is possible only when \(d<1\).

Moreover, for either free superchannel class
\(\mathsf O\in\{\RSC,\MRSC\}\), one-shot distillation
of the ideal reference channel \(\chan F\) within
diamond distance \(\varepsilon\) is characterized by
the following equivalence:
\begin{equation}
\min_{\Theta\in\mathsf O}
\dd(\Theta[\chan N],\chan F)
\leq\varepsilon
\quad\Longleftrightarrow\quad
H_\varepsilon(\chan N)\geq1.
\label{eq:hypothesis-distillation-threshold}
\end{equation}
\end{proposition}

In addition to the analytical characterization above, the
optimal worst-case type-II error admits an equivalent SDP
formulation. In the input-first Choi convention, an admissible
tester can be represented by a positive semidefinite operator
\(T\) satisfying
\[
0\preceq T\preceq\eta\otimes\opid_{A_1},
\qquad
\eta\in\mathsf D(A_0),
\]
such that its acceptance probability is
\[
a(\chan L)=\tr(TJ_{\chan L}).
\]
Using this representation and dualizing the optimization
over the set of real channels, we obtain
\begin{equation}
\begin{aligned}
\text{minimize}\quad
&\tr V\\
\text{subject to}\quad
&\eta\succeq0,\qquad \tr\eta=1,\\
&0\preceq T\preceq\eta\otimes\opid_{A_1},\\
&\tr(TJ_{\chan N})\geq1-\varepsilon,\\
&V\otimes\opid_{A_1}\succeq\operatorname{Re}T,\\
&V=V^{\mathsf T}\in\mathsf L(A_0)
\text{ real},
\end{aligned}
\label{eq:hypothesis-sdp}
\end{equation}
where the optimization is over \(\eta\), \(T\), and \(V\),
and
\(\operatorname{Re}T=(T+\bar T)/2\).
The optimal value of this SDP is precisely
\(\beta_\varepsilon(\chan N)\).
Thus, the original minimax optimization in
Eq.~\eqref{eq:composite-testing-definition} can be reduced
to a single semidefinite program.

The proof of Proposition~\ref{prop:hypothesis} relies on
two main ingredients. First, the generalized robustness
provides a lower bound on the optimal worst-case type-II
error, namely
\begin{equation}
\beta_\varepsilon(\chan N)
\geq
\frac{1-\varepsilon}{1+R_{\mathrm g}(\chan N)}.
\label{eq:hypothesis-robustness-bound}
\end{equation}
This follows from the linearity and nonnegativity of
admissible acceptance functions applied to the optimal
robustness decomposition, in the spirit of the robustness
bounds in Refs.~\cite{RegulaTakagi,Ahnefeld}.

Second, the optimal probe and measurement constructed in
the proof of Theorem~\ref{thm:dist} yield an admissible tester
\(a_*\) satisfying
\begin{equation}
a_*(\chan N)
=\frac{1+\delta(\chan N)}{2},
\qquad
a_*(\chan G)=\frac12,
\quad
\forall\chan G\in\widehat{\mathfrak F}(A).
\label{eq:hypothesis-uniform-tester}
\end{equation}
By appropriately modifying the acceptance probabilities
of this tester, the robustness lower bound is attained
in the regime \(0<p\leq p_*\), while a constructive upper
bound is obtained in the remaining regime.
The complete proof, the physical realization of the tester
representation, and the derivation of the SDP are provided
in Appendix~\ref{app:hypothesis}.

The distillation threshold in
Proposition~\ref{prop:hypothesis} follows from the equivalence
\begin{equation}
H_\varepsilon(\chan N)\geq1
\quad\Longleftrightarrow\quad
\varepsilon\geq
\frac{1-\delta(\chan N)}{2},
\label{eq:hypothesis-threshold-equivalence}
\end{equation}
together with the optimal distillation error established in
Theorem~\ref{thm:dist}.

Consequently, although composite hypothesis testing and
one-shot distillation are different operational tasks,
the ability to distill an ideal reference channel within
a prescribed error tolerance is completely characterized
by the hypothesis-testing threshold
\(H_\varepsilon(\chan N)\geq1\).

\subsection{Reference-assisted real discrimination}
\label{sec:reference-test}

As discussed in the preceding subsection, restricting the
available preparations and measurements to real operations
can fundamentally limit the distinguishability of quantum
channels. In particular, when discriminating a channel
\(\chan N\) from its conjugate \(\conj{\chan N}\) with equal
prior probabilities, a tester consisting entirely of real
operations cannot achieve a success probability greater
than \(1/2\). Indeed, a real probe produces conjugate output
states under the two hypotheses, and these states have
identical expectation values against any real measurement
effect. In contrast, an unrestricted tester achieves the
optimal success probability
\[
P_{\rm succ}(0;\chan N)
=\frac12\bigl[1+\delta(\chan N)\bigr].
\]

Related discrimination and quantification tasks have been studied
in Refs.~\cite{WuDistributed,TianSun,WuOperations,WuDynamic}.
Here we ask how much of the unrestricted bias can be recovered by
one parallel invocation of a known consumable reference channel,
with real joint preparations and measurements.

Specifically, let the unknown channel be either
\(\chan N\in\CPTP(A)\) or its conjugate
\(\conj{\chan N}\), with equal prior probabilities.
The experimenter is supplied with a known reference channel
\(\chan C\in\CPTP(B)\), which can be invoked once in parallel
with the unknown channel.
The reference channel is a consumable resource, and no
condition is imposed on its recovery after the discrimination
task.

A real parallel tester prepares a joint real state
\(\rho_{A_0B_0R}\) on the inputs of the two channels and
an auxiliary reference system \(R\).
The two possible output states (distinct from the fixed program
states \(\omega_\pm\)) are
\begin{align}
\sigma_+(\rho)
&=
(\chan N\otimes\chan C\otimes\id_R)
(\rho_{A_0B_0R}),\\
\sigma_-(\rho)
&=
(\conj{\chan N}\otimes\chan C\otimes\id_R)
(\rho_{A_0B_0R}).
\end{align}
The tester subsequently performs a real binary measurement
\(\{E,\opid-E\}\) on the joint output system \(A_1B_1R\),
where
\[
0\preceq E\preceq\opid_{A_1B_1R},
\qquad E=\bar E.
\]
The measurement outcome associated with \(E\) corresponds
to guessing \(\chan N\), whereas the complementary outcome
corresponds to guessing \(\conj{\chan N}\).

Since arbitrary real preprocessing can be absorbed into
the preparation of the joint real probe, and arbitrary
real postprocessing followed by a classical decision can
be absorbed into an effective real measurement, this
description encompasses all real parallel testers in the
considered setting.

\begin{definition}[Reference-assisted real discrimination]
\label{def:reference-assisted-discrimination}
For a channel \(\chan N\in\CPTP(A)\) and a reference
channel \(\chan C\in\CPTP(B)\), the optimal success
probability of reference-assisted real discrimination
between \(\chan N\) and \(\conj{\chan N}\), with equal
prior probabilities, is defined as
\begin{equation}
\begin{aligned}
&P_{\rm succ}^{\rm real}(\chan N\mid\chan C)\\
&\quad:=
\sup_{\substack{
R,\ \rho\in\mathsf D(A_0B_0R),\ \rho=\bar\rho\\
0\preceq E\preceq\opid_{A_1B_1R},\ E=\bar E}}
\frac12\Big[
\tr\big(E\sigma_+(\rho)\big)
+\tr\big((\opid-E)\sigma_-(\rho)\big)
\Big].
\end{aligned}
\label{eq:reference-discrimination-definition}
\end{equation}
Here, the optimization is over all finite-dimensional
auxiliary reference systems, real joint input states, and
real binary measurements, with one parallel invocation
of each channel.
\end{definition}

The following theorem completely characterizes the optimal
success probability of reference-assisted real discrimination.
In particular, the discrimination bias obeys a multiplicative
law: it is determined solely by the optimal distillation
strengths of the unknown channel and the supplied reference
channel, even when arbitrary joint real probes and joint
real measurements are allowed.

\begin{theorem}[Multiplicative law for reference-assisted discrimination]
\label{thm:reference-test}
Let \(\chan N\in\CPTP(A)\) and \(\chan C\in\CPTP(B)\)
be the unknown and reference channels, respectively.
The optimal success probability for discriminating
\(\chan N\) from \(\conj{\chan N}\) with equal prior
probabilities, using one parallel invocation of the
reference channel \(\chan C\) and otherwise real
operations, is
\begin{equation}
P_{\rm succ}^{\rm real}(\chan N\mid\chan C)
=
\frac12\bigl[
1+\delta(\chan N)\delta(\chan C)
\bigr].
\label{eq:reference-bias}
\end{equation}
In particular, a reference state \(\tau_s\), or one
invocation of the standard reference channel \(\chan F_s\),
multiplies the unrestricted discrimination bias by \(s\).
\end{theorem}

\begin{proof}
\emph{Converse.}
Consider an arbitrary real parallel tester with a joint
real probe \(\rho\) and an effective real measurement
effect \(0\preceq E\preceq\opid\).
For a Hermiticity-preserving map \(T\) acting on the
two channel slots, define
\[
a(T):=\tr\!\left[E(T\otimes\id_R)(\rho)\right].
\]
Since \(E\) and \(\rho\) are real and the trace is real,
entrywise conjugation gives
\begin{equation}
a(T)=a(\bar T).
\label{eq:reference-tester-conjugation}
\end{equation}
In particular, simultaneously conjugating the unknown
and reference channels leaves the acceptance probability
unchanged.

The success probability of this tester is
\begin{equation}
P_{\rm succ}
=
\frac12\left[
1+a(\chan N\otimes\chan C)
-a(\conj{\chan N}\otimes\chan C)
\right].
\end{equation}
Define the acceptance gap
\[
\Delta a
:=
a(\chan N\otimes\chan C)
-a(\conj{\chan N}\otimes\chan C).
\]
By Eq.~\eqref{eq:reference-tester-conjugation}, the same
acceptance gap can be written as
\[
\Delta a
=
a(\conj{\chan N}\otimes\conj{\chan C})
-a(\chan N\otimes\conj{\chan C}).
\]
Averaging these two expressions and using the linearity
of \(a\), we obtain
\begin{equation}
\begin{aligned}
\Delta a
&=
\frac12 a\Big(
(\chan N-\conj{\chan N})
\otimes
(\chan C-\conj{\chan C})
\Big)\\
&=
2a(\chan N_{\mathrm i}\otimes\chan C_{\mathrm i}),
\end{aligned}
\label{eq:reference-acceptance-gap}
\end{equation}
where \(\chan N_{\mathrm i}\) and \(\chan C_{\mathrm i}\)
are the conjugation-odd maps defined in
Eq.~\eqref{eq:channel-conjugation-decomposition}.
Thus, the observable discrimination advantage under real
operations arises from the joint contribution of the
conjugation-odd components of the unknown and reference
channels.

Let
\[
T=
(\chan N-\conj{\chan N})
\otimes
(\chan C-\conj{\chan C}).
\]
The map \(T\) is Hermiticity preserving and trace
annihilating. Consequently,
\[
H=(T\otimes\id_R)(\rho)
\]
is Hermitian and satisfies \(\tr H=0\).
Writing \(H=H_+-H_-\) for its positive and negative
parts, we have
\[
\tr H_+=\tr H_-=\frac12\|H\|_1.
\]
Since \(0\preceq E\preceq\opid\), it follows that
\[
|\tr(EH)|\leq\frac12\|H\|_1.
\]
Combining this inequality with
Eq.~\eqref{eq:reference-acceptance-gap}
and the definition of the diamond norm gives
\begin{align*}
|\Delta a|
&\leq\frac14\|H\|_1\\
&\leq\frac14\|T\|_\diamond\\
&=\frac14
\|\chan N-\conj{\chan N}\|_\diamond
\|\chan C-\conj{\chan C}\|_\diamond\\
&=\delta(\chan N)\delta(\chan C),
\end{align*}
where the third line follows from the multiplicativity
of the diamond norm under tensor products.
Therefore,
\[
P_{\rm succ}^{\rm real}(\chan N\mid\chan C)
\leq
\frac12\bigl[
1+\delta(\chan N)\delta(\chan C)
\bigr].
\]

\medskip
\noindent
\emph{Achievability.}
We now construct a real parallel tester attaining the
upper bound.

Let
\[
d_N=\delta(\chan N),
\qquad
d_C=\delta(\chan C).
\]
By Theorem~\ref{thm:dist} and
Proposition~\ref{prop:gold}, we can use separate real
one-shot distillation protocols to extract the corresponding
phase program states from the unknown channel and the
reference channel.
Because the distillation protocols are real, the protocol
extracting \(\tau_{d_N}\) from \(\chan N\) extracts
\(\bar\tau_{d_N}\) from \(\conj{\chan N}\).
The two hypotheses therefore yield the joint program states
\begin{equation}
\begin{aligned}
\xi_+
&=\tau_{d_N}\otimes\tau_{d_C},\\
\xi_-
&=\bar\tau_{d_N}\otimes\tau_{d_C},
\end{aligned}
\end{equation}
respectively, where
\[
\tau_v=\frac{\opid_2+v\sigma_y}{2}.
\]

Although the Pauli operator \(\sigma_y\) is not real,
the joint observable \(\sigma_y\otimes\sigma_y\) is real,
since
\[
\overline{\sigma_y\otimes\sigma_y}
=
(-\sigma_y)\otimes(-\sigma_y)
=
\sigma_y\otimes\sigma_y.
\]
Hence, the spectral projectors
\begin{equation}
E_\pm
=
\frac12\bigl(
\opid_4\pm\sigma_y\otimes\sigma_y
\bigr)
\label{eq:reference-joint-measurement}
\end{equation}
constitute a real binary POVM.

Using
\[
\tr(\sigma_y\tau_v)=v,
\qquad
\tr(\sigma_y\bar\tau_v)=-v,
\]
we obtain
\begin{align*}
\tr\big[(\sigma_y\otimes\sigma_y)\xi_+\big]
&=d_Nd_C,\\
\tr\big[(\sigma_y\otimes\sigma_y)\xi_-\big]
&=-d_Nd_C.
\end{align*}
Guessing \(\chan N\) on the \(+1\) outcome and
\(\conj{\chan N}\) on the \(-1\) outcome therefore gives
\begin{align*}
\tr(E_+\xi_+)
&=\frac12(1+d_Nd_C),\\
\tr(E_-\xi_-)
&=\frac12(1+d_Nd_C).
\end{align*}
The resulting average success probability is
\[
\frac12\bigl[\tr(E_+\xi_+)+\tr(E_-\xi_-)\bigr]
=
\frac12(1+d_Nd_C).
\]
This achieves the converse bound and proves
Eq.~\eqref{eq:reference-bias}.
The two distillation protocols can be implemented in
parallel, followed by the joint real measurement, so
the construction satisfies the prescribed one-shot
parallel setting.

For a reference state \(\tau_s\), regarded as a state
preparation channel, its distillation strength is
\[
\delta(\chan R_{\tau_s})
=
\frac12\|\tau_s-\bar\tau_s\|_1
=s.
\]
The same strength is obtained from the standard reference
channel \(\chan F_s\), since \(\delta(\chan F_s)=s\).
This proves the last statement.
\end{proof}

\paragraph{Operational interpretation.}
Theorem~\ref{thm:reference-test} provides a direct operational
interpretation of the optimal distillation strength of
a reference channel.
To see this, define the unrestricted discrimination bias
as
\[
b_{\rm unres}(\chan N)
:=
2P_{\rm succ}(0;\chan N)-1
=
\delta(\chan N),
\]
and the reference-assisted real discrimination bias as
\[
b_{\rm real}(\chan N\mid\chan C)
:=
2P_{\rm succ}^{\rm real}(\chan N\mid\chan C)-1.
\]
Equation~\eqref{eq:reference-bias} then implies the
multiplicative relation
\begin{equation}
b_{\rm real}(\chan N\mid\chan C)
=
\delta(\chan C)b_{\rm unres}(\chan N).
\label{eq:reference-bias-multiplicativity}
\end{equation}
In particular, whenever \(\delta(\chan N)>0\),
\begin{equation}
\frac{
b_{\rm real}(\chan N\mid\chan C)
}{
b_{\rm unres}(\chan N)
}
=
\delta(\chan C).
\label{eq:reference-bias-recovery}
\end{equation}
Thus, the optimal distillation strength of a reference
channel is precisely the fraction of the unrestricted
discrimination bias that can be recovered using otherwise
real operations.

A real reference, for which \(\delta(\chan C)=0\),
cannot restore any discrimination advantage.
A noisy reference of strength \(0<\delta(\chan C)<1\)
recovers the corresponding fraction of the unrestricted
bias, whereas a reference of unit strength recovers
the full unrestricted discrimination advantage.
Notably, the recovered fraction is independent of the
particular unknown channel, provided that its unrestricted
discrimination bias is nonzero.

\paragraph{Application to phase-sign calibration.}
As an application of Theorem~\ref{thm:reference-test},
we consider the task of identifying the sign of an
unknown phase rotation using a calibrated reference
under real measurement constraints.

Suppose the unknown channel is either \(\chan S_\theta\)
or \(\chan S_{-\theta}\), with equal prior probabilities,
where \(0\leq\theta\leq\pi/2\).
The corresponding unitary operators are
\[
S_{\pm\theta}
=
\ket0\bra0+e^{\pm i\theta}\ket1\bra1.
\]
Send the real probe
\[
\ket+
=
\frac{\ket0+\ket1}{\sqrt2}
\]
through the unknown channel.
The resulting states under the two hypotheses are
\[
\ket{\phi_{\pm\theta}}
=
\frac{\ket0+e^{\pm i\theta}\ket1}{\sqrt2},
\]
which satisfy
\[
\bra{\phi_{\pm\theta}}\sigma_y
\ket{\phi_{\pm\theta}}
=
\pm\sin\theta.
\]

Given a calibrated reference state
\(\tau_s=(\opid_2+s\sigma_y)/2\),
perform the real joint measurement
in Eq.~\eqref{eq:reference-joint-measurement}
on the output state and the reference state.
The corresponding expectation values are
\[
\tr\!\left[
(\sigma_y\otimes\sigma_y)
\bigl(
\ket{\phi_{\pm\theta}}\bra{\phi_{\pm\theta}}
\otimes\tau_s
\bigr)
\right]
=
\pm s\sin\theta.
\]
Consequently, the success probability of this protocol is
\begin{equation}
P_{\rm succ}^{\rm real}
(\chan S_\theta\mid\chan R_{\tau_s})
=
\frac12(1+s\sin\theta).
\label{eq:phase-sign-calibration}
\end{equation}
Since
\(\delta(\chan S_\theta)=\sin\theta\)
for \(0\leq\theta\leq\pi/2\),
this protocol achieves the optimal success probability
established in Theorem~\ref{thm:reference-test}.

For a fixed nonzero phase magnitude \(\theta\), the
discrimination bias is directly proportional to the
reference strength \(s\). The protocol can therefore
be used to compare the phase-reference quality of
different devices under the same real measurement
constraints.

These results demonstrate that dynamical imaginarity
is not only a resource to be quantified and manipulated
through superchannels, but also an operational reference
resource that enables discrimination advantages otherwise
inaccessible under real operations.

\section{Approximate one-shot manipulation and limits of discrimination}
\label{sec:dilution-bounds}

Exact synthesis is possible precisely at or above the reference-strength
threshold in Sec.~\ref{sec:dilution}. Below it, we seek the minimum
simulation error for a fixed strength, or the minimum strength for a
fixed error tolerance. We also ask whether the full discrimination
profile, which determines both exact strengths, determines this
resource--error trade-off. We derive general bounds, establish their
worst-case tightness, solve the phase-rotation example exactly, and
finally test the completeness of the profile.

\begin{definition}[Optimal one-shot dilution error]
\label{def:optimal-dilution-error}
For a target channel \(\chan N\in\CPTP(A)\), a reference
strength \(t\in[0,1]\), and a free superchannel class
\(\mathsf O\in\{\RSC,\MRSC\}\), the optimal one-shot
dilution error is defined as
\begin{equation}
e_t^{\mathsf O}(\chan N)
:=
\min_{\Theta\in\mathsf O}
\dd\bigl(\Theta[\chan F_t],\chan N\bigr),
\label{eq:optimal-dilution-error}
\end{equation}
where the source and target types of the superchannel
are fixed by \(\chan F_t\) and \(\chan N\), respectively.
\end{definition}

By Theorem~\ref{thm:dilution}, the reachable sets from
\(\chan F_t\) under \(\RSC\) and \(\MRSC\) coincide for
every \(t\in[0,1]\). Consequently,
\begin{equation}
e_t^{\RSC}(\chan N)
=
e_t^{\MRSC}(\chan N).
\label{eq:dilution-error-class-equivalence}
\end{equation}
We therefore omit the superscript and denote their
common value by \(e_t(\chan N)\).

Moreover, the exact reachability criterion in
Theorem~\ref{thm:dilution} gives the equivalent
characterization
\begin{equation}
e_t(\chan N)
=
\min_{\substack{
\chan L\in\CPTP(A)\\
c(\chan L)\leq t}}
\dd(\chan L,\chan N).
\label{eq:dilution-error-reachable-set}
\end{equation}
The optimization is thus over target-type channels rather than
superchannels. The smoothed cost is the inverse trade-off:

More precisely, for every \(\varepsilon\geq0\),
\begin{equation}
c_\varepsilon(\chan N)
=
\min\bigl\{
t\in[0,1]:
e_t(\chan N)\leq\varepsilon
\bigr\}.
\label{eq:smoothed-cost-error-relation}
\end{equation}
Since the reachable sets are nested with respect to
the reference strength, \(e_t(\chan N)\) is
nonincreasing in \(t\). In fact, Appendix~\ref{app:smoothing}
shows that for \(0\leq t_1\leq t_2\leq1\),
\[
0\leq e_{t_1}(\chan N)-e_{t_2}(\chan N)
\leq (t_2-t_1)/2.
\]
Thus the error curve is continuous and \(1/2\)-Lipschitz in strength.
Together with the attainment of the minima, this gives
the equivalent relation
\begin{equation}
c_\varepsilon(\chan N)\leq t
\quad\Longleftrightarrow\quad
e_t(\chan N)\leq\varepsilon.
\label{eq:cost-error-equivalence}
\end{equation}
This relation allows bounds on the optimal dilution
error to be translated directly into bounds on the
smoothed dilution cost, and conversely.

The compactness argument in Theorem~\ref{thm:dilution}
ensures that the minima in
Eqs.~\eqref{eq:dilution-error-reachable-set}
and~\eqref{eq:smoothed-cost-error-relation} are attained.
In particular, the exact reachability criterion implies
\begin{equation}
e_t(\chan N)=0
\quad\Longleftrightarrow\quad
t\geq c(\chan N),
\label{eq:zero-dilution-error}
\end{equation}
and hence
\[
c_0(\chan N)=c(\chan N).
\]
For fixed \(t\), the optimization in
Eq.~\eqref{eq:dilution-error-reachable-set}
admits an SDP formulation, as described in
Appendix~\ref{app:smoothing}, specifically
Eq.~\eqref{eq:fixed-strength-error-sdp}.
The smoothed dilution cost can consequently be computed
to a prescribed numerical accuracy by searching over
the reference strength and solving the corresponding
fixed-strength SDP.

Throughout this section, the simulation error is measured
by the diamond distance, which accounts for the action
of the channel on arbitrary joint input states, including
those entangled with an auxiliary reference system.

\subsection{Profile bounds and constructive dilution}

The full discrimination profile gives a lower bound on dilution
error, while attenuation of the conjugation-odd component yields a
constructive upper bound. These bounds also constrain the smoothed
cost.

\begin{proposition}[Two-sided approximate dilution bounds]
\label{prop:dil-bounds}
Let \(\chan N\in\CPTP(A)\) be a nonreal target channel,
and write \(d=\delta(\chan N)>0\) and \(c=c(\chan N)\).
For \(t\in[0,1]\) and \(\varepsilon\geq0\), the optimal
one-shot dilution error satisfies
\begin{equation}
\frac{(d-t)_+}{2}
\leq \frac{f_{\chan N}(t)-t}{2}
\leq e_t(\chan N)
\leq \frac{d}{2}(1-t/c)_+,
\label{eq:noise-bounds}
\end{equation}
where \((z)_+:=\max\{z,0\}\).
The corresponding smoothed dilution cost satisfies
\begin{equation}
\begin{aligned}
(d-2\varepsilon)_+
&\leq
\min\{t\in[0,1]:
f_{\chan N}(t)-t\leq2\varepsilon\}\\
&\leq c_\varepsilon(\chan N)
\leq c(1-2\varepsilon/d)_+.
\end{aligned}
\label{eq:cost-bounds}
\end{equation}
These bounds hold for both \(\RSC\) and \(\MRSC\).

For a real target channel, both \(e_t(\chan N)\) and
\(c_\varepsilon(\chan N)\) vanish.
If \(d=c>0\), all inequalities in
Eqs.~\eqref{eq:noise-bounds} and~\eqref{eq:cost-bounds}
are saturated, yielding
\begin{equation}
e_t(\chan N)=\frac{(d-t)_+}{2},
\qquad
c_\varepsilon(\chan N)=(d-2\varepsilon)_+.
\label{eq:reversible-approximate-dilution}
\end{equation}
In particular, the expressions in
Eq.~\eqref{eq:reversible-approximate-dilution}
hold for every standard reference channel \(\chan F_s\),
with \(d=c=s\).
\end{proposition}

\paragraph{Profile-based lower bound.}
The lower bound in Eq.~\eqref{eq:noise-bounds} follows
from the monotonicity of the discrimination profile under
free superchannels and its continuity with respect to
the diamond distance.
In particular, for any two channels of the same type,
the discrimination profile satisfies
\[
|f_{\chan N}(x)-f_{\chan L}(x)|
\leq 2\dd(\chan N,\chan L),
\qquad x\in[0,1].
\]
Moreover, every channel \(\chan L\) reachable from
\(\chan F_t\) under either \(\RSC\) or \(\MRSC\) satisfies
\[
f_{\chan L}(x)
\leq f_{\chan F_t}(x)
=\max\{t,x\}.
\]
Combining these two properties gives
\[
2\dd(\chan N,\chan L)
\geq f_{\chan N}(x)-\max\{t,x\}
\]
for every \(x\in[0,1]\).
Minimizing over all reachable channels and maximizing
over the prior bias therefore yields
\begin{equation}
e_t(\chan N)
\geq
\frac12\max_{0\leq x\leq1}
\bigl[f_{\chan N}(x)-\max\{t,x\}\bigr].
\label{eq:profile-pointwise-lower-bound}
\end{equation}

Since \(f_{\chan N}\) is nondecreasing and
\(1\)-Lipschitz with respect to the prior bias,
the strongest bound obtained from these pointwise
profile constraints is attained at \(x=t\).
Specifically, for \(x\leq t\), monotonicity gives
\[
f_{\chan N}(x)-t
\leq f_{\chan N}(t)-t,
\]
whereas for \(x\geq t\), the Lipschitz property gives
\[
f_{\chan N}(x)-x
\leq f_{\chan N}(t)-t.
\]
Consequently,
\[
\max_{0\leq x\leq1}
\bigl[f_{\chan N}(x)-\max\{t,x\}\bigr]
=f_{\chan N}(t)-t,
\]
which establishes the profile-based lower bound
\[
e_t(\chan N)
\geq\frac{f_{\chan N}(t)-t}{2}.
\]

Furthermore, since
\[
f_{\chan N}(t)\geq\max\{d,t\},
\]
the profile-based lower bound is never weaker than
the lower bound based solely on the optimal
distillation strength:
\[
\frac{f_{\chan N}(t)-t}{2}
\geq\frac{(d-t)_+}{2}.
\]

\paragraph{Constructive upper bound.}
To establish an achievable upper bound, we construct
an explicit approximation to the target channel by
preserving its conjugation-even component and attenuating
its conjugation-odd component.
Using the decomposition in
Eq.~\eqref{eq:channel-conjugation-decomposition}, define
\[
\lambda_t:=\min\{1,t/c\}
\]
for a nonreal target channel with \(c=c(\chan N)>0\).
Consider the channel
\begin{equation}
\begin{aligned}
\chan L_t
&:=\chan N_{\mathrm r}
+\lambda_t\chan N_{\mathrm i}\\
&=
\frac{1+\lambda_t}{2}\chan N
+\frac{1-\lambda_t}{2}\conj{\chan N}.
\end{aligned}
\label{eq:constructive-dilution-channel}
\end{equation}
Since \(0\leq\lambda_t\leq1\), the channel
\(\chan L_t\) is a convex combination of two CPTP
channels and is therefore itself CPTP.

The corresponding conjugation-even and conjugation-odd
Choi components satisfy
\[
X_{\chan L_t}=X_{\chan N},
\qquad
Y_{\chan L_t}=\lambda_tY_{\chan N}.
\]
For \(0\leq t<c\), the exact dilution criterion in
Theorem~\ref{thm:dilution} gives
\[
\begin{aligned}
tX_{\chan L_t}+Y_{\chan L_t}
&=tX_{\chan N}+\frac{t}{c}Y_{\chan N}\\
&=\frac{t}{c}
\bigl(cX_{\chan N}+Y_{\chan N}\bigr)\\
&\succeq0.
\end{aligned}
\]
Hence, \(\chan L_t\) is reachable from \(\chan F_t\)
under both \(\RSC\) and \(\MRSC\).
For \(t\geq c\), we have \(\lambda_t=1\), so that
\(\chan L_t=\chan N\), which is exactly reachable.

The simulation error of this explicit construction
is given by
\begin{align*}
\dd(\chan N,\chan L_t)
&=\frac12\|\chan N-\chan L_t\|_\diamond\\
&=\frac{1-\lambda_t}{2}
\|\chan N_{\mathrm i}\|_\diamond\\
&=\frac{d}{2}(1-\lambda_t)\\
&=\frac{d}{2}(1-t/c)_+.
\end{align*}
Therefore,
\[
e_t(\chan N)
\leq\frac{d}{2}(1-t/c)_+,
\]
which establishes the constructive upper bound in
Eq.~\eqref{eq:noise-bounds}.

This construction provides an explicit approximate
dilution protocol with an analytically determined
simulation error. It does not, however, imply that
preserving the conjugation-even component is always
optimal.

Using the relation between the optimal dilution error
and the smoothed dilution cost in
Eq.~\eqref{eq:cost-error-equivalence}, the error bounds
in Eq.~\eqref{eq:noise-bounds} can be translated into
the corresponding cost bounds in
Eq.~\eqref{eq:cost-bounds}.
The complete argument is provided in
Appendix~\ref{app:noise-bounds}.

\paragraph{Operational interpretation of the profile bound.}
An important feature of the profile-based lower bound
is that it is strictly positive precisely when the
available reference strength is insufficient for
exact dilution.
Indeed, by Eq.~\eqref{eq:profile-dilution},
\[
f_{\chan N}(t)>t
\quad\Longleftrightarrow\quad
t<c(\chan N).
\]
In particular, in the regime
\[
\delta(\chan N)\leq t<c(\chan N),
\]
the profile-based lower bound certifies a strictly
positive dilution error even though the lower bound
\((\delta(\chan N)-t)_+/2\) vanishes.
Thus, the complete discrimination profile provides
resource conversion information that is not captured
by the optimal distillation strength alone.

The profile-based lower bound also admits a direct
operational interpretation in terms of biased
conjugate-channel discrimination.
Using Eq.~\eqref{eq:profile-discrimination}, we obtain
\begin{equation}
e_t(\chan N)
\geq
P_{\rm succ}(t;\chan N)-\frac{1+t}{2}.
\label{eq:dilution-discrimination-advantage}
\end{equation}
Here, \(P_{\rm succ}(t;\chan N)\) is the optimal
success probability for discriminating \(\chan N\)
from \(\conj{\chan N}\) with prior probabilities
\[
p_t=\frac{1+t}{2},
\qquad
q_t=\frac{1-t}{2}.
\]
Since \(p_t\geq q_t\), always guessing the more likely
hypothesis without using the unknown channel gives
a success probability of \((1+t)/2\).
The right-hand side of
Eq.~\eqref{eq:dilution-discrimination-advantage}
therefore quantifies the advantage of optimal
conjugate-channel discrimination over this blind-guessing
strategy.

Consequently, the minimum error incurred in synthesizing
a target channel from a reference of strength \(t\)
is at least the discrimination advantage of the
target channel at prior bias \(t\).

\paragraph{Diamond-smoothed generalized robustness.}
The preceding bounds also motivate the study of smoothed
resource measures in the resource theory of dynamical
imaginarity. The general framework of epsilon measures
was investigated by Luo \emph{et al.}~\cite{LuoEpsilon}, who studied the
smoothing of state-based resource measures, including the
qubit robustness of imaginarity, and defined a channel-level
extension using half the diamond norm. The definition of smoothing
is therefore not specific to the present work.

Following this framework, we consider the smoothing
of the generalized robustness of dynamical imaginarity
and investigate its relationship with the smoothed
one-shot dilution cost.

\begin{definition}[Diamond-smoothed generalized robustness]
\label{def:smoothed-robustness}
For a channel \(\chan N\in\CPTP(A)\) and an error
tolerance \(\varepsilon\geq0\), its diamond-smoothed
generalized robustness is defined as
\begin{equation}
R_{\mathrm g}^{\varepsilon}(\chan N)
:=
\min_{\substack{
\chan L\in\CPTP(A)\\
\dd(\chan L,\chan N)\leq\varepsilon}}
R_{\mathrm g}(\chan L).
\label{eq:smoothed-robustness-definition}
\end{equation}
\end{definition}

Operationally, \(R_{\mathrm g}^{\varepsilon}(\chan N)\)
quantifies the minimum amount of generalized robustness
guaranteed to remain in any channel within diamond
distance \(\varepsilon\) of the target channel.
The minimum in Eq.~\eqref{eq:smoothed-robustness-definition}
is attained because the feasible set is compact and
\(R_{\mathrm g}=\delta\) is continuous.

Although obtaining analytical expressions for
diamond-smoothed channel resource measures is generally
challenging, the equality between generalized robustness
and optimal distillation strength established in
Proposition~\ref{prop:robustness}, together with the
attenuation construction above, allows us to derive
an exact analytical expression valid for arbitrary
finite-dimensional quantum channels.

\begin{corollary}[Diamond-smoothed generalized robustness]
\label{cor:smoothed-robustness}
For every channel \(\chan N\in\CPTP(A)\) and
\(\varepsilon\geq0\), the diamond-smoothed generalized
robustness satisfies
\begin{equation}
\begin{aligned}
R_{\mathrm g}^{\varepsilon}(\chan N)
&=
\bigl(\delta(\chan N)-2\varepsilon\bigr)_+\\
&=
\bigl(R_{\mathrm g}(\chan N)-2\varepsilon\bigr)_+.
\end{aligned}
\label{eq:smoothed-robustness-exact}
\end{equation}
Moreover,
\begin{equation}
R_{\mathrm g}^{\varepsilon}(\chan N)
\leq
\min\bigl\{
t\in[0,1]:
f_{\chan N}(t)-t\leq2\varepsilon
\bigr\}
\leq
c_\varepsilon(\chan N).
\label{eq:smoothed-robustness-cost-hierarchy}
\end{equation}
\end{corollary}

The proof is provided in
Appendix~\ref{app:noise-bounds}.
Equation~\eqref{eq:smoothed-robustness-exact} gives a
channel-level counterpart of the trace-distance-smoothed
qubit imaginarity considered in
Ref.~\cite{LuoEpsilon}.
The state expression in Eq.~(58) of that reference must be
truncated at zero when the trace-distance ball intersects the free set.
Our channel formula includes this truncation and holds for all
finite-dimensional channel types and all \(\varepsilon\geq0\).
In particular, the generalized robustness decreases
linearly with the smoothing parameter until it vanishes
at
\[
\varepsilon=\frac{\delta(\chan N)}{2}.
\]

Furthermore,
Eq.~\eqref{eq:smoothed-robustness-cost-hierarchy}
provides a hierarchy of lower bounds on the smoothed
dilution cost.
The first bound is determined solely by the smoothed
generalized robustness, whereas the second incorporates
the information contained in the complete
conjugate-channel discrimination profile.
This is consistent with the general connection between
epsilon measures and one-shot resource dilution
established for state-based resource theories in
Ref.~\cite{LuoEpsilon}.

The ideal-gate cost in Eq.~\eqref{eq:copies-cost}
can also be expressed in terms of the smoothed generalized
robustness as
\begin{equation}
\left\lceil
\log_2\bigl(1+R_{\mathrm g}^{\varepsilon}(\chan N)\bigr)
\right\rceil.
\label{eq:copies-smoothed-robustness}
\end{equation}
However, the generalized robustness does not, in general,
determine the continuous dilution cost.
For instance, the phase rotation \(\chan S_\theta\)
in Corollary~\ref{cor:cost} satisfies
\[
R_{\mathrm g}(\chan S_\theta)=\sin\theta,
\qquad
c(\chan S_\theta)=1,
\]
for \(0<\theta\leq\pi/2\).
Thus, the exact continuous dilution cost can remain
maximal even when the generalized robustness is
arbitrarily small.

These results naturally raise two further questions:
how tight are the dilution bounds when the optimal
distillation strength and exact dilution cost are fixed?
More generally, does the complete discrimination profile
contain sufficient information to determine the optimal
approximate dilution error?
We address these questions in the following subsections.

\subsection{Sharp worst-case bounds at fixed strengths}

At fixed strengths \(0<d\leq c\leq1\), we ask whether a single
channel attains the upper bounds in Eqs.~\eqref{eq:noise-bounds}
and~\eqref{eq:cost-bounds} throughout the resource--error trade-off,
allowing the channel type to vary. We also ask whether those two
strengths determine individual-channel performance. The following
proposition establishes worst-case tightness and disproves individual
completeness.

\begin{proposition}[Sharp dilution bounds and incompleteness of exact strengths]
\label{prop:strength-incompleteness}

\emph{(i) Sharpness of the universal upper bounds.}
For every pair of strengths satisfying
\(0<d\leq c\leq1\), consider the flagged qutrit state
\begin{equation}
\rho_{d,c}
=
\frac{d}{c}\tau_c+
\left(1-\frac{d}{c}\right)\proj2,
\qquad
\tau_c=\frac12(\opid_2+c\sigma_y),
\label{eq:flagged-qutrit-state}
\end{equation}
where \(\tau_c\) is supported on the subspace
spanned by \(\ket0,\ket1\), and \(\proj2\) is an
orthogonal real flag.

The corresponding preparation channel
\(\chan N_{d,c}=\chan R_{\rho_{d,c}}\) satisfies
\[
\delta(\chan N_{d,c})=d,
\qquad
c(\chan N_{d,c})=c.
\]
Moreover, for every \(t\in[0,1]\) and
\(\varepsilon\geq0\),
\begin{equation}
\begin{aligned}
e_t(\chan N_{d,c})
&=
\max_{\substack{
\delta(\chan N)=d\\
c(\chan N)=c}}
e_t(\chan N)\\
&=
\frac{d}{2}(1-t/c)_+,
\end{aligned}
\label{eq:sharp-worst-case-error}
\end{equation}
and
\begin{equation}
\begin{aligned}
c_\varepsilon(\chan N_{d,c})
&=
\max_{\substack{
\delta(\chan N)=d\\
c(\chan N)=c}}
c_\varepsilon(\chan N)\\
&=
c(1-2\varepsilon/d)_+.
\end{aligned}
\label{eq:sharp-worst-case-cost}
\end{equation}
The maxima are taken over all finite-dimensional
channel types. For \(d=c=0\), both maxima are zero.

\medskip
\noindent
\emph{(ii) Incompleteness of the two exact strengths.}
There exist two preparation channels \(\chan N\)
and \(\chan M\) of the same type satisfying
\[
\delta(\chan N)=\delta(\chan M),
\qquad
c(\chan N)=c(\chan M),
\]
but
\[
e_t(\chan N)\neq e_t(\chan M)
\]
for some common reference strength \(t\in[0,1]\),
and
\[
c_\varepsilon(\chan N)
\neq c_\varepsilon(\chan M)
\]
for some common error tolerance \(\varepsilon\geq0\).

All statements hold under both \(\RSC\) and \(\MRSC\).
\end{proposition}

\begin{proof}
\emph{Flagged preparation.}
The weight \(d/c\) belongs to \((0,1]\), so the target is a state.
Conjugation fixes \(\proj2\) and leaves the qubit support invariant.
The weighted difference of the two hypotheses has the qubit block
\((d/c)(p_x\tau_c-q_x\bar\tau_c)\) and the orthogonal block
\((1-d/c)x\proj2\). A preparation channel gives the trace norm
of this block diagonal operator. The profile of \(\tau_c\) is
\(\max\{c,x\}\), as in Eq.~\eqref{eq:reference-profile} and the
preparation example of Sec.~\ref{sec:discrimination-profile}.
Trace norms add on the orthogonal blocks, which gives
\[
f_{\chan N_{d,c}}(x)
=\frac dc\max\{c,x\}+\left(1-\frac dc\right)x
=\begin{cases}
d+(1-d/c)x, & 0\leq x\leq c,\\
x, & c<x\leq1.
\end{cases}
\]
In particular \(f_{\chan N_{d,c}}(0)=d\) and
\(f_{\chan N_{d,c}}(x)-x=d(1-x/c)_+\). This excess is
positive exactly for \(x<c\), so Eq.~\eqref{eq:profile-strengths}
gives the two claimed strengths.

The profile lower bound in Eq.~\eqref{eq:noise-bounds}
is now \(d(1-t/c)_+/2\). The constructive upper bound in
the same equation gives the reverse inequality. When
\(0\leq\varepsilon<d/2\), solving \(e_t\leq\varepsilon\)
gives the least strength \(c(1-2\varepsilon/d)\).
For \(\varepsilon\geq d/2\), strength zero is feasible.
Proposition~\ref{prop:dil-bounds} upper-bounds both quantities
for every channel with these two strengths. The qutrit
preparation attains both bounds, proving the maxima over
the allowed channel types.

When \(d=c>0\) the flag has zero weight and the target
prepares the reference state embedded in the qutrit.
For \(c=1\), \(\tau_1=\omega_+\), so
\(\rho_{d,1}=d\omega_++(1-d)\proj2\) attains the universal
upper profile bound at fixed \(d\). At \(d=c=1\) this
reduces to the ideal program. The case \(d=c=0\) is the
class of real channels, which can be synthesized for free.

\emph{Equal strengths and different trade-offs.}
Set \(\chan N=\chan N_{3/5,1}\) and let
\(\chan M=\chan R_\psi\) prepare the pure state
\(\psi=\proj{\psi}\) for
\(\ket\psi=(3\ket0+i\ket1)/\sqrt{10}\)
in the same qutrit. Write \(\opid_2,\sigma_y,\sigma_z\)
for the identity and Pauli operators on the span of
\(\ket0,\ket1\), with zero extension on \(\ket2\).
On that subspace
\(\psi=(\opid_2+\tfrac35\sigma_y+\tfrac45\sigma_z)/2\).
The pure-state profile in Sec.~\ref{sec:discrimination-profile}
gives \(\delta(\chan M)=3/5\) and \(c(\chan M)=1\).
Embedding the state in the qutrit adds a zero
eigenvalue to each weighted difference and leaves
its trace norm unchanged. Thus both exact
strengths agree for the two preparations.

At \(t=1/2\), choose
\[
\sigma=\tfrac12(\opid_2+\tfrac25\sigma_y+\tfrac35\sigma_z),
\qquad
\kappa=\tfrac12(\opid_2+\tfrac45\sigma_y+\tfrac35\sigma_z).
\]
The Bloch vector of \(\kappa\) has unit length
and \(\sigma=\tfrac34\kappa+\tfrac14\bar\kappa\),
because conjugation changes the sign of \(\sigma_y\)
and fixes \(\sigma_z\). The golden simulation
in Eq.~\eqref{eq:golden-simulation} with program
target \(\chan R_\kappa\) therefore reaches
\(\chan R_\sigma\) exactly from \(\chan F_{1/2}\).
The same feasibility follows from the qubit
state-conversion criterion of
Ref.~\cite{WuStateConversion} for
\(\tau_{1/2}\to\sigma\) on the two-dimensional
subspace, followed by real embedding.

For trivial-input channels, diamond distance is
output trace distance. The difference \(\psi-\sigma\)
is \(\tfrac1{10}(\sigma_y+\sigma_z)\) on the
two-dimensional subspace, with eigenvalues
\(\pm\sqrt2/10\). Consequently,
\[
e_{1/2}(\chan M)
\leq \dd(\chan M,\chan R_\sigma)
=\frac{\sqrt2}{10}
<\frac3{20}
=e_{1/2}(\chan N).
\]
The strict inequality follows from \(2\sqrt2<3\).
For \(\varepsilon=\sqrt2/10\), the same feasible
preparation gives \(c_\varepsilon(\chan M)\leq1/2\),
whereas the flagged formula gives
\(c_\varepsilon(\chan N)=1-\sqrt2/3>1/2\).
The exact optimum for \(\chan M\) is unnecessary
for either separation.
\end{proof}

The two targets rule out a universal formula for
\(e_t\) or \(c_\varepsilon\) depending only on the
reference strength or error tolerance, respectively,
and the pair \((\delta,c)\). For the pure target
\(\chan M\) at \(t=1/2\), the best odd-component
attenuation in the construction of
Proposition~\ref{prop:dil-bounds} gives error \(3/20\).
The reachable state \(\sigma\) also changes the
conjugation-even component and achieves lower error.

\subsection{Optimal approximate synthesis of phase rotations}
\label{sec:phase-synthesis}

Although the universal upper bounds are worst-case tight, additional
channel structure can improve the approximation. We now solve the
optimization for a specific family.

Consider the qubit phase rotation channel
\begin{equation}
\chan S_\theta(Z)
=
S_\theta Z S_\theta^\dagger,
\qquad
S_\theta=\operatorname{diag}(1,e^{i\theta}).
\label{eq:phase-synthesis-target}
\end{equation}
As established in Corollary~\ref{cor:cost}, for
\(0<\theta\leq\pi/2\), its optimal distillation strength
and exact dilution cost are given by
\[
\delta(\chan S_\theta)=\sin\theta,
\qquad
c(\chan S_\theta)=1.
\]
Phase-channel imaginarity has also been studied in the context
of sequential order finding~\cite{YeShorImaginarity}; the question
here is instead optimal diamond-distance synthesis from one noisy
reference. Even a phase rotation with an arbitrarily small
nonzero phase requires an ideal reference channel for
exact synthesis. Allowing a nonzero simulation error,
however, makes it possible to use a weaker reference.

We show that the optimization over all reachable
simulator channels can be reduced exactly to a
two-dimensional geometric optimization problem.
Specifically, the optimal diamond error is determined
by the Euclidean distance from the target phase factor
\(e^{i\theta}\) to a filled ellipse whose shape is
controlled by the available reference strength.

\begin{proposition}[Optimal approximate phase-rotation synthesis]
\label{prop:phase-synthesis}
Let \(S_\theta=\operatorname{diag}(1,e^{i\theta})\),
with \(\theta\in\mathbb R\), and let \(\chan S_\theta\)
denote the associated qubit unitary channel.
For every reference strength \(t\in[0,1]\), the optimal
one-shot dilution error under either \(\RSC\) or
\(\MRSC\) is
\begin{equation}
e_t(\chan S_\theta)
=
\frac12
\min_{\substack{x,y\in\mathbb R\\x^2+y^2\leq1}}
\sqrt{
(\cos\theta-x)^2
+
(\sin\theta-t y)^2
}.
\label{eq:phase-ellipse}
\end{equation}
Moreover, the minimum is attained by a channel that
preserves the diagonal entries of qubit states and
multiplies their off-diagonal entries by conjugate
complex factors.

Equivalently, defining the set of feasible complex
multipliers by
\begin{equation}
\mathcal E_t
:=
\bigl\{
x+ity:
x,y\in\mathbb R,\ x^2+y^2\leq1
\bigr\},
\label{eq:phase-feasible-ellipse}
\end{equation}
we have
\begin{equation}
e_t(\chan S_\theta)
=
\frac12
\operatorname{dist}
\bigl(e^{i\theta},\mathcal E_t\bigr),
\label{eq:phase-geometric-distance}
\end{equation}
where \(\operatorname{dist}\) denotes the Euclidean
distance in the complex plane.
For \(t>0\), \(\mathcal E_t\) is a filled ellipse
with semiaxes \(1\) and \(t\), whereas
\(\mathcal E_0=[-1,1]\).
\end{proposition}

\begin{proof}
\emph{Converse.}
By Theorem~\ref{thm:dilution}, every channel
\(\chan L\) reachable from \(\chan F_t\) under
either \(\RSC\) or \(\MRSC\) can be expressed as
\begin{equation}
\chan L
=
p_t\chan P+q_t\conj{\chan P},
\label{eq:phase-reachable-channel}
\end{equation}
for some qubit channel \(\chan P\), where
\[
p_t=\frac{1+t}{2},
\qquad
q_t=\frac{1-t}{2}.
\]
This representation also holds for \(t=0\),
since every reachable channel is then real
and one may choose \(\chan P=\chan L\).

Importantly, at this stage \(\chan P\) is an
arbitrary qubit channel, with no assumption
that it preserves the diagonal entries or acts
as a phase-damping channel.

Consider the matrix element of its unnormalized
Choi operator
\[
z:=\bra{11}J_{\chan P}\ket{00}.
\]
Since \(J_{\chan P}\succeq0\), the corresponding
two-dimensional principal submatrix satisfies
\[
\begin{pmatrix}
\bra{00}J_{\chan P}\ket{00} & \bar z\\
z & \bra{11}J_{\chan P}\ket{11}
\end{pmatrix}
\succeq0.
\]
Its determinant is therefore nonnegative, giving
\[
|z|^2
\leq
\bra{00}J_{\chan P}\ket{00}
\bra{11}J_{\chan P}\ket{11}.
\]
Moreover, the trace-preserving marginal condition
\[
\tr_{A_1}J_{\chan P}=\opid_{A_0}
\]
and the nonnegativity of the diagonal entries
of \(J_{\chan P}\) imply
\[
0\leq\bra{00}J_{\chan P}\ket{00}\leq1,
\qquad
0\leq\bra{11}J_{\chan P}\ket{11}\leq1.
\]
Consequently,
\begin{equation}
|z|\leq1.
\label{eq:phase-choi-multiplier-bound}
\end{equation}

By Eq.~\eqref{eq:phase-reachable-channel},
the corresponding Choi matrix element of the
reachable channel \(\chan L\) is
\begin{equation}
\begin{aligned}
w
&:=\bra{11}J_{\chan L}\ket{00}\\
&=p_tz+q_t\bar z\\
&=\operatorname{Re}z
+it\operatorname{Im}z.
\end{aligned}
\label{eq:phase-attenuated-multiplier}
\end{equation}
Writing \(z=x+iy\), we obtain
\[
x^2+y^2\leq1,
\qquad
w=x+ity.
\]
Hence, the Choi matrix element \(w\) of every
reachable channel necessarily belongs to
\(\mathcal E_t\).

We next use this matrix element to derive a
lower bound on the full channel diamond error.
Consider the normalized maximally entangled state
\[
\ket{\Phi_2}
=
\frac{\ket{00}+\ket{11}}{\sqrt2}.
\]
Applying \(\chan S_\theta\) or \(\chan L\)
to its channel-input subsystem produces the
normalized Choi states
\[
j_{\chan S_\theta}=\frac{J_{\chan S_\theta}}2,
\qquad
j_{\chan L}=\frac{J_{\chan L}}2,
\]
respectively. Therefore,
\begin{equation}
\dd(\chan S_\theta,\chan L)
\geq
\frac12
\|j_{\chan S_\theta}-j_{\chan L}\|_1.
\label{eq:phase-choi-distance-bound}
\end{equation}

For the target phase rotation,
\[
\bra{11}J_{\chan S_\theta}\ket{00}
=e^{i\theta}.
\]
Define
\[
\Delta:=e^{i\theta}-w.
\]
If \(\Delta=0\), the desired lower bound
is immediate.
Otherwise, write
\[
\Delta=|\Delta|e^{i\varphi}
\]
and consider the Hermitian observable
\begin{equation}
W_\varphi
=
e^{-i\varphi}\ket{00}\bra{11}
+
e^{i\varphi}\ket{11}\bra{00}.
\label{eq:phase-choi-witness}
\end{equation}
This observable has eigenvalues \(+1\) and \(-1\)
on the span of \(\ket{00},\ket{11}\), and vanishes
on its orthogonal complement. Thus,
\[
W_\varphi=W_\varphi^\dagger,
\qquad
\|W_\varphi\|_\infty=1.
\]
By trace-norm duality,
\[
\begin{aligned}
\|j_{\chan S_\theta}-j_{\chan L}\|_1
&\geq
\left|
\tr\left[
W_\varphi
(j_{\chan S_\theta}-j_{\chan L})
\right]
\right|\\
&=
\frac12
\left|
e^{-i\varphi}\Delta
+
e^{i\varphi}\bar\Delta
\right|\\
&=
|\Delta|.
\end{aligned}
\]
Combining this inequality with
Eq.~\eqref{eq:phase-choi-distance-bound} gives
\begin{equation}
\dd(\chan S_\theta,\chan L)
\geq
\frac12|e^{i\theta}-w|.
\label{eq:phase-multiplier-lower-bound}
\end{equation}
Since \(w\in\mathcal E_t\) for every reachable
channel \(\chan L\), minimizing over all such
channels yields
\begin{equation}
e_t(\chan S_\theta)
\geq
\frac12
\min_{w\in\mathcal E_t}
|e^{i\theta}-w|.
\label{eq:phase-ellipse-converse}
\end{equation}

\medskip
\noindent
\emph{Achievability.}
We now construct a family of channels that
attains the preceding lower bound.

For every complex number \(z\) satisfying
\(|z|\leq1\), define the linear map
\(\chan P_z\) by
\begin{equation}
\chan P_z
\left(
\begin{pmatrix}
a&b\\
c&d
\end{pmatrix}
\right)
=
\begin{pmatrix}
a&\bar z b\\
zc&d
\end{pmatrix}.
\label{eq:phase-multiplier-channel}
\end{equation}
The map preserves the diagonal entries and
multiplies the \(\ket1\bra0\) entry by \(z\)
and its adjoint by \(\bar z\).

Its unnormalized Choi operator, in the
computational basis, is
\begin{equation}
J_{\chan P_z}
=
\begin{pmatrix}
1&0&0&\bar z\\
0&0&0&0\\
0&0&0&0\\
z&0&0&1
\end{pmatrix}.
\label{eq:phase-multiplier-choi}
\end{equation}
The eigenvalues of its nontrivial
two-dimensional block are \(1+|z|\) and
\(1-|z|\).
Thus, \(J_{\chan P_z}\succeq0\) whenever
\(|z|\leq1\).
Furthermore,
\[
\tr_{A_1}J_{\chan P_z}
=
\opid_{A_0}.
\]
It follows that \(\chan P_z\) is CPTP
for every \(z\) in the closed unit disk.

Let
\[
w=x+ity\in\mathcal E_t,
\qquad
z=x+iy,
\]
where \(x^2+y^2\leq1\).
By Theorem~\ref{thm:dilution}, the channel
\begin{equation}
\chan L_w
:=
p_t\chan P_z+q_t\conj{\chan P_z}
\label{eq:phase-achievable-channel}
\end{equation}
is reachable from \(\chan F_t\).
Since
\[
p_tz+q_t\bar z=w,
\]
the reachable channel acts as
\[
\chan L_w
\left(
\begin{pmatrix}
a&b\\
c&d
\end{pmatrix}
\right)
=
\begin{pmatrix}
a&\bar w b\\
wc&d
\end{pmatrix}.
\]
Hence, every point in \(\mathcal E_t\)
corresponds to a reachable complex-multiplier
channel.

It remains to compute its full diamond distance
to the target channel.
Define the Hermiticity-preserving map
\[
\chan D:=\frac{\id-\chan Z}{2},
\]
where \(\chan Z\) denotes Pauli-\(Z\) conjugation,
\[
\chan Z(X)=\sigma_zX\sigma_z.
\]
The map \(\chan D\) removes the diagonal entries
and preserves the off-diagonal entries:
\[
\chan D
\left(
\begin{pmatrix}
a&b\\
c&d
\end{pmatrix}
\right)
=
\begin{pmatrix}
0&b\\
c&0
\end{pmatrix}.
\]

Write
\[
e^{i\theta}-w=re^{i\varphi},
\qquad
r=|e^{i\theta}-w|.
\]
For \(r>0\), direct comparison of the matrix
elements gives
\begin{equation}
\chan S_\theta-\chan L_w
=
r\,\chan S_\varphi\circ\chan D.
\label{eq:phase-difference-factorization}
\end{equation}
Since unitary postprocessing preserves the
diamond norm,
\[
\|\chan S_\theta-\chan L_w\|_\diamond
=
r\|\chan D\|_\diamond.
\]
Moreover,
\[
\|\chan D\|_\diamond
=
\frac12\|\id-\chan Z\|_\diamond
=1.
\]
The last equality follows because the identity
channel and Pauli-\(Z\) conjugation are perfectly
distinguishable using the real probe \(\ket+\):
\[
\id(\proj+)=\proj+,
\qquad
\chan Z(\proj+)=\proj-,
\]
where \(\ket+\) and \(\ket-\) are orthogonal.

Consequently,
\begin{equation}
\dd(\chan S_\theta,\chan L_w)
=
\frac12|e^{i\theta}-w|.
\label{eq:phase-exact-multiplier-distance}
\end{equation}
The same equality trivially holds for \(r=0\).

Since every \(w\in\mathcal E_t\) is achievable,
we obtain
\[
e_t(\chan S_\theta)
\leq
\frac12
\min_{w\in\mathcal E_t}|e^{i\theta}-w|.
\]
Together with Eq.~\eqref{eq:phase-ellipse-converse},
this proves
\[
e_t(\chan S_\theta)
=
\frac12
\min_{w\in\mathcal E_t}|e^{i\theta}-w|.
\]
Substituting \(w=x+ity\) gives
Eq.~\eqref{eq:phase-ellipse}.
Since \(\mathcal E_t\) is compact, the minimum
is attained. The corresponding reachable
channel \(\chan L_w\) provides an optimal
approximate synthesis protocol.
\end{proof}

\paragraph{Computational characterization of the optimal synthesis error.}
Proposition~\ref{prop:phase-synthesis} reduces
the optimization over all reachable simulator
channels to a two-dimensional convex optimization
problem. In the nontrivial parameter regime
\(0<t<1\) and \(0<\theta<\pi/2\), this geometric
optimization can be further reduced to solving
a single scalar equation.

Writing \(w=x+iv\), the feasible ellipse is
equivalently given by
\[
\mathcal E_t
=
\left\{
x+iv:
x,v\in\mathbb R,\
x^2+\frac{v^2}{t^2}\leq1
\right\}.
\]
The corresponding optimization problem is
\begin{equation}
\begin{aligned}
\min_{x,v\in\mathbb R}\quad&
\frac12
\left[
(x-\cos\theta)^2
+
(v-\sin\theta)^2
\right]\\
\text{subject to}\quad&
x^2+\frac{v^2}{t^2}\leq1.
\end{aligned}
\label{eq:phase-ellipse-optimization}
\end{equation}
Because
\[
\cos^2\theta+\frac{\sin^2\theta}{t^2}>1,
\]
the target point lies strictly outside the
feasible ellipse. The unique optimal point
therefore lies on its boundary.

Introducing the Lagrangian
\[
\begin{aligned}
\mathcal L(x,v,\lambda)
={}&
\frac12
\left[
(x-\cos\theta)^2
+
(v-\sin\theta)^2
\right]\\
&+
\frac{\lambda}{2}
\left(
x^2+\frac{v^2}{t^2}-1
\right),
\end{aligned}
\]
the stationarity conditions give
\[
\begin{aligned}
x-\cos\theta+\lambda x&=0,\\
v-\sin\theta+\frac{\lambda}{t^2}v&=0.
\end{aligned}
\]
Consequently, the optimal complex multiplier
\(w_*=x_*+iv_*\) satisfies
\begin{equation}
x_*=\frac{\cos\theta}{1+\lambda_*},
\qquad
v_*=\frac{t^2\sin\theta}{t^2+\lambda_*},
\label{eq:phase-optimal-multiplier}
\end{equation}
where \(\lambda_*>0\) is determined by the
active ellipse constraint.

Substituting these expressions into
\(x_*^2+v_*^2/t^2=1\) yields
\begin{equation}
\frac{\cos^2\theta}{(1+\lambda_*)^2}
+
\frac{t^2\sin^2\theta}{(t^2+\lambda_*)^2}
=1.
\label{eq:phase-lagrange-equation}
\end{equation}
The left-hand side is continuous and strictly
decreasing for \(\lambda_*\geq0\).
Its value at \(\lambda_*=0\) is strictly greater
than one, and it tends to zero as
\(\lambda_*\to\infty\).
Hence, Eq.~\eqref{eq:phase-lagrange-equation}
admits a unique positive solution.

Using Eq.~\eqref{eq:phase-optimal-multiplier},
we obtain
\[
\begin{aligned}
\cos\theta-x_*
&=
\frac{\lambda_*\cos\theta}{1+\lambda_*},\\
\sin\theta-v_*
&=
\frac{\lambda_*\sin\theta}{t^2+\lambda_*}.
\end{aligned}
\]
The optimal dilution error can therefore be
expressed as
\begin{equation}
e_t(\chan S_\theta)
=
\frac{\lambda_*}{2}
\sqrt{
\frac{\cos^2\theta}{(1+\lambda_*)^2}
+
\frac{\sin^2\theta}{(t^2+\lambda_*)^2}
}.
\label{eq:phase-optimal-error-scalar}
\end{equation}
Thus, the optimal approximate synthesis error
for phase rotations can be evaluated by solving
a one-dimensional monotone equation, without
performing a general channel-level SDP.

The boundary cases follow directly from
Eq.~\eqref{eq:phase-ellipse}.
For \(t=0\), the feasible ellipse degenerates
to the real interval \([-1,1]\), giving
\[
e_0(\chan S_\theta)
=
\frac{|\sin\theta|}{2}.
\]
For \(t=1\), the target phase factor belongs
to the feasible unit disk, and hence
\[
e_1(\chan S_\theta)=0.
\]
For \(\theta=0\), the target is real and
\(e_t(\chan S_0)=0\).
For \(\theta=\pi/2\), the target has
\(\delta(\chan S_{\pi/2})=c(\chan S_{\pi/2})=1\),
and
\[
e_t(\chan S_{\pi/2})
=
\frac{1-t}{2}.
\]

\paragraph{Strict suboptimality of conjugation-odd attenuation.}
The geometric characterization also makes it
possible to determine when the constructive
upper bound in Proposition~\ref{prop:dil-bounds}
is strictly suboptimal.

For \(0<\theta\leq\pi/2\), the exact dilution
cost of \(\chan S_\theta\) is one.
The conjugation-odd attenuation construction
therefore gives the reachable channel
\[
\chan S_{\theta,\mathrm{att}}
=
\frac{1+t}{2}\chan S_\theta
+
\frac{1-t}{2}\conj{\chan S_\theta}.
\]
Its complex multiplier is
\begin{equation}
w_{\mathrm{att}}
=
\cos\theta+it\sin\theta.
\label{eq:phase-attenuation-multiplier}
\end{equation}
By Eq.~\eqref{eq:phase-exact-multiplier-distance},
its simulation error is
\begin{equation}
\begin{aligned}
\dd(\chan S_\theta,\chan S_{\theta,\mathrm{att}})
&=
\frac12|e^{i\theta}-w_{\mathrm{att}}|\\
&=
\frac{(1-t)\sin\theta}{2}.
\end{aligned}
\label{eq:phase-attenuation-error}
\end{equation}

We now show that this approximation is strictly
suboptimal throughout the parameter regime
\(0<t<1\) and \(0<\theta<\pi/2\).

Parameterize the boundary of the feasible
ellipse by
\[
w(\phi)=\cos\phi+it\sin\phi.
\]
The squared Euclidean distance from the
target phase factor to this point is
\begin{equation}
g(\phi)
=
(\cos\theta-\cos\phi)^2
+
(\sin\theta-t\sin\phi)^2.
\label{eq:phase-boundary-distance}
\end{equation}
The conjugation-odd attenuation construction
corresponds to the choice \(\phi=\theta\).

Differentiating gives
\[
\begin{aligned}
g'(\phi)
={}&
2(\cos\theta-\cos\phi)\sin\phi\\
&-
2t(\sin\theta-t\sin\phi)\cos\phi.
\end{aligned}
\]
Evaluating this derivative at \(\phi=\theta\),
we obtain
\begin{equation}
g'(\theta)
=
-2t(1-t)\sin\theta\cos\theta
<0
\label{eq:phase-strict-improvement-derivative}
\end{equation}
for \(0<t<1\) and \(0<\theta<\pi/2\).

Consequently, there exists a sufficiently
small positive increment \(h\) such that
\[
g(\theta+h)<g(\theta).
\]
Since \(w(\theta+h)\) also belongs to the
feasible ellipse, Proposition~\ref{prop:phase-synthesis}
implies
\begin{equation}
e_t(\chan S_\theta)
<
\frac{(1-t)\sin\theta}{2}
\label{eq:phase-strict-improvement}
\end{equation}
for every \(0<t<1\) and \(0<\theta<\pi/2\).

Thus, for every nontrivial reference strength
and every intermediate phase angle, the
conjugation-odd attenuation construction
fails to attain the globally optimal
approximate synthesis error.

The geometric reason is that the attenuation
construction preserves the real part of the
target multiplier, whereas the Euclidean
projection onto the feasible ellipse is
generally allowed to change both its real
and imaginary parts.
In terms of the conjugation decomposition
of quantum channels, the optimal approximation
may therefore require modifying both the
conjugation-even and conjugation-odd components.

\paragraph{An explicit example.}
Consider \(t=1/2\) and \(\theta=\pi/4\).
The point
\[
w=\frac35+\frac25i
\]
belongs to \(\mathcal E_{1/2}\), since it
corresponds to
\[
x=\frac35,\qquad y=\frac45,
\qquad x^2+y^2=1.
\]
Its squared Euclidean distance from the
target phase factor is
\[
\begin{aligned}
|e^{i\pi/4}-w|^2
&=
\left(\frac1{\sqrt2}-\frac35\right)^2+
\left(\frac1{\sqrt2}-\frac25\right)^2\\
&=
\frac{38}{25}-\sqrt2\\
&<
\frac18.
\end{aligned}
\]
Here, \(1/8\) is the squared Euclidean
distance obtained from the conjugation-odd
attenuation construction.

Consequently,
\begin{equation}
e_{1/2}(\chan S_{\pi/4})
\leq
\frac12\sqrt{\frac{38}{25}-\sqrt2}
<
\frac{\sqrt2}{8},
\label{eq:phase-explicit-improvement}
\end{equation}
where the rightmost quantity is the constructive
upper bound in Proposition~\ref{prop:dil-bounds}.

This example illustrates the general strict
inequality in Eq.~\eqref{eq:phase-strict-improvement}.
The improvement is not restricted to a
particular numerical instance, but is a
systematic consequence of the geometry of
the reachable phase multipliers.

The exact geometric characterization obtained
here demonstrates that structural information
about a target channel can lead to approximate
dilution protocols that outperform constructions
based solely on its distillation strength and
exact dilution cost.
This naturally raises the question of whether
the additional information contained in the
complete conjugate-channel discrimination
profile is sufficient to determine the optimal
approximate dilution error.
We address this question in the following
subsection.

\subsection{Incompleteness of the full discrimination profile}
\label{sec:profile-incompleteness}

The exact strengths determine worst-case dilution performance, but
not individual-channel performance. The full profile contains more
information and supplies the stronger lower bound in
Proposition~\ref{prop:dil-bounds}. Does equality of full profiles
imply equality of the optimal dilution errors and smoothed costs?
More generally, is pointwise profile dominance sufficient for exact
free conversion, as it is necessary by profile monotonicity?

Binary tests are known to be incomplete for general quantum state
comparison~\cite{JencovaBinary,Matsumoto,VanLuijkWilming}. General
channel comparison incorporates a common simulator and uniform
channel error~\cite{Gour2019,Jencova2021general,WangWildeChannelBoxes};
see also the recent second-order results on classical channel
dichotomies with non-signalling assistance~\cite{OufkirBertaDichotomies}.
We give a quantitative counterexample with the additional constraints
of conjugate hypotheses and identical optimized profiles for channels
of the same type, separating both noisy-reference dilution and the
exact free conversion order.

\begin{proposition}[Incompleteness of the conjugate-discrimination profile]
\label{prop:profile-incompleteness}
For every \(0<d,s<1\), there exist two entanglement-breaking
channels \(\chan A=\chan A_{d,s}\) and \(\chan B=\chan B_{d,s}\)
from a qubit to a five-dimensional system with the following
properties.

\emph{(i) Identical discrimination profiles.}
For every \(x\in[0,1]\),
\begin{equation}
 f_{\chan A}(x)=f_{\chan B}(x),\qquad
 \begin{aligned}
 \delta(\chan A)&=\delta(\chan B)=d,\\
 c(\chan A)&=c(\chan B)=1.
 \end{aligned}
\label{eq:profile-identical-strengths}
\end{equation}

\emph{(ii) Different approximate dilution performances.}
Let \(H=\sqrt{d^2+(1-d^2)s^2}\) and
\(\varepsilon_*=(H-s)/2\). Then
\begin{equation}
\begin{aligned}
 e_s(\chan A)&=\varepsilon_*<e_s(\chan B),\\
 c_{\varepsilon_*}(\chan A)&=s<c_{\varepsilon_*}(\chan B).
\end{aligned}
\label{eq:profile-strict-order}
\end{equation}
Both statements hold under either \(\RSC\) or \(\MRSC\).

\emph{(iii) Strict resource conversion order.}
\begin{equation}
 \chan B\xrightarrow{\RSC}\chan A,\qquad
 \chan A\overset{\MRSC}{\nrightarrow}\chan B.
\label{eq:profile-conversion-order}
\end{equation}
Consequently, pointwise profile dominance is not sufficient
for exact conversion under either class, and equality of
full profiles does not imply free interconvertibility.
\end{proposition}

\begin{proof}
\emph{Step 1: Discrimination and dilution of classical--quantum channels.}
Write \(f_\rho=f_{\chan R_\rho}\). For a channel
\(\chan T(X)=\sum_j X_{jj}\rho_j\) that measures in the
computational basis and prepares a state, we have
\begin{equation}
\begin{aligned}
 f_{\chan T}(x)&=\max_j f_{\rho_j}(x),\\
 e_t(\chan T)&=\max_j e_t(\chan R_{\rho_j}).
\end{aligned}
\label{eq:profile-cq-max}
\end{equation}
The corresponding smoothed-cost identity
\(c_\varepsilon(\chan T)=\max_j c_\varepsilon(\chan R_{\rho_j})\)
follows from these error curves; see
Eq.~\eqref{eq:profile-cq-cost-max} in
Appendix~\ref{app:profile-details}.
Indeed, for any joint input state \(\eta\) with an arbitrary
reference, the diagonal blocks \(R_j=\bra j\eta\ket j\) on the
reference are positive and satisfy \(\sum_j\tr R_j=1\).
The weighted output difference, with the output subsystem
ordered first, is
\[
 \sum_j(p_x\rho_j-q_x\bar\rho_j)\otimes R_j.
\]
The triangle inequality and multiplicativity of the trace
norm on tensor products give
\[
\begin{aligned}
 &\left\|\sum_j(p_x\rho_j-q_x\bar\rho_j)\otimes R_j\right\|_1\\
 &\quad\leq\sum_j f_{\rho_j}(x)\tr R_j
 \leq\max_j f_{\rho_j}(x).
\end{aligned}
\]
A computational-basis input attaining the largest individual
norm saturates this bound. Since the diamond norm of a
Hermiticity-preserving map can be optimized over joint
states, this proves the first equality.

For the second equality, let \(\chan L\) be any reachable
approximation to \(\chan T\), not necessarily a
classical--quantum channel. Fixing its input to \(\proj j\)
by real preprocessing gives a reachable preparation of
\(\chan L(\proj j)\). Contractivity of the diamond distance
therefore implies
\[
 e_t(\chan R_{\rho_j})\leq\dd(\chan T,\chan L).
\]
Taking the maximum over \(j\) and minimizing over \(\chan L\)
proves one direction of the second equality.
Conversely, by Theorem~\ref{thm:dilution}, choose an optimal
approximation \(\sigma_j=p_t\kappa_j+q_t\bar\kappa_j\)
to each \(\rho_j\) at the same strength \(t\), where
\(\kappa_j\) is a state. At \(t=0\), the approximations
are real and one can take \(\kappa_j=\sigma_j\).
Define the single CPTP program channel
\[
 \chan K(X)=\sum_j X_{jj}\kappa_j.
\]
Then \(\chan L=p_t\chan K+q_t\conj{\chan K}\) is reachable
with one reference call in total and satisfies
\(\chan L(X)=\sum_j X_{jj}\sigma_j\).
Applying the diagonal-block argument to the differences
\(\rho_j-\sigma_j\) gives
\[
 \dd(\chan T,\chan L)=\max_j\tfrac12\|\rho_j-\sigma_j\|_1
 =\max_j e_t(\chan R_{\rho_j}).
\]
This proves Eq.~\eqref{eq:profile-cq-max}.

\medskip\noindent
\emph{Step 2: Flagged preparations.}
Consider \(\Omega=\bigoplus_j w_j\tau_{v_j}\) on mutually
orthogonal computational subspaces, with probability
weights \(w_j\) and \(0\leq v_j\leq1\).
A block with \(v_j=0\) may instead be a one-dimensional
real flag. Then
\begin{equation}
\begin{aligned}
 f_\Omega(x)&=\sum_j w_j\max\{v_j,x\},\\
 e_t(\chan R_\Omega)&=\tfrac12\sum_j w_j(v_j-t)_+\\
 &=\tfrac12[f_\Omega(t)-t].
\end{aligned}
\label{eq:profile-flagged-error}
\end{equation}
The two eigenvalues in each qubit block of the weighted
difference are \(w_j(x\pm v_j)/2\), while a real flag
contributes \(w_jx\). Additivity of the trace norm over
orthogonal blocks gives the first equality.

For achievability of the error bound, consider
\begin{equation}
 \Omega_t=\bigoplus_j w_j\tau_{\min\{v_j,t\}},
\label{eq:profile-flagged-approximation}
\end{equation}
where one-dimensional real flags are left unchanged.
This state can be prepared using one reference \(\chan F_t\):
choose a block with probability \(w_j\), extract the reference
state \(\tau_t\), reduce its strength to \(\min\{v_j,t\}\)
by a real randomization of the sign of its imaginary component,
and embed it in the corresponding subspace. Real flags can
be prepared directly. When \(t=0\), all output blocks are real
and can be prepared for free. The error is
\[
\begin{aligned}
 \dd(\chan R_\Omega,\chan R_{\Omega_t})
 &=\tfrac12\|\Omega-\Omega_t\|_1\\
 &=\tfrac12\sum_j w_j(v_j-t)_+\\
 &=\tfrac12[f_\Omega(t)-t].
\end{aligned}
\]
This coincides with the lower bound of
Proposition~\ref{prop:dil-bounds}, establishing the second
identity in Eq.~\eqref{eq:profile-flagged-error}.

\medskip\noindent
\emph{Step 3: Two channels with a common profile.}
Put \(z=\sqrt{1-d^2}\), \(Y=\sigma_y\), \(Z=\sigma_z\),
and define
\[
 \psi_d=\tfrac12(\opid_2+dY+zZ),\qquad
 h_d(x)=\sqrt{d^2+z^2x^2},\qquad H=h_d(s).
\]
Since \(d^2+z^2=1\), the state \(\psi_d\) is pure.
The weighted difference has eigenvalues
\((x\pm h_d(x))/2\), so \(f_{\psi_d}=h_d\) because
\(h_d(x)\geq x\).
Set
\[
 a=\frac{H-d}{s},\qquad b=\frac{1-H}{1-s},\qquad
 (w_0,w_1,w_2)=(a,b-a,1-b).
\]
Since \(h_d''(x)=d^2z^2/h_d(x)^3>0\), the two consecutive
secant slopes satisfy \(a<b\). Also \(H>d\) and
\(s<H<1\), hence \(0<a<b<1\). The three positive
weights sum to one.
In the basis blocks \((0,1)\oplus(2,3)\oplus(4)\), define
\begin{equation}
 \Omega_{d,s}=w_1\tau_s\oplus w_2\tau_1\oplus w_0,
\label{eq:profile-five-dimensional-state}
\end{equation}
where the final scalar block represents the real flag
on \(\ket4\).
By Eq.~\eqref{eq:profile-flagged-error}, its profile is
\begin{equation}
\begin{aligned}
 g_{d,s}(x)&=w_0x+w_1\max\{s,x\}+w_2\\
 &=\begin{cases}
 d+ax,&0\leq x\leq s,\\
 1-b+bx,&s\leq x\leq1.
 \end{cases}
\end{aligned}
\label{eq:profile-common-envelope}
\end{equation}
This is the piecewise linear interpolation of \(h_d\)
at \(0,s,1\). Strict convexity implies
\(g_{d,s}(x)\geq h_d(x)\) for all \(x\in[0,1]\), with
equality precisely at \(x=0,s,1\).

Let \(\widetilde\psi_d=\psi_d\oplus0_3\) denote the real
isometric embedding of \(\psi_d\) in the first qubit block.
Define
\begin{equation}
\begin{aligned}
 \chan A_{d,s}(X)&=\tr(X)\Omega_{d,s},\\
 \chan B_{d,s}(X)&=X_{00}\Omega_{d,s}+X_{11}\widetilde\psi_d.
\end{aligned}
\label{eq:profile-channel-construction}
\end{equation}
Both channels can be implemented by measuring a qubit in
the same real computational basis and preparing normalized
five-dimensional states. They are CPTP and
entanglement breaking. Real embedding leaves the trace norm
of the weighted state difference unchanged. Hence,
Eq.~\eqref{eq:profile-cq-max} gives
\[
 f_{\chan A}(x)=g_{d,s}(x)=
 \max\{g_{d,s}(x),h_d(x)\}=f_{\chan B}(x).
\]
The common profile starts at \(d\) and exceeds \(x\) for
\(x<1\), since its two slopes are strictly smaller than
one and it ends at one. Equation~\eqref{eq:profile-strengths}
therefore gives the claimed exact strengths.
Furthermore,
\begin{equation}
 e_t(\chan A)=\tfrac12[g_{d,s}(t)-t],
 \qquad e_s(\chan A)=\varepsilon_*.
\label{eq:profile-exact-error-A}
\end{equation}

\medskip\noindent
\emph{Step 4: Strict separation of the optimal errors.}
Real isometric embedding preserves the optimal preparation
error, as proved in Appendix~\ref{app:profile-details}.
Thus we may work directly on the original qubit for the
second output of \(\chan B\), even though a general
simulator may use all five output levels.

A qubit state reachable at strength \(t\) has the form
\(p_t\kappa+q_t\bar\kappa\) for some qubit state \(\kappa\).
If the Bloch vector of \(\kappa\) is \((u,y,v)\), the
reachable vector is \((u,ty,v)\), with
\(u^2+y^2+v^2\leq1\). Consider the observable
\[
 W=\frac{dY+szZ}{H},\qquad
 \|W\|_\infty=1,\qquad
 \tr(W\psi_d)=\frac{d^2+sz^2}{H}.
\]
The norm follows from \(W^2=\opid_2\).
The support function of the reachable qubit states is
\begin{equation}
 \max_{\substack{\sigma\in\density{\mathbb C^2}\\
 c(\chan R_\sigma)\leq t}}\tr(W\sigma)
 =\frac{\sqrt{d^2t^2+s^2z^2}}{H}.
\label{eq:profile-support}
\end{equation}
Indeed, the coefficient vector on the Bloch ball of
\(\kappa\) is \((0,dt,sz)/H\), and a pure state with
Bloch vector in this direction attains the maximum.
At \(t=s\), the maximum equals \(s/H\).
Trace-norm duality therefore gives
\[
\begin{aligned}
 e_s(\chan R_{\psi_d})
 &\geq\frac12\left(\frac{d^2+sz^2}{H}-\frac{s}{H}\right)\\
 &=\frac{d^2(1-s)}{2H}.
\end{aligned}
\]
Using \(H^2-s^2=d^2(1-s^2)\), we obtain
\begin{equation}
\begin{aligned}
 \frac{d^2(1-s)}{2H}-\frac{H-s}{2}
 &=\frac{s(1-H)(H-s)}{2H(1+s)}\\
 &>0.
\end{aligned}
\label{eq:profile-gap}
\end{equation}
The strict inequality follows from \(0<s<H<1\).
By Eq.~\eqref{eq:profile-cq-max} and real-embedding
invariance, the second input of \(\chan B\) determines
its optimal error at strength \(s\). In particular,
\begin{equation}
 e_s(\chan B)-e_s(\chan A)
 \geq\frac{s(1-H)(H-s)}{2H(1+s)}>0.
\label{eq:profile-quantitative-error-gap}
\end{equation}
The witness certifies a strict gap without requiring
an exact solution of the pure-state approximation problem.

\medskip\noindent
\emph{Step 5: Strict separation of the smoothed costs.}
For every \(t<s\), Eq.~\eqref{eq:profile-exact-error-A}
gives
\[
 2e_t(\chan A)=H-s+(1-a)(s-t)>2\varepsilon_*.
\]
Since \(e_s(\chan A)=\varepsilon_*\), it follows that
\(c_{\varepsilon_*}(\chan A)=s\).
On the other hand, \(e_s(\chan B)>\varepsilon_*\).
The equivalence in Eq.~\eqref{eq:cost-error-equivalence}
implies \(c_{\varepsilon_*}(\chan B)>s\).
An explicit quantitative lower bound on this cost,
obtained from the support function in
Eq.~\eqref{eq:profile-support}, is derived in
Appendix~\ref{app:profile-details}.

\medskip\noindent
\emph{Step 6: Strict conversion order.}
Discarding the target input and querying \(\chan B\) on
\(\proj0\) is a real circuit implementing \(\chan A\).
For any joint input \(\eta\) with a reference, the output is
\(\Omega_{d,s}\otimes\tr_{\rm in}\eta\), up to subsystem
ordering. Thus \(\chan B\xrightarrow{\RSC}\chan A\).

Suppose, conversely, that there exists
\(\Theta\in\MRSC\) satisfying \(\Theta[\chan A]=\chan B\).
Let \(\Gamma_s\in\MRSC\) be an optimal approximation
superchannel for \(\chan A\) from \(\chan F_s\).
Since \(\MRSC\) is closed under composition on matching
types, \(\Theta\circ\Gamma_s\in\MRSC\). Contractivity of
the diamond distance under deterministic superchannels
gives
\[
\begin{aligned}
 e_s(\chan B)
 &\leq\dd(\Theta[\Gamma_s[\chan F_s]],\chan B)\\
 &=\dd(\Theta[\Gamma_s[\chan F_s]],\Theta[\chan A])\\
 &\leq\dd(\Gamma_s[\chan F_s],\chan A)\\
 &=e_s(\chan A),
\end{aligned}
\]
contradicting Eq.~\eqref{eq:profile-quantitative-error-gap}.
This proves that no such \(\MRSC\) exists, and hence no
such \(\RSC\) exists either. The argument uses only
composition of maximally real-preserving superchannels
on matching types and does not require complete
resource preservation.
\end{proof}

\paragraph{Exact error curves and their relation to phase rotations.}
Although the witness suffices to establish the separation,
the exact preparation error of \(\psi_d\) can also be
computed using the geometry of Sec.~\ref{sec:phase-synthesis}.
The qubit reachable ellipsoid is already implicit in the state
conversion criterion of Ref.~\cite{WuStateConversion}.
The additional point here is its equality with the optimal
channel-synthesis error. By the Bloch-vector representation and
the qubit trace-distance formula,
\[
 e_t(\chan R_{\psi_d})=\frac12
 \min_{u^2+y^2+v^2\leq1}
 \sqrt{u^2+(d-ty)^2+(z-v)^2}.
\]
The variable \(u\) can be set to zero without increasing
the objective or violating feasibility. Thus,
\begin{equation}
 e_t(\chan R_{\psi_d})=\frac12
 \min_{v^2+y^2\leq1}\sqrt{(z-v)^2+(d-ty)^2}.
\label{eq:profile-pure-state-ellipse}
\end{equation}
Setting \(\theta_d=\arcsin d\), so that
\(\sin\theta_d=d\) and \(\cos\theta_d=z\), and applying
Proposition~\ref{prop:phase-synthesis} yields
\begin{equation}
 e_t(\chan R_{\psi_d})=e_t(\chan S_{\theta_d}),
 \qquad 0\leq t\leq1.
\label{eq:profile-phase-error-equivalence}
\end{equation}
Consequently, the corresponding smoothed dilution costs
also coincide by Eq.~\eqref{eq:cost-error-equivalence}.
This is an equality of reference-dilution performances;
it does not, by itself, establish free interconvertibility.

Combining Eq.~\eqref{eq:profile-phase-error-equivalence}
with the CQ maximum formula and real-embedding invariance,
we obtain the exact error curves
\begin{equation}
\begin{aligned}
 e_t(\chan A)&=\frac{g_{d,s}(t)-t}{2},\\
 e_t(\chan B)&=\max\left\{
 \frac{g_{d,s}(t)-t}{2},\ e_t(\chan S_{\theta_d})
 \right\}.
\end{aligned}
\label{eq:profile-exact-error-B}
\end{equation}
The scalar equation in Eq.~\eqref{eq:phase-lagrange-equation}
therefore allows us to evaluate the complete optimal
error curves without solving a channel-level SDP.

\paragraph{Interpretation and implications.}
The mechanism underlying
Proposition~\ref{prop:profile-incompleteness} is the
distinction between optimized discrimination and uniform
channel simulation. Discrimination selects the most
informative input for each prior bias, whereas approximate
simulation must control the error on every input,
including those entangled with a reference.
In our construction, the profile of the second input of
\(\chan B\) is dominated by that of the first input at every
prior bias. Nevertheless, the second input determines the
optimal simulation error at strength \(s\) and leads to a
strictly larger smoothed dilution cost.

This incompleteness should be distinguished from the exact
reference-conversion criteria established earlier.
The full profile determines the optimal distillation
strength and the exact dilution cost, and thus completely
characterizes exact conversion to and from the standard
reference channels. However, it neither determines the
optimal approximate dilution performance of an arbitrary
target nor provides a complete criterion for exact
conversion between general channels. A complete
characterization of dynamical imaginarity conversion
therefore requires information beyond the optimized
binary discrimination profile.

\begin{figure}[htbp]
 \centering
 \includegraphics[width=\linewidth]{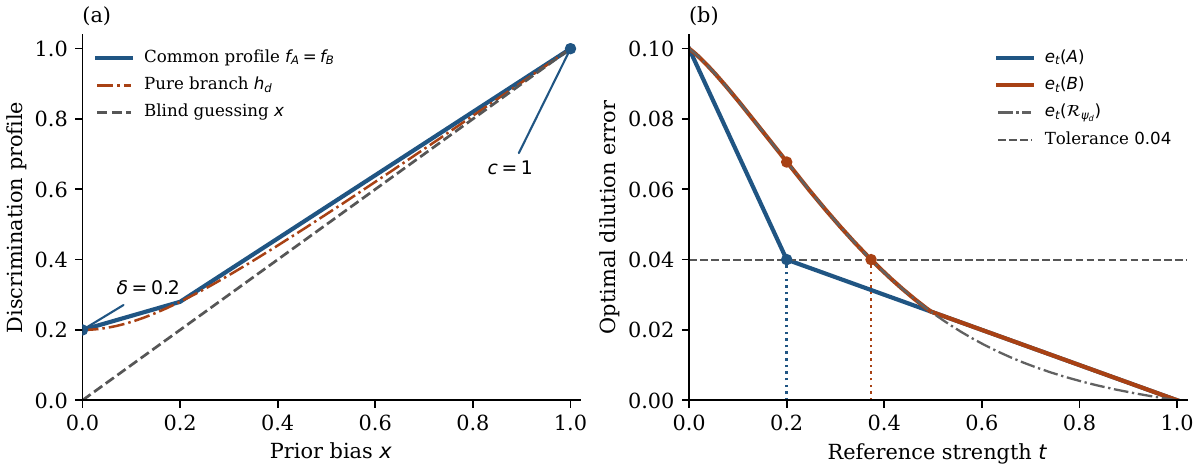}
 \caption{Incompleteness of the full conjugate-channel discrimination
 profile for the qubit-to-five-dimensional construction at \(d=s=1/5\).
 (a) The common optimized profile has \(\delta=1/5\) and \(c=1\).
 The pure-state branch profile \(h_d\) never exceeds the common
 profile, and the gray dashed line is the blind-guessing bias.
 (b) The error of \(\chan B\) is the maximum of the flagged-state
 and pure-state preparation errors. At \(t=1/5\),
 \(e_t(\chan A)=0.04\) and \(e_t(\chan B)\approx0.06775\).
 The vertical dotted guides mark the smoothed costs
 \(c_{0.04}(\chan A)=0.2\) and
 \(c_{0.04}(\chan B)\approx0.37293\).
 The pure-state error is evaluated numerically using the exact
 ellipse projection in Eq.~\eqref{eq:profile-pure-state-ellipse}.}
 \label{fig:profile-costs}
\end{figure}

Figure~\ref{fig:profile-costs} illustrates these results.
Appendix~\ref{app:profile-details} provides the quantitative
cost certificate, the numerical evaluation, and an
alternative qutrit-to-qutrit construction.

\section{Conclusion and discussion}
\label{sec:conclusion}

We have studied one-shot dynamical imaginarity through the relation
between conjugate-channel discrimination and physical channel
conversion. The resulting theory distinguishes what optimized
binary discrimination determines exactly, what it bounds, and what
it cannot capture.

Building on the real-circuit framework of Ref.~\cite{WuDynamic}, we
related real implementation to complete real preservation, a real
superchannel Choi operator and full-slot conjugation covariance.
Optimal conversion under real superchannels equals optimal common
simulation of the two conjugate hypotheses. We extended the
Choi-CPTP distillation result of Ref.~\cite{WuDynamic}
to full \(\RSC\) and \(\MRSC\), and extended the known exact dilution
cone~\cite{WuDynamic}
to \(\MRSC\). Both classes yield the same optimal distillation
strength and reachable sets from standard references. Perfect
conjugate discrimination characterizes golden channels; heralded
exact distillation is possible with nonzero probability precisely
when \(c(\chan N)=1\). The gap between \(\delta(\chan N)\) and
\(c(\chan N)\) reflects one-shot irreversibility.

The biased discrimination profile determines both exact strengths
and is monotonic even under noncovariant \(\MRSC\). Its pointwise
ordering characterizes conversion whenever either channel is a
standard reference. The distillation strength also equals the
generalized robustness and determines the composite-testing
threshold. In a complementary real discrimination task, the
optimal bias is the product of the unknown and reference strengths
when each channel is invoked once in parallel.

Our approximate theory goes beyond exact reference conversion. The
profile gives an operational error lower bound, while odd-component
attenuation yields an attainable upper bound and the exact
smoothed robustness
\(R_{\mathrm g}^{\varepsilon}(\chan N)
=(R_{\mathrm g}(\chan N)-2\varepsilon)_+\), within the smoothing
framework of Ref.~\cite{LuoEpsilon}. We proved that the upper bounds
on error and smoothed cost are worst-case tight at fixed exact
strengths, even though these strengths do not determine the
performance of individual channels. The exact ellipse-projection
solution for qubit phase rotations shows how exploiting target
structure can strictly improve on odd-component attenuation.

More strongly, our parameterized entanglement-breaking examples
have identical profiles at every prior but different dilution errors
and smoothed costs, and admit only one direction of exact free
conversion even when \(\MRSC\) is allowed. The mechanism is the
difference between optimizing over probes for discrimination and
controlling all inputs for simulation: an input that never improves
optimized discrimination can still determine the uniform simulation
error. The full profile is therefore not a complete family of
monotones for general channel conversion.

Several questions remain. For qubit preparation channels, the
Alberti--Uhlmann criterion yields a common simulator that can be
made real by conjugation averaging~\cite{DallArnoBuscemiScarani,
BuscemiGourLorenz,WuStateConversion}. Identifying other channel
families for which profile dominance suffices, and formulating
complete criteria using input-resolved information or more general
quantum decision tests~\cite{Gour2019,Jencova2021general}, would
clarify the scope of binary discrimination. Whether \(\MRSC\) offers
an advantage over \(\RSC\) in general channel conversion, beyond the
reference tasks considered here, also remains to be determined.
The optimal success probability of heralded exact distillation and
extensions to multiple invocations, adaptive protocols and catalytic
conversions are further natural directions.

These results show why dynamical resources must be studied at the
level of complete channel transformations: extractable strength,
synthesis cost and general conversion order encode different aspects
of the resource.

\section*{Acknowledgments}

This work was supported by the Shaanxi Fundamental Science Research Project
for Mathematics and Physics (Grant No.~25JSQ058), the Education Department
of Shaanxi Provincial Government (Grant No.~25JK0297), the Young Scientists
Fund of the Natural Science Foundation of Jiangsu Province
(Grant No.~BK20240536), the General Projects of Degree and Graduate Education
Research in Shaanxi Province in 2026 (Grant No.~SXGERC2026058), the
Postgraduate Education Comprehensive Reform Research and Practice Project
of Shaanxi Province (Grant No.~YJSZG2025062), the National Natural Science
Foundation of China (Grant Nos.~62502203, 62001274, and 62571305), and the
Fundamental Research Funds for the Central Universities
(Grant No.~GK202501008).

We acknowledge that OpenAI GPT-6.2 was used to explore proof strategies and
support the writing of the manuscript. We have verified AI-assisted material
and take full responsibility for the content of this work.

\clearpage
\appendix

\section{Real superchannels and their characterizations}
\label{app:real}

\subsection{Notation}

Table~\ref{tab:imaginarity-notation} collects the main notation and resource quantifiers used throughout this work.

\begin{table}[H]
\centering
\caption{Notation for conjugate-channel comparison and imaginarity conversion}
\label{tab:imaginarity-notation}
\small
\renewcommand{\arraystretch}{1.08}
\begin{tabular}{@{}p{0.22\linewidth}>{\raggedright\arraybackslash}p{0.55\linewidth}p{0.17\linewidth}@{}}
\toprule
Symbol & Meaning & Definition \\
\midrule
\(A=(A_0,A_1)\) &
Dynamical system with input \(A_0\) and output \(A_1\) & Sec.~\ref{sec:notation} \\
\(\mathsf L(A),\CPTP(A)\) &
Linear maps and quantum channels from \(A_0\) to \(A_1\) & Sec.~\ref{sec:notation} \\
\(J_{\chan N},j_{\chan N}\) &
Unnormalized and normalized Choi operators, with \(j_{\chan N}=J_{\chan N}/d_{A_0}\) & Sec.~\ref{sec:notation} \\
\(\Theta_{A\to B}\) &
Supermap from \(\mathsf L(A)\) to \(\mathsf L(B)\) & Sec.~\ref{sec:notation} \\
\(\conj{\chan N}\) &
Conjugate channel of \(\chan N\) & Sec.~\ref{sec:notation} \\
\(\RSC,\CCSC,\MRSC\) &
Real, full-slot conjugation-covariant, and maximally real-preserving deterministic superchannels & Sec.~\ref{sec:imag-disc} \\
\(\CCSCCPTP\) &
Superchannels conjugation covariant on CPTP slots & Sec.~\ref{sec:imag-disc} \\
\(\omega_\pm\), \(\chan R_\rho\) &
The states \(\proj{\pm i}\) and the trivial-input channel that prepares \(\rho\) & Secs.~\ref{sec:notation}, \ref{sec:static} \\
\(\chan F,\chan F_t,\tau_t\) &
Ideal golden channel, noisy reference of strength \(t\in[0,1]\), and its qubit program state & Eq.~\eqref{eq:reference} \\
\(p_t,q_t\) & Reference weights \(p_t=(1+t)/2\), \(q_t=1-p_t\) & Sec.~\ref{sec:distillation} \\
\(\dd(\chan N,\chan M)\) &
Diamond distance (half the diamond norm of the channel difference) & Sec.~\ref{sec:notation} \\
\(F_{\min}(\chan N,\chan M)\) &
Least squared fidelity of the outputs on a common probe with a reference & Eq.~\eqref{eq:worst-case-channel-fidelity} \\
\(\delta(\chan N)\) &
Diamond distance to \(\conj{\chan N}\) (not to the free set); optimal one-shot distillation strength & Sec.~\ref{sec:notation}; Thm.~\ref{thm:dist} \\
\(\delta_{\rm Choi}(\chan N)=d_J\) &
Trace distance between the normalized conjugate Choi states & Sec.~\ref{sec:notation} \\
\(f_{\chan N}(x)\), \(p_x,q_x\) &
Profile at bias \(x\) and priors \(p_x=(1+x)/2,\ q_x=(1-x)/2\) & Eq.~\eqref{eq:discrimination-profile} \\
\(P_{\rm succ}(x;\chan N)\) &
Optimal single-use success probability for discriminating \(\chan N\) from its conjugate at prior bias \(x\) & Eq.~\eqref{eq:profile-discrimination} \\
\(R_{\mathrm g}(\chan N)\) &
Generalized robustness, the least noise-to-source ratio needed to mix \(\chan N\) into a real channel & Eq.~\eqref{eq:robustness-definition} \\
\(R_{\mathrm g}^{\varepsilon}(\chan N)\) &
Diamond-smoothed generalized robustness, equal to
\((\delta(\chan N)-2\varepsilon)_+\) &
Eqs.~\eqref{eq:smoothed-robustness-definition},
\eqref{eq:smoothed-robustness-exact} \\
\(\beta_\varepsilon(\chan N)\), \(H_\varepsilon(\chan N)\) &
Least worst-case type-II error against real alternatives at type-I error at most \(\varepsilon\), and its negative base-2 logarithm & Eq.~\eqref{eq:composite-testing-definition} \\
\(X_{\chan M},Y_{\chan M}\) &
Choi operators of the conjugation-even and conjugation-odd maps \(\chan M_{\mathrm r},\chan M_{\mathrm i}\), respectively & Sec.~\ref{sec:imag-disc} \\
\(c_{\mathsf O}(\chan M)\),
\(c_{\mathsf O,\varepsilon}(\chan M)\) &
Exact and approximate dilution costs under the free class \(\mathsf O\) &
Def.~\ref{def:one-shot-dilution} \\
\(c(\chan M)\), \(c_\varepsilon(\chan M)\) &
Common exact and approximate costs for \(\RSC\) and \(\MRSC\) &
Eqs.~\eqref{eq:cost}, \eqref{eq:smooth-cost} \\
\(D_\varepsilon^{\rm copies}(\chan N)\) &
Ideal reference copies distillable from one call to \(\chan N\) within global diamond error \(\varepsilon\); value \(0\) or \(+\infty\) & Eq.~\eqref{eq:copies-dist} \\
\(C_\varepsilon^{\rm copies}(\chan N)\) &
Ideal reference calls needed to synthesize \(\chan N\) within diamond error \(\varepsilon\); value \(0\) or \(1\) & Eq.~\eqref{eq:copies-cost} \\
\(e_t^{\mathsf O}(\chan N)\), \(e_t(\chan N)\) &
Optimal one-shot dilution error under \(\mathsf O\), and its common value for \(\RSC\) and \(\MRSC\) &
Eqs.~\eqref{eq:optimal-dilution-error},
\eqref{eq:dilution-error-class-equivalence} \\
\(D_{\max}(\chan L\Vert\chan K)\) &
Base-2 logarithm of the least \(a\) with \(J_{\chan L}\preceq aJ_{\chan K}\), or \(+\infty\) & App.~\ref{app:exact-dilution} \\
\(P_{\rm succ}^{\rm real}(\chan N\mid\chan C)\) &
Optimal equal-prior success probability with real processing and one parallel invocation each of the unknown channel and the consumable reference &
Thm.~\ref{thm:reference-test} \\
\bottomrule
\end{tabular}
\end{table}

\subsection{The swap Choi representation and complete preservation}
\label{app:classes}

The Choi operator of a superchannel can be obtained,
up to a permutation of tensor factors, from the Choi
operator of an ordinary quantum channel generated by
applying the superchannel to a suitable swap channel.
The following lemma makes this relation explicit.

\begin{lemma}[Choi representation via a swap channel]
\label{lem:superchannel-swap-choi}
Let \(\Theta\in\mathsf{SC}(A\to B)\) be a deterministic
superchannel, and let
\(
\widehat\Theta:
\mathsf L(A_0A_1)\longrightarrow\mathsf L(B_0B_1)
\)
be its induced CP map satisfying
\(
\widehat\Theta(J_{\chan N})=J_{\Theta[\chan N]}
\)
for every \(\chan N\in\mathsf L(A)\).
Let \(C=(C_0,C_1)\), where \(C_0\) is a copy of \(A_1\)
and \(C_1\) is a copy of \(A_0\), with matching reference
bases. Define the swap channel
\(
\chan S:A_0C_0\longrightarrow A_1C_1,
\chan S(X)=VXV^\dagger,
\)
where the unitary \(V\) is specified by
\[
V(\ket a_{A_0}\otimes\ket x_{C_0})
=
\ket x_{A_1}\otimes\ket a_{C_1}.
\]
Let
\begin{equation}
\chan K:=(\Theta\otimes\mathrm{Id}_C)[\chan S]
:\;B_0C_0\longrightarrow B_1C_1.
\label{eq:superchannel-swap-channel}
\end{equation}

Then the Choi operators of \(\widehat\Theta\) and
\(\chan K\) satisfy
\begin{equation}
J_{\widehat\Theta}
=
U_\pi J_{\chan K}U_\pi^\dagger,
\label{eq:superchannel-swap-choi-identity}
\end{equation}
where
\(
U_\pi:B_0C_0B_1C_1
\longrightarrow A_0A_1B_0B_1
\)
is the real permutation unitary defined by
\begin{align}
U_\pi\big(
&\ket b_{B_0}\otimes\ket x_{C_0}
\otimes\ket y_{B_1}\otimes\ket a_{C_1}
\big)
=
\ket a_{A_0}\otimes\ket x_{A_1}
\otimes\ket b_{B_0}\otimes\ket y_{B_1}.
\label{eq:superchannel-swap-permutation}
\end{align}
Equivalently,
\[
U_\pi
=
\sum_{a,x,b,y}
\ket{axby}_{A_0A_1B_0B_1}
\bra{bxya}_{B_0C_0B_1C_1}.
\]
In particular, \(J_{\widehat\Theta}\) is real if and
only if \(J_{\chan K}\) is real.
\end{lemma}

\begin{proof}
For the matrix-unit map
\(\chan E_{aa';xx'}(Z)=\langle a|Z|a'\rangle\ket x\bra{x'}\)
we have \(J_{\chan E_{aa';xx'}}=\ket{ax}\bra{a'x'}\).
Write \(P_{aa'}(Z)=
(\bra a\otimes\opid_E)\chan P(Z)(\ket{a'}\otimes\opid_E)\)
for the preprocessing blocks of Eq.~\eqref{eq:superchannel}.
The swap sends the \(A_0\) matrix unit to \(C_1\) and the \(C_0\)
matrix unit to \(A_1\). Thus
\[
\begin{aligned}
\langle ya|\chan K(\ket{bx}\bra{b'x'})|y'a'\rangle
 &=\bra y\chan Q(\ket x\bra{x'}\otimes
 P_{aa'}(\ket b\bra{b'}))\ket{y'}\\
 &=\bra y\Theta[\chan E_{aa';xx'}](\ket b\bra{b'})\ket{y'}\\
 &=\langle by|\widehat\Theta(\ket{ax}\bra{a'x'})|b'y'\rangle .
\end{aligned}
\]
All indices are arbitrary. By the input-first Choi convention the
outer expressions are exactly the \((bxya,b'x'y'a')\) entry of
\(J_{\chan K}\) and the \((axby,a'x'b'y')\) entry of \(J_{\widehat\Theta}\).
This is the permutation in Eq.~\eqref{eq:superchannel-swap-permutation}.
A real permutation preserves and reflects reality.
\end{proof}

\begin{proof}[Proof of Proposition~\ref{prop:classes}]
\(1\Rightarrow2\) follows by tensoring and composing real Kraus
operators, with real permutations to order the spectator wires.
For \(2\Rightarrow3\), apply complete preservation to the real swap
in Lemma~\ref{lem:superchannel-swap-choi}. Its image is a real channel,
so the permutation gives a real \(J_{\widehat\Theta}\).
For \(3\Rightarrow4\), reality of \(J_{\widehat\Theta}\) makes each
matrix-unit image real, which is equivalent to full-slot conjugation
covariance. On Hermiticity-preserving slots this is precisely
Eq.~\eqref{eq:imag-disc}, by subtracting its identity term.
These slots complex-linearly span \(\mathsf L(A)\), giving the
equivalence on the full space.

For \(4\Rightarrow1\), we give the real circuit construction
corresponding to the physical realization in
Ref.~\cite{WuDynamic}.
Start with any CPTP preprocessing \(\chan P\) and postprocessing
\(\chan Q\) in Eq.~\eqref{eq:superchannel}.
Introduce a qubit memory flag \(F'\) with orthogonal states
\(\omega_+\) and \(\omega_-\), exchanged by conjugation.
Define the preprocessing
\begin{equation}
\chan P_{\mathrm r}(Z)
=\frac12\bigl(\chan P(Z)\otimes\omega_+
+\conj{\chan P}(Z)\otimes\omega_-\bigr),
\label{eq:real-superchannel-flag-pre}
\end{equation}
which maps \(B_0\) to \(A_0EF'\).
For an operator \(U\) on \(A_1EF'\), define the postprocessing
\begin{equation}
\begin{aligned}
\chan Q_{\mathrm r}(U)
={}&\chan Q\bigl(\bra{+i}_{F'}U\ket{+i}_{F'}\bigr)\\
&+\conj{\chan Q}\bigl(\bra{-i}_{F'}U\ket{-i}_{F'}\bigr),
\end{aligned}
\label{eq:real-superchannel-flag-post}
\end{equation}
where the contractions act only on the flag. The first map is a
convex mixture of CPTP maps with fixed flag states. The second is
completely positive, and its output trace equals \(\tr U\) because
\(\omega_++\omega_-=\opid_{F'}\) and both postprocessing branches
are trace preserving on their respective flag blocks.
Thus both maps are CPTP.

Conjugation exchanges the two terms in each definition, giving
\(\conj{\chan P_{\mathrm r}}=\chan P_{\mathrm r}\) and
\(\conj{\chan Q_{\mathrm r}}=\chan Q_{\mathrm r}\).
Equivalently, both Choi operators are real, so the two maps admit
real Kraus representations. This does not require the individual
flag preparations or the individual postprocessing branches to
be real operations in isolation; the combined maps are real.
By orthogonality of the flags, for every linear slot
\(\chan L\in\mathsf L(A)\),
\begin{equation}
\begin{aligned}
&\chan Q_{\mathrm r}\circ
 (\chan L\otimes\id_{EF'})\circ\chan P_{\mathrm r}\\
&\quad=\frac12\left[\chan Q\circ(\chan L\otimes\id_E)\circ\chan P
+\conj{\chan Q}\circ(\chan L\otimes\id_E)\circ\conj{\chan P}\right]\\
&\quad=\frac12\bigl(\Theta[\chan L]+\conj{\Theta}[\chan L]\bigr)
=\Theta[\chan L].
\end{aligned}
\label{eq:real-superchannel-flag-realization}
\end{equation}
The last equality uses full-slot conjugation covariance.
The construction therefore gives a real physical realization of
\(\Theta\), with just one insertion of the slot map.

Covariance on CPTP slots implies \(\MRSC\) by applying it to a real
channel. For strictness let the input and output of the source be qubits
and the target a trivial-input qubit preparation. Prepare \(\proj0\)
on the source input and measure its output with effects \(\omega_+\)
and \(\omega_-\), preparing \(\proj0\) and \(\proj1\), respectively.
This superchannel \(\Theta_*\) always outputs a diagonal preparation,
so it belongs to \(\MRSC\). On conjugate replacement channels preparing
\(\omega_\pm\) it outputs distinct real states, violating covariance
on CPTP slots. Example~\ref{ex:channel-only-covariance} separates
the two covariance conditions.
\end{proof}

\paragraph{Full supermaps versus deterministic channel reachability.}
Although the inclusions
\(\RSC=\CCSC\subseteq\CCSCCPTP\subseteq\MRSC\)
are strict for suitable types (apart from the equality), the first
strict inclusion does not imply different deterministic conversion
capabilities. For \(\Theta\in\CCSCCPTP\), the
physical superchannel
\(\Theta_{\mathrm r}=(\Theta+\conj{\Theta})/2\)
is full-slot covariant and hence real by
Proposition~\ref{prop:classes}. For every \(\chan N\in\CPTP(A)\),
CPTP-slot covariance gives \(\Theta_{\mathrm r}[\chan N]=\Theta[\chan N]\).
Thus the two covariant classes have the same deterministic single-slot
reachability, even though their actions on general linear or
trace-decreasing CP slots may differ. This argument does not establish
the corresponding reachability equality for arbitrary \(\MRSC\).

The Choi-space condition for \(\MRSC\) is weaker than Eq.~\eqref{eq:imag-disc}. Consider the real linear space
\[
\mathcal V_A
=\big\{X=X^{\mathsf T}=\bar X:
  \tr_{A_1}X=\lambda\opid_{A_0},\ \lambda\in\mathbb R\big\}.
\]
A deterministic superchannel belongs to \(\MRSC\) if and only if
\(\widehat\Theta(X)\) is real for every \(X\in\mathcal V_A\).
To prove this characterization, we first establish the real-span
identity
\begin{equation}
\mathcal V_A=\operatorname{span}_{\mathbb R}
\{J_{\chan G}:\chan G\in\widehat{\mathfrak F}(A)\}.
\label{eq:mrsc-real-choi-span}
\end{equation}
Every free channel Choi operator belongs to \(\mathcal V_A\),
so one inclusion follows immediately. For the converse, let
\(X\in\mathcal V_A\) with \(\tr_{A_1}X=\lambda\opid_{A_0}\),
and set
\[
J_0=\frac{\opid_{A_0A_1}}{d_{A_1}},\qquad D=X-\lambda J_0.
\]
Then \(D\) is real symmetric and \(\tr_{A_1}D=0\).
Since \(J_0\) is positive definite, there exists \(\eta>0\)
sufficiently small that
\[
J_\pm=J_0\pm\eta D\succeq0.
\]
Both operators are real and satisfy
\(\tr_{A_1}J_\pm=\opid_{A_0}\), so they are Choi operators
of free channels. The identity
\[
X=\lambda J_0+\frac{J_+-J_-}{2\eta}
\]
proves the reverse inclusion in Eq.~\eqref{eq:mrsc-real-choi-span}.
If \(\Theta\in\MRSC\), its induced linear map sends each free
channel Choi operator to a real operator, and therefore does so
on their real span. Conversely, if \(\widehat\Theta\) maps that
span to real operators, its output on every free channel is a
real channel because \(\Theta\) is a deterministic superchannel.

In the static theory the real states span the entire space of
real symmetric matrices. The dynamical trace constraint leaves
additional directions on which isolated real-channel preservation
alone imposes no reality condition. In contrast, \(\CCSC\)
preserves both transpose parity sectors on the full Choi space,
and its induced CP map need only obey the causal trace constraints
in Eq.~\eqref{eq:disc-comb}. Trace preservation on the entire Choi
operator space is an additional condition.

For the normalized Choi-space action
\(\mathcal E_\Theta=(d_{A_0}/d_{B_0})\widehat\Theta\), complete
positivity is automatic. Its trace preservation on the entire
operator space is an extra condition. For example, apply the real
preprocessing \(Z\mapsto\tr(Z)\proj1\) with the same input and
output types to the channel of Tian and Sun's Example~3~\cite{TianSun}.
The resulting replacement channel prepares \(\omega_+\), whose
normalized Choi strength is one. The original strength is \(1/2\).
For trace distance, this example shows that the normalized Choi
strength is not monotonic under all \(\RSC\), despite the contractivity
of the full diamond distance under deterministic superchannels.
In particular, Propositions~1 and~5 of Ref.~\cite{TianSun}
include Choi-divergence monotonicity under their real superchannels
(Definition~1). Their Example~3 combined with the real preprocessing
above contradicts that assertion for the trace-norm Choi quantities
if the class is taken as all such physical superchannels. Both
\(\widetilde{\mathcal M}_{\rm tr}^{\rm TS}\) and
\(\widetilde{\mathcal N}_{\rm tr}^{\rm TS}\) increase, since they
are respectively \(d_J\) and \(2d_J\). The same issue applies to
the Choi trace norm of Ref.~\cite{ChenLei} on unrestricted
physical real superchannels. For conjugation-covariant physical
superchannels with a CPTP normalized action, the usual state
trace-distance data-processing argument does apply. Physical
superchannel causality alone does not supply this additional
trace-preservation condition. This observation does not affect
the optimized channel-divergence monotonicity results.

\subsection{Static preservation and selective real operations}

The free states in the static theory are \(\mathfrak F(X)=\{\rho\in\mathsf D(X):\rho=\bar\rho\}\). The choice of free transformations completes the theory, written \(\mathfrak R=(\mathfrak F,\mathfrak O)\). The maximally permissive class \(\RPO(X\to Y)\) consists of real-preserving channels, called resource-nongenerating (RNG) in Ref.~\cite{HickeyGour}. Such a channel maps \(\mathfrak F(X)\) into \(\mathfrak F(Y)\). The physically implementable class \(\RO(X\to Y)\) consists of channels with a real Kraus representation. A CP operation in the probabilistic theory is a trace-nonincreasing map, and it is real when it has real Kraus operators~\cite{WuStatic,WuStateConversion,KondraDattaStreltsov}.

Let \(T_X\) be transpose on \(\mathsf L(X)\), and let \(P_X^\pm=(\id_X\pm T_X)/2\). Preserving real states is equivalent to \(P_Y^-\chan E P_X^+=0\) for a channel \(\chan E:X\to Y\), since real states span the real symmetric Hermitian operators and their complex span is the transpose-even space. In the Choi representation this is equivalent to \(J_{\chan E}-J_{\chan E}^{\mathsf T_Y}\) being real, where \(\mathsf T_Y\) transposes only the output~\cite{HickeyGour}. Indeed, the output-odd part must then be input-odd, so it is even under the full transpose. The distinction between real preservation on the bare system and complete real preservation also distinguishes a channel's imaginarity generation on states from its own nonreal Choi operator~\cite{FuDongLi}.

The following conditions on a static channel are equivalent: admitting real Kraus operators, having a real Choi operator, commuting with transpose, and preserving real states after tensoring with the identity on any spectator~\cite{HickeyGour}. Real Kraus operators give a real Stinespring isometry by stacking the Kraus operators. This gives a dilation by an orthogonal transformation with real ancillas, allowing padding for different input and output dimensions. Conversely, complete real preservation applied to a real maximally entangled state forces the Choi operator to be real, and its real spectral decomposition gives real Kraus operators. Covariance is equivalent to \(J_{\chan E}=J_{\chan E}^{\mathsf T}\), since \(T_Y\circ\chan E\circ T_X\) has Choi operator \(J_{\chan E}^{\mathsf T}\). The Choi and covariance characterizations also hold for trace-nonincreasing CP maps~\cite{KondraDattaStreltsov}.

Stochastic transformations by real operations use real Kraus operators even on the individual success branches. Under the weaker criterion in Definition~3 of Ref.~\cite{HickeyGour}, only the normalized conditional output on each real input is required to be real. The next proposition isolates the rank-one case in which that criterion differs from branchwise real implementation.

\begin{proposition}[Selective real preservation on isolated inputs]
\label{prop:static-selective}
Let \(K:X\to Y\) be a nonzero Kraus operator. The conditional output of \(K\) is real on every real input of nonzero success probability if and only if either \(K\) is real up to a scalar phase, or \(K=\ket v\bra w\) has rank one, where the nonzero output vector \(\ket v\) can be chosen real while \(\ket w\) need not be real. Hence isolated stochastic real preservation as stated in Definition~3 of Ref.~\cite{HickeyGour} is strictly weaker than admitting real Kraus operators. Requiring real conditional outputs also on arbitrary joint real inputs with an untouched spectator restores the equivalence.
\end{proposition}
\begin{proof}
Every nonzero column \(K\ket j\) is a phase times a real vector, by applying the criterion on \(\proj j\). Write the nonzero columns as \(K\ket j=e^{i\theta_j}v_j\) with \(v_j\) real. For two independent columns \(v_j,v_k\), test the real input \((\ket j+\ket k)/\sqrt2\). Its output vector must be real up to a scalar phase. The two coefficients of \(v_j,v_k\) must both be real after multiplication by that phase, since \(v_j,v_k\) are linearly independent over \(\mathbb R\). Hence \(\theta_j-\theta_k\) is an integer multiple of \(\pi\). If the rank is at least two, each other nonzero column is independent of at least one of that pair. Thus all phases agree modulo \(\pi\). If the rank is one, all successful outputs lie in the same ray, which has a real representative by the column test. Conversely, if \(K\) is real up to phase, \(K\rho K^\dagger\) is real for every real input \(\rho\). In the rank-one case, \(K\rho K^\dagger=\langle w|\rho|w\rangle\ket v\bra v\), whose normalized output is the real state \(\ket v\bra v/\langle v|v\rangle\) whenever the success probability is positive. Both cases therefore suffice, including for mixed real inputs.

For strictness, on a qubit take \(K_+=\ket0\!\bra{+i}\) and \(K_-=\ket1\!\bra{-i}\). The two branches form a trace-preserving instrument because \(K_+^\dagger K_++K_-^\dagger K_-=\opid_2\). Their positive-probability conditional outputs are \(\proj0\) or \(\proj1\). Yet the channel takes \(\omega_+\) and \(\omega_-\) to different real states, violating transpose covariance. Explicitly, its normalized Choi operator is
\[
\tfrac12\big(\omega_-\otimes\proj0+\omega_+\otimes\proj1\big),
\]
which is nonreal. For the complete criterion, test each Kraus branch on half of a real maximally entangled state. A nonzero branch then produces the ray of the vectorized \(K\). Reality of that conditional state implies that \(K\) is real up to an irrelevant phase. Real Kraus operators give complete branchwise real preservation in the reverse direction.
\end{proof}

The rank-one counterexample identifies the extra hypothesis needed for the stochastic equivalence in Ref.~\cite{HickeyGour} when one uses its Definition~3 literally. The real-Choi, transpose-covariant, complete-preservation, and real-dilation equivalences continue to apply. In particular, \(\RO\subsetneq\RPO\) on qubit states. A unitary that preserves real states is a real orthogonal matrix up to a global phase, by the rank-at-least-two case of Proposition~\ref{prop:static-selective} (dimension one is trivial). This differs from coherence, where preserving the diagonal states allows arbitrary phases on the permuted basis vectors~\cite{HickeyGour}.

\paragraph{Restriction to preparation channels.}
If \(A_0\) and \(B_0\) are trivial, then \(\chan R_\rho\) denotes preparation of \(\rho\), and a deterministic superchannel acts on its outputs as an ordinary CPTP map \(\rho\mapsto\chan Q(\rho\otimes\eta_E)\), with \(\eta_E\) prepared by \(\chan P\). Conversely, every such ordinary CPTP map can be used as the postprocessing with trivial memory. Thus \(\RSC=\CCSC\) restricts to \(\RO\), and \(\MRSC\) restricts to \(\RPO\). In particular, Proposition~\ref{prop:static-selective} also rules out characterizing real superchannel implementations by requiring only real conditional outputs on isolated free channels. A complete selective condition can instead be imposed on an admissible instrument \(\{\Theta_j\}\): place its branches in the orthogonal blocks of a real output register. The flagged Choi operator is real exactly when every branch Choi operator is real, so Proposition~\ref{prop:classes} gives a real realization of the flagged instrument.

\paragraph{Projection and composition.}
The static projection \(P_X^+\) and the Choi-space action of its channel-level counterpart \(\Pi_A\) are positive linear projections. However, positivity of a projection does not imply that it is a physical resource-destroying operation. In particular, the fact that \(\Pi_A\) maps every CPTP slot to a real channel does not imply that \(\Pi_A\) is a deterministic superchannel. In the static theory, Hickey and Gour noted the absence of a self-adjoint physical resource-destroying map~\cite{HickeyGour}. Indeed, on the state-preparation type with output dimension \(d\geq 2\), the Choi matrix of the projection \(P_X^+\) is \((\proj{\Omega}+V_{\mathrm{swap}})/2\), for \(\ket{\Omega}=\sum_i\ket{ii}\) and \(V_{\mathrm{swap}}\) the swap of two \(d\)-dimensional systems. Its eigenvalue on the antisymmetric subspace is \(-1/2\). More generally, any physical map on this type that fixes every real state must fix all \(\proj i\) and all \((\ket i+\ket j)(\bra i+\bra j)/2\). Preservation of these pure states makes each Kraus operator diagonal with all diagonal entries equal, so the map is the identity. Thus there is no deterministic resource-destroying map on this type. The same obstruction applies to a channel type with a nontrivial output, by inserting a replacer channel into the proposed superchannel and then testing its output on a fixed real input. This would give a CPTP map on states that fixes all real states and has only real outputs. Erasure of a specified state is a different task. For a given \(\rho\), the real skew-symmetric matrix \((\rho-\bar\rho)/(2i)\) can be brought into \(2\times2\) skew blocks by a real orthogonal change of basis. Reflecting one coordinate per block reverses that matrix. Averaging the identity and this state-dependent orthogonal conjugation gives a real output on \(\rho\), as in the random-unitary approach to imaginarity erasure~\cite{ShiErasing}.

Apply the even and odd decompositions in Eq.~\eqref{eq:channel-conjugation-decomposition} to both \(\chan N\) and \(\chan C\). Then
\[
\Pi_{AC}[\chan N\otimes\chan C]
=\chan N_{\mathrm r}\otimes\chan C_{\mathrm r}
 +\chan N_{\mathrm i}\otimes\chan C_{\mathrm i}.
\]
The term with two conjugation-odd factors is globally real. In particular, \(\Pi_{AC}\) generally differs from \(\Pi_A\otimes\Pi_C\).

\section{Channel comparison, distillation, and hypothesis testing}
\label{app:comparison-distillation}

This appendix collects the norm and comb formulations used in the
one-shot conversion results. We then give the real-probe distillation
construction, the trace-preserving completion for the robustness,
and the tester and instrument proofs for composite hypothesis testing
and heralded distillation, respectively.

\subsection{Diamond norm and conjugation}
\label{app:diamond}

Let \(\chan D:X\to Y\) be Hermiticity preserving, with
unnormalized, input-first \(J_{\chan D}=J_{\chan D}^\dagger\).
The block dual of Watrous~\cite{WatrousSDP} minimizes
\((\|\tr_Y P\|_\infty+\|\tr_Y Q\|_\infty)/2\) over positive block
matrices with diagonal blocks \(P,Q\) and both off-diagonal blocks
\(-J_{\chan D}\). Averaging with the block swap sets
\(P=Q=Z\) without increasing the objective. Block Hadamard conjugation
then diagonalizes the constraint into \(Z\pm J_{\chan D}\succeq0\).
Consequently
\begin{equation}
 \|\chan D\|_\diamond=\min_{\lambda,Z=Z^\dagger}
 \{\lambda: Z\succeq \pm J_{\chan D},\
              \tr_Y Z\preceq\lambda\opid_X\}.
\label{eq:hp-diamond-sdp}
\end{equation}
Here \(Z\) acts on \(XY\); the signs imply \(Z\succeq0\).
A large multiple of the identity is feasible. In addition, the
constraints imply \(\lambda\geq0\). On each finite objective sublevel,
\(Z\succeq0\) and \(\tr Z\leq\lambda d_X\), so the feasible
pairs in that sublevel form a compact set. The minimum is therefore
attained.
Using \(\chan D=(\chan N-\chan M)/2\) gives
\begin{equation}
 \dd(\chan N,\chan M)=\min_{\lambda,Z=Z^\dagger}
 \{\lambda: Z\succeq\pm(J_{\chan N}-J_{\chan M})/2,\
             \tr_Y Z\preceq\lambda\opid_X\}.
\label{eq:channel-distance-sdp}
\end{equation}

\begin{lemma}[Conjugation invariance of the diamond norm]
\label{lem:diamond-conjugation}
For every linear map
\(\chan D\in\mathsf L(X\to Y)\), we have
\begin{equation}
\|\conj{\chan D}\|_\diamond
=
\|\chan D\|_\diamond.
\label{eq:diamond-norm-conjugation}
\end{equation}
In particular, for any two quantum channels
\(\chan L,\chan K\in\CPTP(X\to Y)\),
their diamond distance satisfies
\begin{equation}
\dd(\conj{\chan L},\conj{\chan K})
=
\dd(\chan L,\chan K).
\label{eq:diamond-distance-conjugation}
\end{equation}
\end{lemma}

\begin{proof}
On any reference \(R\),
\((\conj{\chan D}\otimes\id_R)(Z)=
\overline{(\chan D\otimes\id_R)(\bar Z)}\).
Conjugation bijects trace-norm unit balls and preserves the norm.
Taking the supremum gives Eq.~\eqref{eq:diamond-norm-conjugation}.
Apply it to \(\chan L-\chan K\) for
Eq.~\eqref{eq:diamond-distance-conjugation}.
\end{proof}

\subsection{Simultaneous simulation and its SDP}
\label{app:pair}

For either optimization over unrestricted superchannels in
Theorem~\ref{thm:disc-conversion}, let \(\Phi\) be an optimal simulator
and set \(\Theta=(\Phi+\conj{\Phi})/2\).
By Proposition~\ref{prop:classes}, \(\Theta\in\RSC\).
Its two conjugate-arm errors coincide, and the inequalities in
Sec.~\ref{sec:conversion-disc} show that their common value is optimal.
Thus the same real simulator attains the optimal worst-case and
average errors. At zero error this gives exact simultaneous conversion.
For trivial-input source and target channels, a real prepared memory
can be absorbed into the postprocessing; the unrestricted case reduces
to an ordinary CPTP map on the source state. This recovers the
conjugate-pair criterion of Ref.~\cite{KondraDattaStreltsov}.

For a direct SDP, let \(W\) be the Choi operator of the induced map \(J_{\chan N}\mapsto J_{\Theta[\chan N]}\), in wire order \(A_0A_1B_0B_1\). The deterministic comb constraints and Eq.~\eqref{eq:imag-disc} give~\cite{Chiribella,ChiribellaCombs}
\begin{align}
W&=\bar W\succeq0,\qquad W^{(1)}_{A_0B_0}\succeq0,\notag\\
\tr_{B_1} W&=\opid_{A_1}\otimes W^{(1)}_{A_0B_0},
\qquad \tr_{A_0} W^{(1)}=\opid_{B_0},\notag\\
J_{\chan L}&=\tr_{A_0A_1}\!\big[(J_{\chan N}^{\mathsf T}\otimes
                 \opid_{B_0B_1})W\big].
\label{eq:disc-comb}
\end{align}
Tensor factors are placed on their labeled wires. The first line imposes reality of the induced map. The second line is the causal normalization for \(B_0\) entering before \(A_1\). 
By Eq.~\eqref{eq:channel-distance-sdp}, the optimal conversion
error under \(\RSC\) is the value of the SDP
\begin{equation}
\begin{aligned}
\text{minimize}\quad&\varepsilon\\
\text{over}\quad&W,W^{(1)},J_{\chan L},Z=Z^\dagger,\varepsilon\\
\text{subject to}\quad&\text{the constraints in Eq.~\eqref{eq:disc-comb}},\\
&Z\succeq\pm(J_{\chan L}-J_{\chan M})/2,\\
&\tr_{B_1}Z\preceq\varepsilon\opid_{B_0}.
\end{aligned}
\label{eq:pair-conversion-sdp}
\end{equation}
The input channel \(\chan N\) and target \(\chan M\) are fixed, so
all constraints are affine or semidefinite in the optimization variables.
The comb normalization ensures that \(\chan L\) is CPTP. Fixing
\(\varepsilon=0\) forces \(Z=0\) and \(J_{\chan L}=J_{\chan M}\),
giving an exact feasibility test in arbitrary finite dimensions.
By Theorem~\ref{thm:disc-conversion}, this SDP also computes the
optimal simultaneous-simulation errors. Its reality constraint
specifies \(\RSC\), not the larger class \(\MRSC\).
\subsection{Monotonicity and distillation with an optimal real probe}
\label{app:distillation}

The distance to the real set gives the converse. A real flagged probe and phase extractor yield the matching circuit.

\begin{proof}[Proof of Lemma~\ref{lem:delta-monotonicity}]
Use the even and odd slot maps of Eq.~\eqref{eq:channel-conjugation-decomposition}.
For any real channel \(\chan G\), conjugation isometry and the
triangle inequality give
\[
\begin{aligned}
2\delta(\chan N)
&=\|\chan N-\conj{\chan N}\|_\diamond\\
&\leq\|\chan N-\chan G\|_\diamond
 +\|\chan G-\conj{\chan N}\|_\diamond\\
&=2\|\chan N-\chan G\|_\diamond.
\end{aligned}
\]
The real midpoint \(\chan N_{\mathrm r}\) attains equality, since
\(\chan N-\chan N_{\mathrm r}=(\chan N-\conj{\chan N})/2\).
Consequently,
\[
\begin{aligned}
\min_{\chan G\in\widehat{\mathfrak F}(A)}
 \|\chan N-\chan G\|_\diamond&=\delta(\chan N),\\
\min_{\chan G\in\widehat{\mathfrak F}(A)}
 \dd(\chan N,\chan G)&=\delta(\chan N)/2.
\end{aligned}
\]
For any linear slot map \(\chan D\), a deterministic superchannel
with the circuit in Eq.~\eqref{eq:superchannel} satisfies
\[
\|\Theta[\chan D]\|_\diamond
\leq \|\chan Q\|_\diamond
 \|\chan D\otimes\id_E\|_\diamond
 \|\chan P\|_\diamond=\|\chan D\|_\diamond,
\]
using submultiplicativity, stability under tensoring an identity,
and unit diamond norm of CPTP maps. Since \(\MRSC\) sends
the midpoint to a real channel,
\[
 \delta(\Theta[\chan N])\leq
 \|\Theta[\chan N]-\Theta[\chan N_{\mathrm r}]\|_\diamond
 \leq\delta(\chan N).
\]
\end{proof}

\begin{proof}[Proof of Theorem~\ref{thm:dist}]
Let \(d=\delta(\chan N)\) and \(\chan L=\Theta[\chan N]\) with
\(\Theta\in\MRSC\). By Lemma~\ref{lem:delta-monotonicity},
\(\delta(\chan L)\leq d\), and the triangle inequality gives
\(s=\delta(\chan F_s)\leq\delta(\chan L)+2\dd(\chan L,\chan F_s)\).
Hence
\begin{equation}
 \dd(\chan L,\chan F_s)\geq (s-d)_+/2.
\label{eq:distillation-converse}
\end{equation}

\medskip\noindent\textbf{Real optimal probe and extraction.}
Choose a diamond-optimal pure probe \(\rho\) on \(A_0R\), with
\(d_R=d_{A_0}\), using the single-use norm characterization for
channel differences. Set
\(D=[(\chan N-\conj{\chan N})\otimes\id_R](\rho)\), with
\(\|D\|_1=2d\). With a flag qubit \(C\), the state
\begin{equation}
 \widehat\rho=\tfrac12(\rho\otimes\omega_++\bar\rho\otimes\omega_-)
\label{eq:distillation-real-probe}
\end{equation}
is real, because conjugation exchanges the terms. The output
\(\sigma=(\chan N\otimes\id_{RC})(\widehat\rho)\) has conjugate equal to
the output of \(\conj{\chan N}\) on this probe. Since the slot
difference on \(\bar\rho\) equals \(-\bar D\),
\begin{equation}
 \Delta=\sigma-\bar\sigma=
 \tfrac12(D\otimes\omega_+-\bar D\otimes\omega_-).
\label{eq:distillation-flagged-difference}
\end{equation}
The flags are orthogonal, so the norm adds across the two blocks and
gives \(\|\Delta\|_1=2d\). Thus imposing a real probe does not reduce
the optimal equal-prior bias, provided an extra flag qubit is allowed.
The flagged state itself is real and can be prepared by a real
preparation channel; no separate imaginary flag resource is needed.

Set \(H_\Delta=\operatorname{sign}(\Delta)\), with zero on the kernel.
It is a Hermitian contraction and \(\bar H_\Delta=-H_\Delta\).
The effects \(E_\pm=(\opid\pm H_\Delta)/2\) sum to the identity and
are exchanged by conjugation. Thus the CPTP map
\begin{equation}
 \chan D_{\rm prog}(W)=\tr(E_+W)\omega_++\tr(E_-W)\omega_-
\label{eq:distillation-program-extraction}
\end{equation}
is invariant under conjugation, since both the effects and outputs are
exchanged together. Its Choi operator is therefore real and it admits
a real Kraus representation. The oddness identity gives
\(2\tr(H_\Delta\sigma)=\tr(H_\Delta\Delta)=2d\), so
\[
\tr(E_+\sigma)=\frac{1+d}{2},\qquad
\tr(E_-\sigma)=\frac{1-d}{2}.
\]
The program is consequently \(\chan D_{\rm prog}(\sigma)=\tau_d\).

Prepare \(\widehat\rho\) and store the target input unchanged in a
memory \(B_0\). After the slot, apply \(\chan D_{\rm prog}\) on \(A_1RC\)
and then \(\chan Q_{\chan F}\) of Lemma~\ref{lem:real-program} to the
program and \(B_0\). Both stages are real. They act as
\(\chan Q_{\chan F}(\tau_d\otimes X)=\chan F_d(X)\) on every target
operator \(X\), hence also with external entanglement. Mixing the
program with \(\tau_0\) through the real channel
\(U\mapsto (t/d)U+(1-t/d)\tr(U)\tau_0\) attains every
\(0\leq t\leq d\) when \(d>0\); for \(d=0\) the program already has
strength zero.
Choose \(t=\min\{s,d\}\) and apply Lemma~\ref{lem:reference-strength}
to attain Eq.~\eqref{eq:distillation-converse}.

\medskip\noindent\textbf{Worst-case squared fidelity.}
For fidelity use the real input \(\proj0\) and write
\(\xi=\chan L(\proj0)\). The ideal output \(\omega_+\) is pure.
With the Pauli \(Y\) denoted by \(\sigma_y\), oddness gives
\(\tr(\sigma_y\xi)=\tr[\sigma_y(\xi-\bar\xi)]/2
 \leq\|\xi-\bar\xi\|_1/2\leq\delta(\chan L)\). Hence
\begin{equation}
 F_{\min}(\chan L,\chan F)\leq\tr(\omega_+\xi)\leq(1+d)/2 .
\label{eq:distillation-fidelity-converse}
\end{equation}
For \(\chan F_d\), every pure joint input has squared fidelity
\(p_d+(1-p_d)|\langle\psi_F|\psi_{\bar F}\rangle|^2\), where the
two vectors are the pure ideal and conjugate outputs. This is at
least \(p_d\) and equality holds on \(\ket0\), whose two outputs are
orthogonal. The real construction attains both converses.
\end{proof}

For a preparation \(\chan R_\rho\), Tian and Sun's Proposition~6 and
Corollary~2~\cite{TianSun} reduce the trace-norm measures to the state
case. In the balanced-test convention of
Salzmann \emph{et al.}~\cite{SalzmannSD}, write
\[
 Q_{\min}=\min\{2\tr(\Lambda\rho):\,0\preceq\Lambda\preceq\opid,\ 
     \tr[\Lambda(\rho+\bar\rho)]=1\}.
\]
For \(\Delta=\rho-\bar\rho\) the objective on the constraint is
\(1+\tr(\Lambda\Delta)\), bounded below by \(1-\|\Delta\|_1/2\).
The negative spectral projector of \(\Delta\) plus half the kernel
projector attains this bound and satisfies
\(\bar\Lambda=\opid-\Lambda\), hence the balance constraint.
Thus \(Q_{\min}=1-\delta(\chan R_\rho)\).

\subsection{Robustness and its trace-preserving completion}
\label{app:robustness}

The key step is to turn a diamond-norm dual solution into Choi operators with trace-preserving marginals.

\begin{proof}[Proof of Proposition~\ref{prop:robustness}]
The odd slot map has unnormalized Choi operator \(Y\), so
Eq.~\eqref{eq:hp-diamond-sdp} gives Eq.~\eqref{eq:diamond-sdp}.
For any feasible robustness decomposition
\(\chan N+r\chan L=(1+r)\chan G\), with \(\chan G\) real,
subtracting its conjugate gives
\[
\chan N-\conj{\chan N}=-r(\chan L-\conj{\chan L}).
\]
Taking half the diamond norm yields
\(\delta(\chan N)=r\delta(\chan L)\leq r\), because
\(\delta(\chan L)\leq1\).
If \(d=\delta(\chan N)=0\), the source is real and \(r=0\) works.

For \(d>0\), choose an optimal dual \(Z\) at \(\lambda=d\).
Since \(\bar Y=-Y\), the average \(Z_{\mathrm r}=(Z+\bar Z)/2\)
satisfies \(Z_{\mathrm r}\succeq\pm Y\) and has real positive
marginal slack \(S=d\opid_{A_0}-\tr_{A_1}Z_{\mathrm r}\).
Complete the marginal by
\begin{equation}
 \widetilde Z=Z_{\mathrm r}
   +S\otimes\opid_{A_1}/d_{A_1}.
\label{eq:robustness-marginal-completion}
\end{equation}
The added term is real positive semidefinite and has marginal \(S\).
Consequently \(\widetilde Z\) is real, dominates \(\pm Y\), and has
marginal \(d\opid_{A_0}\). This completion retains the optimal
objective value \(d\) and makes the marginal exactly proportional
to the identity, rather than merely bounded above by it.
Writing \(X=(J_{\chan N}+\bar J_{\chan N})/2\), set
\begin{equation}
 J_{\chan L}=(\widetilde Z-Y)/d,\qquad
 J_{\chan G}=(X+\widetilde Z)/(1+d).
\label{eq:robustness-optimal-decomposition}
\end{equation}
The first operator is positive because \(\widetilde Z\succeq Y\);
the second is positive because \(X\succeq0\) and
\(\widetilde Z\succeq0\). Both have identity marginal since
\(\tr_{A_1}Y=0\), \(\tr_{A_1}X=\opid_{A_0}\), and
\(\tr_{A_1}\widetilde Z=d\opid_{A_0}\). Also \(J_{\chan G}\) is real and
\(J_{\chan N}+dJ_{\chan L}=(1+d)J_{\chan G}\). This proves the upper
bound. For positive optimum the lower-bound identity forces every
optimal noise to have \(\delta(\chan L)=1\), so it is golden by
Corollary~\ref{cor:gold}. For a preparation the defining decomposition
reduces to the state robustness problem.
\end{proof}

\subsection{Composite tester and proof of the threshold}
\label{app:hypothesis}

In this subsection, we first establish the equivalence between
the operational definition of an unrestricted one-shot tester
and its Choi representation. We then derive the SDP in
Eq.~\eqref{eq:hypothesis-sdp} and prove the analytical
characterization and distillation threshold stated in
Proposition~\ref{prop:hypothesis}.

\paragraph{Choi representation of one-shot testers.}

In the input-first Choi convention, an unrestricted one-use tester
accepts a channel \(\chan L\) with probability
\(a(\chan L)=\tr(TJ_{\chan L})\), where
\(0\preceq T\preceq\eta\otimes\opid_{A_1}\) and
\(\eta\in\mathsf D(A_0)\).
To see this, purify any mixed probe into an
enlarged reference and extend its measurement by identity on the
purifying register. Up to an isometry on the reference support, any pure
probe is \((\sqrt{\eta}\otimes\opid_{A_0})\ket\Omega\), with the
reference written first and \(\ket\Omega=\sum_a\ket{aa}\).
Here \(\eta\) is the transpose of the input marginal.
Compress the measurement effect along that reference isometry.
With \(S=\sqrt\eta\otimes\opid_{A_1}\) the tester is
\(T=SMS\) for the compressed effect
\(0\preceq M\preceq\opid\).
Indeed, the output of the canonical probe is \(S J_{\chan L} S\),
so its acceptance probability is
\(\tr(MS J_{\chan L} S)=\tr(TJ_{\chan L})\).
The upper bound has unit pairing with \(J_{\chan L}\) by its TP marginal:
\(\tr[(\eta\otimes\opid_{A_1})J_{\chan L}]=\tr\eta=1\).

Conversely, \(0\preceq T\preceq S^2\) forces
\(\operatorname{supp} T\subseteq\operatorname{supp} S\), since on
\(\ker S\) the quadratic form of \(T\) vanishes.
Set \(M=S^+TS^+\).
Congruence gives
\[
0\preceq M\preceq
S^+S^2S^+
=P_{\operatorname{supp}S}
\preceq\opid.
\]
Also,
\[
SMS
=P_{\operatorname{supp}S}
TP_{\operatorname{supp}S}
=T.
\]
The canonical probe with the measurement
\(\{M,\opid-M\}\) thus implements every feasible \(T\),
including for singular \(\eta\).

This equivalence gives the tester variables for the composite
optimization in Eq.~\eqref{eq:composite-testing-definition}.

\paragraph{Derivation of the semidefinite program.}

Using the above tester representation, the optimal worst-case
type-II error can be expressed as
\begin{equation}
\begin{aligned}
\beta_\varepsilon(\chan N)
={}&
\min_{\substack{
\eta\in\mathsf D(A_0)\\
0\preceq T\preceq\eta\otimes\opid_{A_1}\\
\tr(TJ_{\chan N})\geq1-\varepsilon}}
\ \max_{\chan G\in\widehat{\mathfrak F}(A)}
\tr(TJ_{\chan G}).
\end{aligned}
\end{equation}

For fixed \(T\), a real Choi operator pairs only with
\(\operatorname{Re}T=(T+\bar T)/2\).
Consequently, the inner maximization is equivalent to
the following SDP:
\begin{equation}
\begin{aligned}
\text{maximize}\quad
&\tr\!\left[(\operatorname{Re}T)J\right]\\
\text{subject to}\quad
&J\succeq0,\\
&J=\bar J,\\
&\tr_{A_1}J=\opid_{A_0}.
\end{aligned}
\end{equation}
We take this SDP over the real symmetric operator space, where
\(J=\bar J\) is automatic. Introducing the real symmetric marginal
multiplier \(V\), the Lagrangian is
\[
\tr V+\tr\big[(\operatorname{Re}T
 -V\otimes\opid_{A_1})J\big].
\]
Its supremum over \(J\succeq0\) is finite exactly when the coefficient
of \(J\) is negative semidefinite. Thus its dual problem is
\begin{equation}
\begin{aligned}
\text{minimize}\quad
&\tr V\\
\text{subject to}\quad
&V\otimes\opid_{A_1}\succeq\operatorname{Re}T,\\
&V=V^{\mathsf T}\in\mathsf L(A_0)
\text{ real}.
\end{aligned}
\end{equation}

The real depolarizing Choi operator
\[
J_0=\frac{1}{d_{A_1}}
\opid_{A_0}\otimes\opid_{A_1}
\]
is strictly feasible relative to the real symmetric space and the
marginal equality constraint.
The dual is feasible, for instance, by choosing \(V\)
to be a sufficiently large positive multiple of the identity.
Therefore, strong duality holds, and the inner maximum
equals the attained dual minimum.
Substituting this dual minimum into the outer minimization
yields the single SDP in Eq.~\eqref{eq:hypothesis-sdp}.
The feasible tester set is compact, and the worst-case acceptance
is continuous in \(T\), since the alternative Choi set is compact.
The outer minimum is therefore attained; the inner dual minimum
can be attained at that tester as well.

\begin{proof}[Proof of Proposition~\ref{prop:hypothesis}]
Let
\[
p=1-\varepsilon,\qquad
d=\delta(\chan N),\qquad
p_*=\frac{1+d}{2}.
\]
We first obtain a lower bound valid for every admissible tester,
and then construct testers attaining the claimed acceptance
probabilities in the two parameter regimes.
Throughout the proof, acceptance refers to declaring the
tested channel to be the source channel \(\chan N\).

\medskip\noindent
\textbf{A lower bound from generalized robustness.}
By Proposition~\ref{prop:robustness}, there exist
channels \(\chan L_*,\chan G_*\in\CPTP(A)\), with
\(\chan G_*\) real, such that
\[
\chan N+d\chan L_*=(1+d)\chan G_*.
\]
By linearity and nonnegativity of every tester \(a\),
\[
a(\chan N)
\leq
a(\chan N)+d\,a(\chan L_*)
=
(1+d)a(\chan G_*).
\]
Hence, for any tester satisfying
\(a(\chan N)\geq p\),
\[
\max_{\chan G\in\widehat{\mathfrak F}(A)}
a(\chan G)
\geq a(\chan G_*)
\geq\frac{p}{1+d}.
\]
Minimizing over all feasible testers gives
\[
\beta_\varepsilon(\chan N)
\geq\frac{p}{1+d}.
\]

\medskip\noindent\textbf{A tester with the same acceptance on every real channel.}
The key ingredient for achievability is a tester that attains the optimal conjugate-discrimination bias on the source channel while accepting every real channel with the same probability.

Use the real probe \(\widehat\rho\) and measurement effect \(E_+\) constructed in the proof of Theorem~\ref{thm:dist}. Denote the corresponding tester by
\[
a_*(\chan K)
=\tr\!\big(E_+(\chan K\otimes\id_{RC})(\widehat\rho)\big).
\]
It is a valid unrestricted one-shot tester: the probe is real,
but the effect \(E_+\) need not be real. It is important not to impose
a real-measurement constraint in this discrimination problem, as
discussed in Sec.~\ref{sec:hypothesis-testing}. The preceding construction gives
\[
a_*(\chan N)=p_*=\tfrac12(1+d),\qquad
E_++\bar E_+=\opid_{A_1RC}.
\]
For any \(\chan G\in\widehat{\mathfrak F}(A)\), the state
\(\xi_{\chan G}=(\chan G\otimes\id_{RC})(\widehat\rho)\) is real. Therefore
\[
\begin{aligned}
a_*(\chan G)
 &=\tr(E_+\xi_{\chan G})
 =\overline{\tr(E_+\xi_{\chan G})}
 =\tr(\bar E_+\xi_{\chan G}),\\
2a_*(\chan G)
 &=\tr\big((E_++\bar E_+)\xi_{\chan G}\big)=1.
\end{aligned}
\]
The trace in the first line is real because it is a measurement probability. This shows that \(a_*(\chan G)=1/2\) for every real alternative, independently of \(\chan G\).

\medskip\noindent\textbf{The regime \(0<p\leq p_*\).}
Set \(\alpha=p/p_*\in(0,1]\). After running \(a_*\), accept with probability \(\alpha\) whenever it would accept, and otherwise reject. Equivalently, replace its acceptance effect by \(\alpha E_+\), whose complement is still positive. This gives the valid tester \(a=\alpha a_*\), with
\[
a(\chan N)=\alpha p_*=p,\qquad
\max_{\chan G\in\widehat{\mathfrak F}(A)}a(\chan G)
=\frac{\alpha}{2}
=\frac{p}{1+d}.
\]
It attains the lower bound and proves Eq.~\eqref{eq:hyp-exact}.

\medskip\noindent\textbf{The regime \(p>p_*\).}
This regime is possible only for \(d<1\). Let \(a_{\mathrm{all}}\) be the tester that always accepts, so \(a_{\mathrm{all}}(\chan K)=1\) for every channel. Mix it with \(a_*\), using the probability
\[
w=\frac{p-p_*}{1-p_*}\in(0,1],
\qquad
a=(1-w)a_*+wa_{\mathrm{all}}.
\]
The tester \(a\) accepts \(\chan N\) with probability
\((1-w)p_*+w=p\). On every real alternative its acceptance probability is
\[
(1-w)\frac12+w
=\frac{1+w}{2}
=\frac{p-d}{1-d}.
\]
This feasible construction proves the upper bound in Eq.~\eqref{eq:hyp-bounds}. At \(d=1\) we have \(p_*=1\), so all allowed \(p\) belong to the first regime and this division by \(1-d\) is unnecessary. At \(d=0\), the lower and upper bounds both give \(\beta_\varepsilon=p\), consistently with \(\chan N\) itself being a real alternative.

\medskip\noindent\textbf{The distillation threshold.}
If \(p\leq p_*\), the exact expression gives
\(\beta_\varepsilon=p/(1+d)\leq1/2\).
If \(p>p_*\), the lower bound gives
\(\beta_\varepsilon\geq p/(1+d)>1/2\).
Since \(H_\varepsilon=-\log_2\beta_\varepsilon\), these two statements imply
\[
H_\varepsilon(\chan N)\geq1
\quad\Longleftrightarrow\quad
p\leq\tfrac12(1+d)
\quad\Longleftrightarrow\quad
\varepsilon\geq\tfrac12(1-d).
\]
By Theorem~\ref{thm:dist}, the last inequality is exactly the condition for simulating \(\chan F\) with diamond error at most \(\varepsilon\), in either \(\RSC\) or \(\MRSC\).
\end{proof}
\subsection{Implementation of the heralded protocol}
\label{app:heralded}

Different Choi supports permit a conclusive flag, while equal supports imply a two-sided CP comparison that forbids it.

\begin{proof}[Proof of Proposition~\ref{prop:heralded-exact}]
Suppose the Choi supports coincide. On the common support both operators
are positive definite, so a finite \(a\geq1\) satisfies
\(J_{\chan N}\preceq aJ_{\conj{\chan N}}\) and
\(J_{\conj{\chan N}}\preceq aJ_{\chan N}\).
A one-slot success branch \(\Theta_{\rm s}\) is linear and preserves
CP order by its real circuit realization, even for trace-decreasing
CP slot maps. Furthermore, its preprocessing and successful
postprocessing branch are real, so
\(\Theta_{\rm s}[\conj{\chan N}]=\conj{\Theta_{\rm s}[\chan N]}\).
The first inequality gives
\(\Theta_{\rm s}[\chan N]\preceq_{\rm CP}
a\Theta_{\rm s}[\conj{\chan N}]\).
If real heralded distillation were possible with \(p>0\), these
two maps before rescaling would be \(p\chan F\) and
\(p\conj{\chan F}\). On \(\proj0\), the resulting
inequality \(p\omega_+\preceq ap\omega_-\) is impossible because the
states have orthogonal supports. This proves \(1\Rightarrow2\).

Now suppose the Choi supports differ. The two Choi operators are conjugates and hence have the same rank. Therefore the support of \(J_{\chan N}\) has a nonzero projection onto the kernel of \(J_{\conj{\chan N}}\). Feed one half of a real maximally entangled state into \(\chan N\), obtaining the normalized Choi state \(J_{\chan N}/d_{A_0}\), where \(d_{A_0}\) is the source input dimension. Use effects
\[
E_+=\tfrac12 P_{\ker J_{\conj{\chan N}}},\qquad
E_-=\bar E_+,\qquad E_0=\opid-E_+-E_- .
\]
They form a POVM because each of the first two is bounded above by \(\opid/2\). Under \(\chan N\), the \(+\) effect has positive probability and the \(-\) effect has probability zero, since \(E_-=\tfrac12 P_{\ker J_{\chan N}}\). A measure-and-prepare operation outputs \(\omega_+\) or \(\omega_-\) on these effects with the \emph{same} real success label. On \(E_0\) it outputs a real state with a different real failure label. The combined instrument is real: conjugation interchanges the two success terms and fixes the failure term. Route the target input through memory and use the program processor of Proposition~\ref{prop:gold} on success. The success probability is
\(p=\tr(E_+ J_{\chan N})/d_{A_0}>0\), independently of the target input.
This probability certifies feasibility, without claiming that the
chosen maximally entangled probe or POVM is optimal.
On failure the postprocessing can discard the program and apply a fixed
real qubit channel \(\chan G\) to the stored input. This yields the failure
map \((1-p)\chan G\) on \(\chan N\). The full real instrument is trace
preserving when the two flags are summed. This adapts the unambiguous channel discrimination construction of Ref.~\cite{WangYingUnambiguous} to a real instrument, and proves \(2\Rightarrow1\).

For \(2\Leftrightarrow3\), substitute \(X_{\chan N}=(J_{\chan N}+J_{\conj{\chan N}})/2\) and \(Y_{\chan N}=(J_{\chan N}-J_{\conj{\chan N}})/2\) into Eq.~\eqref{eq:dilution-cone}. For \(t<1\) its positivity constraint is
\[
 (1+t)J_{\chan N}-(1-t)J_{\conj{\chan N}}\succeq0 .
\]
This gives \(J_{\conj{\chan N}}\preceq aJ_{\chan N}\) with \(a=(1+t)/(1-t)\). Conjugation gives the reverse comparison with the same \(a\). Conversely, when the supports coincide the finite comparison factor above gives a feasible \(t=(a-1)/(a+1)<1\). Thus \(c(\chan N)<1\) holds exactly when the supports coincide, completing the equivalence.
\end{proof}

\section{Reference programming and exact dilution}
\label{app:programming-dilution}

We first calibrate the reference strength and construct a real
processor that implements a target channel and its conjugate using
orthogonal program states. We then prove the exact dilution criterion
for both free-superchannel classes, including its spectral and
max-relative-entropy formulations, and connect these channel-level
results to state conversions and ideal-reference copy counts.

\subsection{Geometry of the reference family}
\label{app:reference-geometry}

A real basis input separates the endpoint outputs, which fixes the scale for all mixtures.

\begin{proof}[Proof of Lemma~\ref{lem:reference-strength}]
The real input \(\proj0\) gives the orthogonal outputs
\(\omega_\pm\) for \(\chan F\) and \(\conj{\chan F}\), so
\[
2=\|\omega_+-\omega_-\|_1
\leq\|\chan F-\conj{\chan F}\|_\diamond\leq2.
\]
The last inequality uses the unit diamond norm of a channel.
By Eq.~\eqref{eq:reference},
\[
\begin{aligned}
\chan F_t-\conj{\chan F_t}
&=t(\chan F-\conj{\chan F}),\\
\chan F_t-\chan F_s
&=\tfrac{t-s}{2}(\chan F-\conj{\chan F}).
\end{aligned}
\]
Homogeneity of the diamond norm and the half-diamond-distance
convention therefore give
\(\delta(\chan F_t)=t\) and
\(\dd(\chan F_t,\chan F_s)=|t-s|/2\).
Both formulas hold throughout the closed strength interval.
\end{proof}

\subsection{Real programmable processing}
\label{app:reference-processor}

Real-Hilbert-space simulation provides a broader background for
representing complex dynamics using real operations
~\cite{McKagueMoscaGisin}. The following lemma restates the
specific real processor of Wu \emph{et al.}%
~\cite{WuDynamic}.
For a target Kraus operator \(C_a+iD_a\), tracing out their output
program in Eq.~(E55) gives the real block rows
\([C_a,D_a]\) and \([-D_a,C_a]\). The second row below has the
opposite overall sign, which leaves its CP map unchanged on every
joint input. A single qubit program suffices for every finite-dimensional
target channel, while the real processor and its memory are chosen
according to the target channel. The rows for \(B_0\to B_1\) have
size \(d_{B_1}\times 2d_{B_0}\).
We then employ the preprocessing--slot--postprocessing
architecture of Proposition~14 in Appendix~A of
Ref.~\cite{LuoCoherence}, where the memory carries
the target input and the reference channel supplies
the program state.

\begin{lemma}[Real programmable simulation of conjugate channels]
\label{lem:real-program}
Let \(C\) be a qubit program register with the orthogonal
program states
\[
\omega_\pm=\ket{\pm i}\!\bra{\pm i},
\qquad
\ket{\pm i}=\frac{\ket0\pm i\ket1}{\sqrt2}.
\]
For any finite-dimensional quantum channel
\(\chan M\in\CPTP(B_0\to B_1)\), there exists a real
channel
\[
\chan Q_{\chan M}:CB_0\longrightarrow B_1
\]
such that, for every \(X\in\mathsf L(B_0)\),
\begin{equation}
\begin{aligned}
\chan Q_{\chan M}(\omega_+\otimes X)
&=\chan M(X),\\
\chan Q_{\chan M}(\omega_-\otimes X)
&=\conj{\chan M}(X).
\end{aligned}
\label{eq:program-action}
\end{equation}
Moreover, if
\[
\chan M(X)=\sum_j K_jXK_j^\dagger,
\qquad K_j=R_j+iI_j,
\]
where \(R_j\) and \(I_j\) are real matrices, then
\(\chan Q_{\chan M}\) admits the real Kraus representation
\begin{equation}
\chan Q_{\chan M}(Z)
=
\sum_j\sum_{k=0}^1
L_{j,k}ZL_{j,k}^{\mathsf T},
\label{eq:real-program-processor}
\end{equation}
with
\begin{equation}
\begin{aligned}
L_{j,0}
&=\bra0_C\otimes R_j+\bra1_C\otimes I_j,\\
L_{j,1}
&=\bra0_C\otimes I_j-\bra1_C\otimes R_j.
\end{aligned}
\label{eq:golden-real-kraus}
\end{equation}
Consequently, for any \(p\in[0,1]\),
\begin{align}
&\chan Q_{\chan M}
\bigl((p\omega_++(1-p)\omega_-)\otimes X\bigr)
\nonumber\\
&\qquad=p\chan M(X)+(1-p)\conj{\chan M}(X).
\label{eq:program-mixture}
\end{align}
\end{lemma}

\begin{proof}
Every \(L_{j,k}\) is real, so Eq.~\eqref{eq:real-program-processor}
defines a completely positive map with a real Kraus representation.
To verify trace preservation, define
\[
\begin{aligned}
A&=\sum_j(R_j^{\mathsf T}R_j+I_j^{\mathsf T}I_j),\\
B&=\sum_j(R_j^{\mathsf T}I_j-I_j^{\mathsf T}R_j).
\end{aligned}
\]
The target Kraus completeness relation gives
\(A+iB=\sum_jK_j^\dagger K_j=\opid_{B_0}\).
Since \(A\) and \(B\) are real, \(A=\opid_{B_0}\) and \(B=0\).
Summing the adjoint products of the two real block rows yields
\begin{equation}
\sum_{j,k}L_{j,k}^{\mathsf T}L_{j,k}
=\begin{pmatrix}A&B\\-B&A\end{pmatrix}
=\opid_{CB_0}.
\label{eq:golden-completeness}
\end{equation}
Thus the processor is a real CPTP map on its entire joint input,
not only on the two designated program states.

For the action on the two program states, direct substitution gives
\begin{equation}
\begin{aligned}
L_{j,0}(\ket{+i}\otimes\opid_{B_0})&=K_j/\sqrt2,\\
L_{j,1}(\ket{+i}\otimes\opid_{B_0})&=-iK_j/\sqrt2,\\
L_{j,0}(\ket{-i}\otimes\opid_{B_0})&=\bar K_j/\sqrt2,\\
L_{j,1}(\ket{-i}\otimes\opid_{B_0})&=i\bar K_j/\sqrt2.
\end{aligned}
\label{eq:real-program-effective-kraus}
\end{equation}
The two effective Kraus operators for each \(j\) differ only by a
phase within each program branch. Hence summing their CP maps gives
\(\chan M\) for \(\omega_+\) and \(\conj{\chan M}\) for \(\omega_-\),
as identities on all linear input operators \(X\).
Linearity in the program state proves Eq.~\eqref{eq:program-mixture}.
The identities also hold after tensoring with the identity map on
any reference system.
\end{proof}

\begin{proof}[Proof of Proposition~\ref{prop:gold}]
Let the preprocessing be the real channel
\(\chan P(X)=\proj0_{A_0}\otimes X_E\), where \(E\simeq B_0\)
stores the target input unchanged in the chosen real bases.
Identify the reference output \(A_1\) with the program register \(C\)
and apply the real postprocessing \(\chan Q_{\chan M}\) of
Lemma~\ref{lem:real-program} to \(CE\). Since
\(\chan F_t(\proj0)=\tau_t\), the resulting real superchannel
has the action
\begin{equation}
 X\longmapsto
 \chan Q_{\chan M}(\tau_t\otimes X)
 =p_t\chan M(X)+(1-p_t)\conj{\chan M}(X).
\label{eq:golden-superchannel-construction}
\end{equation}
For any joint input \(\eta_{B_0R}\), the same circuit acts as
\[
\begin{aligned}
(\chan Q_{\chan M}\otimes\id_R)(\tau_t\otimes\eta)
={}&p_t(\chan M\otimes\id_R)(\eta)\\
&+q_t(\conj{\chan M}\otimes\id_R)(\eta).
\end{aligned}
\]
Thus the construction simulates the entire channel, including
its action on entangled inputs. The preprocessing and processor
are independent of \(t\), and the circuit uses only one reference
call.

To obtain \(\chan R_{\tau_t}\) from \(\chan F_t\), feed the real
state \(\proj0\) into the slot and retain its output. Conversely,
use the preparation slot to supply \(\tau_t\), while storing the
unknown target input in memory, and apply \(\chan Q_{\chan F}\).
This implements \(\chan F_t\) and proves
Eq.~\eqref{eq:reference-program-equivalence}.
At \(t=1\), the processor simulates any fixed finite-dimensional
target, in particular the joint channel \(\chan F^{\otimes m}\)
for every finite \(m\geq1\). Conversely, pad the other \(m-1\)
inputs by \(\proj0\) and trace their outputs to recover \(\chan F\)
by real processing. These are single-slot conversions of joint
channels, as in Eq.~\eqref{eq:golden-tensor-equivalence}.
\end{proof}

\subsection{The exact dilution cone and its spectral form}
\label{app:exact-dilution}

Real preservation of the reference midpoint controls the converse, while the programmable processor gives the reverse construction.

\begin{proof}[Proof of Theorem~\ref{thm:dilution}]
\emph{Necessity under \(\MRSC\).}
Let \(\Theta\in\MRSC\) and write
\[
J_+=J_{\Theta[\chan F]},\qquad
J_-=J_{\Theta[\conj{\chan F}]}.
\]
Both are CPTP Choi operators. Since the midpoint
\(\chan F_0=(\chan F+\conj{\chan F})/2\) is a real channel,
isolated real preservation implies
\begin{equation}
J_++J_-=\bar J_++\bar J_-.
\label{eq:dilution-mrsc-midpoint}
\end{equation}
In particular, this does not require conjugation covariance of
\(\Theta\) on arbitrary channel slots.
Set \(J_t=J_{\Theta[\chan F_t]}=p_tJ_++q_tJ_-\), and let
\(X_t=(J_t+\bar J_t)/2\), \(Y_t=(J_t-\bar J_t)/2\).
For \(t>0\), use \(p_t-q_t=t\) and
\(\bar J_+=J_++J_--\bar J_-\) to obtain
\begin{equation}
\begin{aligned}
tX_t+Y_t
&=p_tJ_t-q_t\bar J_t\\
&=p_t^2J_++p_tq_tJ_-
   -p_tq_t\bar J_+-q_t^2\bar J_-\\
&=t(p_tJ_++q_t\bar J_-)\succeq0.
\end{aligned}
\label{eq:dilution-mrsc-converse}
\end{equation}
For \(t=0\), the output is real by definition, hence \(Y_0=0\).
Thus Eq.~\eqref{eq:dilution-cone} is necessary even in the
larger free class.

\emph{Sufficiency under \(\RSC\).}
Suppose that \(tX_{\chan M}+Y_{\chan M}\succeq0\) for a CPTP
channel \(\chan M\) and \(t>0\). Define a program channel
\(\chan K_t\) by its Choi operator
\begin{equation}
J_{\chan K_t}=X_{\chan M}+t^{-1}Y_{\chan M}.
\label{eq:dilution-program-channel}
\end{equation}
It is positive by assumption and satisfies
\(\tr_{B_1}J_{\chan K_t}=\opid_{B_0}\) since the even component
has the identity marginal and the odd component has zero marginal.
Hence it is CPTP. Proposition~\ref{prop:gold} supplies a real
superchannel that maps \(\chan F_t\) to
\(p_t\chan K_t+q_t\conj{\chan K_t}\). Its Choi operator is
\[
\begin{aligned}
p_tJ_{\chan K_t}+q_t\bar J_{\chan K_t}
&=(p_t+q_t)X_{\chan M}
 +\tfrac{p_t-q_t}{t}Y_{\chan M}\\
&=J_{\chan M}.
\end{aligned}
\]
At \(t=0\), the cone condition is \(Y_{\chan M}\succeq0\).
Since \(\tr Y_{\chan M}=0\), it forces \(Y_{\chan M}=0\).
Such a real target is implemented directly by real processing,
with the slot fed a fixed real input and its output discarded.
At \(t=1\), the cone condition is simply \(J_{\chan M}\succeq0\).
As \(\RSC\subseteq\MRSC\), the necessity and sufficiency arguments
establish equality of the two reachable sets for every strength.
In particular, the reachable channels are exactly the mixtures
\(p_t\chan K+q_t\conj{\chan K}\) with \(\chan K\) CPTP,
including at \(t=0\). This proves Eq.~\eqref{eq:cost}.

\emph{Spectral characterization.}
Write \(X=X_{\chan M}\) and \(Y=Y_{\chan M}\).
The two operators \(X+Y=J_{\chan M}\) and
\(X-Y=\bar J_{\chan M}\) are positive semidefinite. If
\(v\in\ker X\), their nonnegative quadratic forms on \(v\)
sum to zero. Therefore both operators annihilate \(v\), and
\(Yv=0\). Since \(Y\) is Hermitian, this shows that \(Y\)
is supported on \(\operatorname{supp}X\).

The support of the real positive operator \(X\) is invariant under
conjugation. On this support, congruence by \((X^+)^{1/2}\)
transforms the cone condition into
\[
t\opid_{\operatorname{supp}X}+D\succeq0,
\qquad D=(X^+)^{1/2}Y(X^+)^{1/2}.
\]
No additional constraint arises on \(\ker X\), since both terms
of the original cone vanish there. The Hermitian operator \(D\)
satisfies \(\bar D=-D\). If \(Dv=\mu v\), then
\(D\bar v=-\mu\bar v\); thus its spectrum on the support is
symmetric about zero. Consequently, the smallest nonnegative
feasible strength is \(-\lambda_{\min}(D)=\|D\|_\infty\).
It is at most one because \(X\pm Y\succeq0\), equivalently
\(-\opid_{\operatorname{supp}X}\preceq D\preceq
\opid_{\operatorname{supp}X}\). This proves
Eq.~\eqref{eq:cost-spectral}, without requiring invertibility of
\(X\) on the full Choi space.

\emph{Approximate cost and attainment.}
For smoothing, the feasible pairs \((t,J_{\chan L})\) satisfy
\(t\in[0,1]\), CPTP normalization,
\(tX_{\chan L}+Y_{\chan L}\succeq0\), and
\(\dd(\chan L,\chan M)\leq\varepsilon\).
These constraints define a closed subset of the compact product
of the strength interval and the fixed-type CPTP Choi set;
it is nonempty because \((1,J_{\chan M})\) is feasible.
Hence the minimum over \(t\) is attained. For each feasible
approximant \(\chan L\), the least feasible strength is precisely
\(c(\chan L)\), so minimizing over the diamond ball gives
Eq.~\eqref{eq:smooth-cost}. The reachable-set equality already
proved ensures that this cost is the same for \(\RSC\) and \(\MRSC\).
The joint cone constraint is not asserted to be affine in the
pair \((t,J_{\chan L})\); the fixed-strength problem is the SDP
of Appendix~\ref{app:smoothing}.
\end{proof}

\paragraph{SDP comparison and one-shot reversibility.}
The inequality in Corollary~\ref{cor:cost}
also admits a direct SDP proof.
Proposition~\ref{prop:robustness}, applied to
the target type \(B=(B_0,B_1)\), gives
\[
\delta(\chan M)
=\min_{\lambda,Z}
\big\{\lambda:
Z\succeq Y_{\chan M},\;
Z\succeq-Y_{\chan M},\;
\tr_{B_1}Z\preceq\lambda\opid_{B_0}
\big\},
\]
where \(Z=Z^\dagger\in\mathsf L(B_0B_1)\)
and \(\lambda\in\mathbb R\).
For any feasible dilution strength \(t\)
in Eq.~\eqref{eq:cost}, conjugation gives
\(tX_{\chan M}\succeq\pm Y_{\chan M}\).
The choice \(Z=tX_{\chan M}\), \(\lambda=t\)
is therefore feasible for this SDP, because
\[
\tr_{B_1}Z
=t\tr_{B_1}X_{\chan M}=t\opid_{B_0}.
\]
Thus \(\delta(\chan M)\leq t\), and minimizing
over feasible strengths recovers
\(\delta(\chan M)\leq c(\chan M)\).
More precisely, the exact dilution optimization
is the distillation SDP with the additional
restrictions \(Z=tX_{\chan M}\), \(\lambda=t\),
and \(t\in[0,1]\).
Allowing a general auxiliary operator \(Z\)
can lower the optimum, which explains the
distillation--dilution gap from the viewpoint
of convex optimization.

This comparison gives the following criterion
for exact one-shot reversibility with respect
to the reference family:
\begin{equation}
c(\chan M)=\delta(\chan M)
\quad\Longleftrightarrow\quad
\delta(\chan M)X_{\chan M}
\succeq\pm Y_{\chan M}.
\label{eq:one-shot-reversibility}
\end{equation}
If \(c(\chan M)=\delta(\chan M)\), the minimum
in Eq.~\eqref{eq:cost} is attained at
\(t=\delta(\chan M)\), and conjugation supplies
both positivity inequalities.
Conversely, those inequalities make
\(t=\delta(\chan M)\in[0,1]\) feasible for dilution.
Hence \(c(\chan M)\leq\delta(\chan M)\), and
Corollary~\ref{cor:cost} gives equality.

Equivalently, reversibility holds precisely
when the diamond-norm SDP admits the particular optimal solution
\[
(\lambda^\star,Z^\star)
=\big(\delta(\chan M),\,
\delta(\chan M)X_{\chan M}\big).
\]
By Theorems~\ref{thm:dist} and \ref{thm:dilution},
it is also equivalent to an exact round trip
\[
\chan M
\xrightarrow{\RSC}\chan F_{\delta(\chan M)}
\xrightarrow{\RSC}\chan M.
\]
The first conversion always exists by optimal
distillation. The second exists if and only if
\(c(\chan M)\leq\delta(\chan M)\), which is
equivalent to equality.

\paragraph{Relation to the conjugate max-relative entropy.}
For channels \(\chan N,\chan M\) of the same type,
define the max-relative entropy using CP order
on the channel maps~\cite{WangWildeChannelBoxes},
\[
D_{\max}(\chan N\Vert\chan M)
=\log_2\inf\{a>0:J_{\chan N}\preceq aJ_{\chan M}\}.
\]
If there is no finite feasible \(a\), its value is
\(+\infty\). The Choi operators have equal nonzero trace,
so feasible \(a\) are at least one. The infimum is
attained when finite by closedness of the constraint.
For the conjugate pair, we have
\[
aJ_{\conj{\chan N}}-J_{\chan N}
=(a-1)X_{\chan N}-(a+1)Y_{\chan N}.
\]
Positivity is equivalent, after conjugation and
division by \(a+1\), to the dilution criterion at
\(t=(a-1)/(a+1)\). This change of variable increases
from \([1,\infty)\) onto \([0,1)\). Taking the smallest
feasible value gives
\begin{equation}
\begin{aligned}
D_{\max}(\chan N\Vert\conj{\chan N})
&=\log_2\frac{1+c(\chan N)}{1-c(\chan N)},\\
c(\chan N)
&=\tanh\!\left(\tfrac{\ln2}{2}
D_{\max}(\chan N\Vert\conj{\chan N})\right).
\end{aligned}
\label{eq:cost-max-divergence}
\end{equation}
The two formulas use their limits at \(c=1\) and
\(D_{\max}=+\infty\), respectively. Indeed, a finite
comparison coefficient exists exactly when dilution is
possible at some \(t<1\). At the other endpoint, a
comparison with \(a=1\) forces Choi equality by the
equal-trace condition, so \(D_{\max}=0\) and \(c=0\)
exactly for real channels.

For a conjugate state pair the two domination inequalities in the
symmetric cost formula~\cite{SalzmannSD}
are conjugates of one another. The factor \(2M-1=(1+t)/(1-t)\) for \(t<1\)
therefore gives precisely the same threshold for preparations.
For channels, Eq.~\eqref{eq:cost-max-divergence} uses CP order on
the two maps, as in the channel max-relative entropy
of Ref.~\cite{WangWildeChannelBoxes}.

\subsection{State conversions as special cases}

\paragraph{One-shot state and channel conversion.}
\label{sec:static-dynamic}
A state \(\rho\) can be represented by the preparation channel \(\chan R_\rho\), which has a trivial input and Choi operator \(\rho\). On preparation channels, a real superchannel is equivalent to an ordinary real channel acting on the supplied state. Any memory in the real preprocessing is prepared independently of the source in a real state and can be included in the real postprocessing. Conversely, any ordinary real channel is implemented by a real superchannel on preparation slots, by taking the memory to be trivial. Proposition~\ref{prop:gold} identifies the channel reference \(\chan F_t\) with preparation of the state \(\tau_t\), so either representation gives the same conversion power in these tasks.

\emph{Distillation.}
Wu \emph{et al.} announced the optimal squared fidelity to \(\omega_+\) in Ref.~\cite{WuStatic} and proved it in the companion paper~\cite{WuStateConversion}. If \(I_{\rm R}(\rho)\) is the state robustness of imaginarity, that optimum over real operations is \((1+I_{\rm R}(\rho))/2\), with \(I_{\rm R}(\rho)=\tfrac12\|\rho-\bar\rho\|_1\)~\cite{WuStateConversion}. The output difference of \(\chan R_\rho\) and \(\chan R_{\bar\rho}\), including any reference in the probe, is \((\rho-\bar\rho)\otimes\eta\) for a reference state \(\eta\). Its trace norm is \(\|\rho-\bar\rho\|_1\), since \(\|\eta\|_1=1\). Thus \(\delta(\chan R_\rho)=I_{\rm R}(\rho)\), and Eq.~\eqref{eq:fidelity} gives the same optimum for the ideal reference. Equation~\eqref{eq:dist-error} also gives the minimum trace-distance error \((s-I_{\rm R}(\rho))_+/2\) to any noisy state reference \(\tau_s\). For a general channel, the corresponding bias optimizes over the common input probe and its reference. Example~\ref{ex:choi} shows how that optimization can improve on testing the Choi state alone.

\emph{Dilution.}
For qubit states, the deterministic conversion criterion of Wu \emph{et al.} specifies the reachable region in Bloch coordinates~\cite{WuStateConversion}. Write the target as \(\rho=(\opid+x\sigma_x+y\sigma_y+z\sigma_z)/2\) and the noisy source as \(\tau_t=(\opid+t\sigma_y)/2\). For \(y\ne0\), their criterion reduces to \(y^2\leq t^2(1-x^2-z^2)\), which implies the separate bound \(y^2\leq t^2\). The same inequality follows from Eq.~\eqref{eq:dilution-cone} for \(\chan M=\chan R_\rho\): the matrix \(tX_{\chan R_\rho}+Y_{\chan R_\rho}\) is \((t\opid+tx\sigma_x+y\sigma_y+tz\sigma_z)/2\), and its smaller eigenvalue is nonnegative precisely under this condition. Hence
\begin{equation}
c(\chan R_\rho)=
\begin{cases}
|y|/\sqrt{1-x^2-z^2},&y\ne0,\\
0,&y=0.
\end{cases}
\label{eq:qubit-preparation-dilution-cost}
\end{equation}
For a nonreal qubit state, Bloch-ball positivity gives
\(1-x^2-z^2\geq y^2>0\), so the denominator is well defined
and the cost belongs to \((0,1]\). The separate real-state case
also covers pure real states, for which the ratio may be undefined. Equation~\eqref{eq:cost} extends the noisy-reference calculation to all finite-dimensional state targets and to channels, where the positive matrix is a Choi operator with an input trace constraint. Equation~\eqref{eq:smooth-cost} reduces to minimizing this state cost over the trace-distance ball about \(\rho\) when the target has trivial input.

\emph{Heralded pure-state conversion.}
For a nonreal pure target \(\ket\phi\), the optimal exact success probability from \(\ket\psi\) is \(\min\{1,g(\psi)/g(\phi)\}\), where \(g(\psi)=(1-|\langle\psi|\bar\psi\rangle|)/2\)~\cite{WuStatic,WuStateConversion}. This includes deterministic pure-state conversion when the probability is one. Setting \(\ket\phi=\ket{+i}\) gives the success probability \(1-|\langle\psi|\bar\psi\rangle|\), which is positive exactly when the two rank-one Choi supports of \(\chan R_{\proj{\psi}}\) and its conjugate differ, in agreement with Proposition~\ref{prop:heralded-exact}. For a nonreal pure qubit target, the dilution criterion above gives \(c(\chan R_{\proj{\psi}})=1\), whereas the deterministic distillation strength can be strictly smaller than one. The mixed-state conjugate-pair framework is developed in Ref.~\cite{KondraDattaStreltsov} and recovered from Theorem~\ref{thm:disc-conversion} on preparation channels.

\subsection{Ideal-reference copy counts}
\label{app:copy-counting}

For each finite \(m\geq1\), Proposition~\ref{prop:gold} gives
interconversion between the joint channel \(\chan F^{\otimes m}\) and
\(\chan F\). Compose these conversions in the two directions and
use diamond contractivity to obtain the same optimal distillation
error \((1-d)/2\) for every \(m\), where \(d=\delta(\chan N)\).
Both conversions are real, so the argument applies also to \(\MRSC\).
The supremum of feasible positive copy counts within error
\(\varepsilon\), with zero always allowed, and the minimum ideal
copy cost are therefore
\begin{align}
 D_\varepsilon^{\rm copies}(\chan N)
 &=\begin{cases}0 & \varepsilon<(1-d)/2,\\
                +\infty & \varepsilon\geq(1-d)/2,\end{cases}
\label{eq:copies-dist}\\
 C_\varepsilon^{\rm copies}(\chan N)
 &=\begin{cases}0 & \varepsilon\geq d/2,\\
                1 & \varepsilon<d/2.\end{cases}
\label{eq:copies-cost}
\end{align}
The second equality is Corollary~\ref{cor:cost}. The count at
\(m=0\) allows any real implementation of the target type.

Here \(+\infty\) in Eq.~\eqref{eq:copies-dist} means that every
finite positive joint target size is feasible at the stated error;
it does not assert the existence of a superchannel with an
infinite-dimensional output or arbitrarily many adaptive calls.

The implementation after a single source use is the correlated
mixture
\[
\chan L_m=p_d\chan F^{\otimes m}
           +q_d\conj{\chan F}^{\otimes m},
\]
using one program for the entire joint target. Its diamond
error relative to \(\chan F^{\otimes m}\) is
\(q_d=1-p_d\), because the two branches are perfectly distinguished
on \(\ket0^{\otimes m}\).
For comparison, the channel \(\chan F_d^{\otimes m}\), which
represents \(m\) independent noisy references, contains the ideal
branch with weight \(p_d^m\). By convexity of the diamond distance
its error relative to \(\chan F^{\otimes m}\) is at most
\(1-p_d^m\). The same real product probe gives orthogonal outputs
for all sign patterns, and the trace distance to the ideal output
is exactly \(1-p_d^m\). Hence
\begin{equation}
\begin{aligned}
\dd(\chan L_m,\chan F^{\otimes m})&=1-p_d,\\
\dd(\chan F_d^{\otimes m},\chan F^{\otimes m})&=1-p_d^m.
\end{aligned}
\label{eq:reference-correlated-independent-errors}
\end{equation}
The second equality concerns the unprocessed product channel;
it is not a claim about optimal protocols with multiple source
calls. The comparison highlights the distinction between a shared
program for a joint target and independent noisy implementations.

\section{Approximate dilution and analytical counterexamples}
\label{app:approximation}

This appendix develops the fixed-strength semidefinite
program for approximate dilution and proves the bounds
and smoothed-robustness formula of Sec.~\ref{sec:dilution-bounds}.
It also establishes the embedding invariance and quantitative
cost separation used in Proposition~\ref{prop:profile-incompleteness},
and gives a qutrit-to-qutrit variant of that construction.

\subsection{Smoothed-cost SDP}
\label{app:smoothing}

\paragraph{Optimization at fixed reference strength.}
Fix a target channel \(\chan M\in\CPTP(B)\) and a reference
strength \(t\in[0,1]\). By Theorem~\ref{thm:dilution},
a channel with Choi operator \(J'\) is reachable from
\(\chan F_t\) if and only if \(J'\) satisfies the CPTP
constraints and the dilution cone condition. Define
\[
X'=\tfrac12(J'+\bar J'),\qquad
Y'=\tfrac12(J'-\bar J').
\]
Combining Eq.~\eqref{eq:dilution-error-reachable-set}
with the diamond-distance SDP in
Eq.~\eqref{eq:channel-distance-sdp} gives
\begin{equation}
\begin{aligned}
e_t(\chan M)=\min_{J',Z,\lambda}\quad &\lambda\\
\text{subject to}\quad
&J'\succeq0,\qquad Z=Z^\dagger,\\
&\tr_{B_1}J'=\opid_{B_0},\\
&tX'+Y'\succeq0,\\
&Z\succeq\pm\tfrac12(J'-J_{\chan M}),\\
&\tr_{B_1}Z\preceq\lambda\opid_{B_0}.
\end{aligned}
\label{eq:fixed-strength-error-sdp}
\end{equation}
All operator variables act on \(B_0B_1\), and
\(\lambda\in\mathbb R\). The two signed inequalities
imply \(Z\succeq0\) and hence \(\lambda\geq0\).
At fixed \(t\) the constraints are affine or semidefinite
in the optimization variables (over the real vector
space of Hermitian matrices). In particular, entrywise
conjugation is real-linear. The program is feasible,
since a real channel is reachable at every strength
and its diamond distance from the target is finite.
On a finite objective sublevel, \(J'\) and \(Z\) are
positive semidefinite with bounded traces, so the
minimum is attained. The same SDP applies to \(\RSC\)
and \(\MRSC\) by their common reference reachable sets.

An optimal \(J'\) also specifies an achievable simulator.
For \(t>0\), the program channel with Choi operator
\(X'+Y'/t\) implements this simulator through the real
processor of Lemma~\ref{lem:real-program}.
For \(t=0\), the cone condition forces \(Y'=0\), since
\(Y'\succeq0\) and \(\tr Y'=0\); the resulting real
channel can be implemented directly.
Thus the SDP determines both an optimal error and a
constructive approximation.

\paragraph{Dependence on the reference strength.}
For \(0\leq t_1\leq t_2\leq1\), the reachable sets
are nested because \(X'\succeq0\) and
\[
t_2X'+Y'=(t_1X'+Y')+(t_2-t_1)X'.
\]
In addition, the optimal error is Lipschitz continuous
in the reference strength:
\begin{equation}
0\leq e_{t_1}(\chan M)-e_{t_2}(\chan M)
\leq\tfrac12(t_2-t_1).
\label{eq:dilution-error-strength-lipschitz}
\end{equation}
Indeed, choose an optimal real superchannel
\(\Theta_2\) for strength \(t_2\). Applying the same
superchannel to \(\chan F_{t_1}\), the triangle inequality
and diamond-distance contractivity give
\[
\begin{aligned}
e_{t_1}(\chan M)
&\leq\dd(\Theta_2[\chan F_{t_1}],\chan M)\\
&\leq\dd(\chan F_{t_1},\chan F_{t_2})
     +e_{t_2}(\chan M)\\
&=\tfrac12(t_2-t_1)+e_{t_2}(\chan M),
\end{aligned}
\]
where the last step uses the reference-family geometry.
The common optimal value makes this estimate valid for
both free-superchannel classes.

\paragraph{Computing the smoothed dilution cost.}
By Eq.~\eqref{eq:cost-error-equivalence}, a strength
\(t\) is feasible at tolerance \(\varepsilon\) exactly
when Eq.~\eqref{eq:fixed-strength-error-sdp} has value
at most \(\varepsilon\). Equivalently, one may replace
the objective by feasibility and set \(\lambda=\varepsilon\).
The feasible strengths form the closed interval
\([c_\varepsilon(\chan M),1]\).
If \(\varepsilon=0\), the spectral formula
\eqref{eq:cost-spectral} gives the exact cost directly.
If \(\varepsilon\geq\delta(\chan M)/2\), strength zero
is feasible. Otherwise, bisection on \([0,c(\chan M)]\)
with the fixed-strength SDP computes the left endpoint
to arbitrary prescribed accuracy in strength, given
an exact feasibility oracle. After \(k\) bisection steps,
the bracketing interval has length at most
\(2^{-k}c(\chan M)\).
In numerical implementations, solver tolerances must be
accounted for when classifying a trial strength as
feasible or infeasible; an unresolved numerical status
is not a certificate of infeasibility.
The bounds in Eq.~\eqref{eq:cost-bounds} can also be used
to tighten the initial interval.

The strength \(t\) is held fixed in each SDP: jointly
optimizing \(t\) and \(J'\) in the cone condition would
introduce the bilinear term \(tX'\). Thus the smoothed
cost is computed here by a one-dimensional search over
SDPs, not by claiming that this joint formulation is
itself an SDP. Bisection using only the profile constraint
\(f_{\chan M}(t)-t\leq2\varepsilon\) computes a lower
bound on the smoothed cost, not generally its exact
value, as Proposition~\ref{prop:profile-incompleteness}
demonstrates.

\paragraph{Comparison with state-pair dilution.}
For an equal-prior pair \((\rho,\bar\rho)\) let
\(d=\|\rho-\bar\rho\|_1/2<1\). Under a common CPTP map on the quantum
register alone, the minimum scaled error of
Ref.~\cite{SalzmannSD}
at \(t=1-1/M\) is
\[
 \frac{2e_t(\chan R_\rho)}{1-d}.
\]
Indeed, the trace distance of the two labelled ensembles averages
the two branch errors. In the unrestricted common map we may represent
the standard distributions in the phase basis. Conjugation averaging
then makes the errors equal without increasing their average
(Theorem~\ref{thm:disc-conversion} applied to preparations).
Conversely, any real processor attains equal errors on the two arms.
Thus the optimal numerator is \(e_t(\chan R_\rho)\), and the denominator
is the target's discrimination error \((1-d)/2\).
At \(d=1\) the scaled convention assigns zero to exact agreement
and infinity to any nonzero error.
In asymmetric channel-box dilution the second arm must be simulated
exactly~\cite{WangWildeChannelBoxes}. Here both conjugate
arms of the real simulator may have positive error.

\subsection{Proof of the approximate dilution bounds}
\label{app:noise-bounds}

In this subsection, we provide the complete proof of
Proposition~\ref{prop:dil-bounds}.
In particular, we establish the Lipschitz continuity
of the discrimination profile, derive the bounds on
the smoothed dilution cost, and characterize the
resource properties of the constructed family of
attenuated channels.
We also discuss the connection with binary statistical
deficiency and prove the exact characterization of
diamond-smoothed generalized robustness stated in
Corollary~\ref{cor:smoothed-robustness}.

\begin{proof}[Proof of Proposition~\ref{prop:dil-bounds}]
\noindent
\textbf{Lipschitz estimate and converse bounds.}
Let \(\chan N\) and \(\chan L\) be arbitrary channels
of the same type, including real channels.
For the priors \(p_x,q_x\) in
Eq.~\eqref{eq:discrimination-profile}, the reverse
triangle inequality gives
\[
\begin{aligned}
|f_{\chan N}(x)-f_{\chan L}(x)|
&\leq
\big\|
p_x(\chan N-\chan L)
-q_x(\conj{\chan N}-\conj{\chan L})
\big\|_\diamond\\
&\leq
(p_x+q_x)\|\chan N-\chan L\|_\diamond\\
&=2\dd(\chan N,\chan L).
\end{aligned}
\]
The second inequality follows from conjugation
invariance of the diamond norm
(Lemma~\ref{lem:diamond-conjugation}).
At \(x=0\), this estimate reduces to the
\(2\)-Lipschitz bound for the optimal distillation
strength,
\begin{equation}
|\delta(\chan N)-\delta(\chan L)|
\leq2\dd(\chan N,\chan L).
\label{eq:distillation-strength-lipschitz}
\end{equation}
This estimate holds without any nonzero-strength assumption.

For a real target, direct real implementation gives
\(e_t(\chan N)=c_\varepsilon(\chan N)=0\).
In the rest of the proof let \(d=\delta(\chan N)>0\)
and \(c=c(\chan N)\). By Corollary~\ref{cor:cost},
\(c\geq d>0\), so all divisions by \(c\) and \(d\)
below are legitimate.

Now suppose that \(\chan L\) is reachable from
\(\chan F_t\).
By Proposition~\ref{prop:profile-monotonicity} and
Eq.~\eqref{eq:reference-profile},
\[
f_{\chan L}(x)
\leq f_{\chan F_t}(x)
=\max\{t,x\}.
\]
Combining this inequality with the Lipschitz
estimate above yields
\[
2\dd(\chan N,\chan L)
\geq
f_{\chan N}(x)-\max\{t,x\}
\]
for every \(x\in[0,1]\).
Minimizing over all reachable channels and maximizing
over the prior bias gives
\begin{equation}
\begin{aligned}
2e_t(\chan N)
&\geq
\max_{0\leq x\leq1}
\bigl\{
f_{\chan N}(x)-\max\{t,x\}
\bigr\}\\
&=f_{\chan N}(t)-t.
\end{aligned}
\label{eq:best-profile-bound}
\end{equation}
The equality follows because
\(f_{\chan N}(x)-t\) is nondecreasing for \(x\leq t\),
whereas \(f_{\chan N}(x)-x\) is nonincreasing for
\(x\geq t\), by the \(1\)-Lipschitz property of the
profile with respect to the prior bias.
Thus, \(x=t\) is a maximizer, possibly one of several.

Since \(f_{\chan N}(t)\geq\max\{d,t\}\), we further obtain
\[
\frac{f_{\chan N}(t)-t}{2}
\geq\frac{(d-t)_+}{2}.
\]
This establishes both lower bounds in
Eq.~\eqref{eq:noise-bounds}.

We next derive the corresponding lower bounds on the
smoothed dilution cost.
By Eq.~\eqref{eq:cost-error-equivalence},
a reference strength \(t\) is feasible for dilution
within error \(\varepsilon\) if and only if
\(e_t(\chan N)\leq\varepsilon\).
The profile-based lower bound therefore implies
\[
e_t(\chan N)\leq\varepsilon
\quad\Longrightarrow\quad
f_{\chan N}(t)-t\leq2\varepsilon.
\]
Taking the minimum over feasible reference strengths
gives
\[
c_\varepsilon(\chan N)
\geq
\min\bigl\{
t\in[0,1]:
f_{\chan N}(t)-t\leq2\varepsilon
\bigr\}.
\]
Furthermore, since
\(f_{\chan N}(t)\geq\max\{d,t\}\),
every \(t\) satisfying the profile constraint must obey
\[
(d-t)_+\leq2\varepsilon,
\]
or equivalently,
\[
t\geq(d-2\varepsilon)_+.
\]
This establishes the first two inequalities in
Eq.~\eqref{eq:cost-bounds}.

The function \(f_{\chan N}(t)-t\) is continuous
and nonincreasing in \(t\).
Indeed, for \(t_2\geq t_1\), the \(1\)-Lipschitz
property gives
\[
f_{\chan N}(t_2)-f_{\chan N}(t_1)
\leq t_2-t_1.
\]
Consequently, the feasible set
\[
\bigl\{
t\in[0,1]:
f_{\chan N}(t)-t\leq2\varepsilon
\bigr\}
\]
is closed and contains \(1\), since
\(f_{\chan N}(1)=1\).
Its left endpoint can be computed numerically
by bisection on \(t\), evaluating the discrimination
profile at each step using the diamond-norm SDP in
Eq.~\eqref{eq:hp-diamond-sdp}. This procedure computes
the profile-based lower bound only; the exact smoothed
cost uses the feasibility test of Appendix~\ref{app:smoothing}.

\medskip
\noindent
\textbf{Constructive upper bounds.}
Using the conjugation-even and conjugation-odd maps
defined in
Eq.~\eqref{eq:channel-conjugation-decomposition},
consider the family of attenuated channels
\begin{equation}
\begin{aligned}
\chan N_u
&:=\chan N_{\mathrm r}+u\chan N_{\mathrm i}\\
&=\frac{1+u}{2}\chan N
+\frac{1-u}{2}\conj{\chan N},
\qquad u\in[0,1].
\end{aligned}
\label{eq:attenuated-channel-family}
\end{equation}
Each \(\chan N_u\) is CPTP because it is a convex
combination of two CPTP channels.
The corresponding Choi components satisfy
\[
X_{\chan N_u}=X_{\chan N},
\qquad
Y_{\chan N_u}=uY_{\chan N}.
\]
The spectral characterization of the exact dilution
cost in Eq.~\eqref{eq:cost-spectral} therefore gives
\[
\begin{aligned}
c(\chan N_u)
&=
\left\|
(X_{\chan N}^{+})^{1/2}
(uY_{\chan N})
(X_{\chan N}^{+})^{1/2}
\right\|_\infty\\
&=
u\left\|
(X_{\chan N}^{+})^{1/2}
Y_{\chan N}
(X_{\chan N}^{+})^{1/2}
\right\|_\infty\\
&=u c(\chan N).
\end{aligned}
\]
Since the conjugation-even component is unchanged,
the same Moore--Penrose pseudoinverse applies for
every \(u\), including when \(X_{\chan N}\) is singular.
This equality holds throughout \(u\in[0,1]\),
including both endpoints and the case \(c=1\).

By homogeneity of the diamond norm, we also have
\[
\begin{aligned}
\delta(\chan N_u)
&=
\frac12
\|\chan N_u-\conj{\chan N_u}\|_\diamond\\
&=
u\|\chan N_{\mathrm i}\|_\diamond\\
&=ud,
\end{aligned}
\]
and
\[
\begin{aligned}
\dd(\chan N,\chan N_u)
&=
\frac12\|\chan N-\chan N_u\|_\diamond\\
&=
\frac12(1-u)\|\chan N_{\mathrm i}\|_\diamond\\
&=\frac{(1-u)d}{2}.
\end{aligned}
\]
Consequently, the resource properties of the
attenuated channel family are summarized by
\begin{equation}
\begin{aligned}
c(\chan N_u)&=uc,\\
\delta(\chan N_u)&=ud,\\
\dd(\chan N,\chan N_u)&=\frac{(1-u)d}{2}.
\end{aligned}
\label{eq:attenuated-channel-properties}
\end{equation}

At fixed reference strength \(t\),
Theorem~\ref{thm:dilution} implies that \(\chan N_u\)
is reachable from \(\chan F_t\) if and only if
\[
uc\leq t.
\]
Since the simulation error decreases with \(u\),
the optimal choice within this constructed family is
\[
u=\min\{1,t/c\}.
\]
In particular, the constructed channel \(\chan L_t\)
in Eq.~\eqref{eq:constructive-dilution-channel}
is a member of the family in
Eq.~\eqref{eq:attenuated-channel-family},
obtained by setting
\(u=\lambda_t=\min\{1,t/c\}\).
This feasible choice gives
\[
\begin{aligned}
e_t(\chan N)
&\leq\dd(\chan N,\chan N_u)\\
&=\frac d2(1-t/c)_+,
\end{aligned}
\]
which proves the upper bound in
Eq.~\eqref{eq:noise-bounds}.

At fixed error tolerance \(\varepsilon\), the
distance constraint within the same family holds
if and only if
\[
\frac{(1-u)d}{2}\leq\varepsilon,
\]
or equivalently,
\[
u\geq(1-2\varepsilon/d)_+.
\]
Since \(c(\chan N_u)=uc\), the least exact dilution
cost within this family is attained at
\[
u=(1-2\varepsilon/d)_+.
\]
Consequently,
\[
\begin{aligned}
c_\varepsilon(\chan N)
&\leq c(\chan N_u)\\
&=c(1-2\varepsilon/d)_+,
\end{aligned}
\]
which establishes the upper bound in
Eq.~\eqref{eq:cost-bounds}.

Both parameter choices are optimal within the
constructed family of attenuated channels.
They need not, however, be optimal over all
possible approximating channels.

\medskip
\noindent
\textbf{Equality and boundary cases.}
If \(c=d>0\), the lower and upper bounds in
Eqs.~\eqref{eq:noise-bounds} and~\eqref{eq:cost-bounds}
coincide, giving
\[
e_t(\chan N)=\frac{(d-t)_+}{2},
\qquad
c_\varepsilon(\chan N)=(d-2\varepsilon)_+.
\]
Together with the real-channel case, this proves
Eq.~\eqref{eq:reversible-approximate-dilution}.

More generally, \(t\geq c\) permits exact synthesis,
whereas at \(t=0\) both error bounds give
\[
e_0(\chan N)=\frac d2.
\]
For \(\varepsilon\geq d/2\), the real midpoint
\(\chan N_{\mathrm r}\) already achieves the required
error with zero reference strength, so
\[
c_\varepsilon(\chan N)=0.
\]
At \(\varepsilon=0\), the middle minimum in
Eq.~\eqref{eq:cost-bounds} equals \(c\), by
Eq.~\eqref{eq:profile-strengths}.
For \(\varepsilon\geq d/2\), it equals zero
because \(f_{\chan N}(0)=d\).
This completes the proof.
\end{proof}

\paragraph{Connection with binary statistical deficiency.}
Equation~\eqref{eq:best-profile-bound} gives the
strongest lower bound obtained from pointwise
comparisons of the discrimination profiles together
with the Lipschitz estimate established above.
It does not imply, however, that these pointwise
constraints completely characterize the optimal
channel simulation error.

The normalization of this bound agrees with that of
the binary deficiency criterion for quantum statistical
experiments in
Ref.~\cite{JencovaBinary}.
For state experiments, dividing the trace-norm slack
\(2(1+u)\varepsilon\) by \(1+u\), with \(u=q_x/p_x\),
gives the normalized slack \(2\varepsilon\).

For a real channel simulator, each target probe
induces a common source probe and a common
postprocessing operation for the two conjugate
hypotheses.
Applying the corresponding testing bound to each
probe and then optimizing over all target probes
gives a necessary condition for approximate
channel simulation.
The same profile-based bound holds for \(\MRSC\)
because the reference reachable sets under \(\RSC\)
and \(\MRSC\) coincide.

As shown in Proposition~\ref{prop:profile-incompleteness},
even this optimized profile-based lower bound can
be strictly smaller than the actual channel
simulation error.
Thus, the complete family of biased binary
discrimination constraints need not be sufficient
to characterize approximate channel conversion.

\paragraph{Diamond-smoothed generalized robustness.}
The Lipschitz estimate and the attenuation construction
established above also yield an exact expression for
the diamond-smoothed generalized robustness.
This provides a concrete channel-level application of
the general smoothing framework introduced in
Ref.~\cite{LuoEpsilon}.

\begin{proof}[Proof of Corollary~\ref{cor:smoothed-robustness}]
By Proposition~\ref{prop:robustness},
\[
R_{\mathrm g}(\chan L)=\delta(\chan L)
\]
for every quantum channel \(\chan L\).
Let \(\chan L\in\CPTP(A)\) be any feasible channel
in Eq.~\eqref{eq:smoothed-robustness-definition},
i.e.,
\[
\dd(\chan L,\chan N)\leq\varepsilon.
\]
By the Lipschitz estimate in
Eq.~\eqref{eq:distillation-strength-lipschitz},
\[
\begin{aligned}
\delta(\chan L)
&\geq
\delta(\chan N)-2\dd(\chan L,\chan N)\\
&\geq
\delta(\chan N)-2\varepsilon.
\end{aligned}
\]
Together with the nonnegativity of the generalized
robustness, this implies
\[
R_{\mathrm g}(\chan L)
\geq
\bigl(\delta(\chan N)-2\varepsilon\bigr)_+.
\]
Minimizing over all feasible channels gives
\begin{equation}
R_{\mathrm g}^{\varepsilon}(\chan N)
\geq
\bigl(\delta(\chan N)-2\varepsilon\bigr)_+.
\label{eq:smoothed-robustness-lower-bound}
\end{equation}

For achievability, write \(d=\delta(\chan N)\).
If \(d=0\), then \(\chan N\) is real and is itself
a feasible channel with zero generalized robustness.
Thus,
\[
R_{\mathrm g}^{\varepsilon}(\chan N)=0.
\]

Suppose now that \(d>0\).
Consider the attenuated channel family in
Eq.~\eqref{eq:attenuated-channel-family},
and choose
\[
u=(1-2\varepsilon/d)_+.
\]
By Eq.~\eqref{eq:attenuated-channel-properties},
\[
\begin{aligned}
\dd(\chan N,\chan N_u)
&=\frac{(1-u)d}{2}\\
&=\min\{\varepsilon,d/2\}\\
&\leq\varepsilon.
\end{aligned}
\]
Hence, \(\chan N_u\) is feasible for the smoothing
optimization.
Its generalized robustness is
\[
\begin{aligned}
R_{\mathrm g}(\chan N_u)
&=\delta(\chan N_u)\\
&=ud\\
&=(d-2\varepsilon)_+.
\end{aligned}
\]
Therefore,
\[
R_{\mathrm g}^{\varepsilon}(\chan N)
\leq R_{\mathrm g}(\chan N_u)
=(d-2\varepsilon)_+.
\]
Combining this upper bound with
Eq.~\eqref{eq:smoothed-robustness-lower-bound}
proves
\[
R_{\mathrm g}^{\varepsilon}(\chan N)
=
\bigl(\delta(\chan N)-2\varepsilon\bigr)_+.
\]
The equality
\[
R_{\mathrm g}^{\varepsilon}(\chan N)
=
\bigl(R_{\mathrm g}(\chan N)-2\varepsilon\bigr)_+
\]
then follows directly from
Proposition~\ref{prop:robustness}.

Finally, for \(d>0\), combining the exact expression
for \(R_{\mathrm g}^{\varepsilon}(\chan N)\)
with the first two inequalities in
Eq.~\eqref{eq:cost-bounds} yields
\[
\begin{aligned}
R_{\mathrm g}^{\varepsilon}(\chan N)
&=(d-2\varepsilon)_+\\
&\leq
\min\bigl\{
t\in[0,1]:
f_{\chan N}(t)-t\leq2\varepsilon
\bigr\}\\
&\leq c_\varepsilon(\chan N).
\end{aligned}
\]
For \(d=0\), the target channel is real,
\(f_{\chan N}(t)=t\) for every \(t\in[0,1]\),
and all three quantities vanish.
This proves
Eq.~\eqref{eq:smoothed-robustness-cost-hierarchy}
and completes the proof.
\end{proof}

\subsection{Embedding, quantitative smoothed-cost bounds, and the qutrit variant}
\label{app:profile-details}

We retain the notation \(d,s,z,H,a,b,\psi_d,W,\varepsilon_*\)
from the proof of Proposition~\ref{prop:profile-incompleteness}.
We establish invariance under real isometric embedding,
provide an explicit lower bound on the smoothed cost of
\(\chan B\), and describe a smaller-output-dimension variant.

\paragraph{Real isometric embedding.}
Let \(V:\mathcal H\to\mathcal K\) be an isometry with real
matrix entries in the fixed bases, and write
\(\widetilde\rho=V\rho V^\dagger\). Then
\begin{equation}
 e_t(\chan R_{\widetilde\rho})=e_t(\chan R_\rho),
 \qquad t\in[0,1].
\label{eq:profile-embedding-invariance}
\end{equation}
Indeed, applying the real embedding channel to any optimal
approximation to \(\rho\) preserves reachability and the
trace distance. Hence the left-hand side is no larger than
the right-hand side.
Conversely, define the real recovery channel
\begin{equation}
 \chan C(X)=V^\dagger XV+
 \tr[(\opid_{\mathcal K}-VV^\dagger)X]\proj0,
\label{eq:profile-embedding-recovery}
\end{equation}
where \(\ket0\) is a fixed real basis vector of \(\mathcal H\).
To see this explicitly, extend the real orthonormal
columns of \(V\) to a real orthonormal basis of \(\mathcal K\).
If \(\{\ket{q_k}\}_k\) is the resulting basis of the
orthogonal complement of \(\operatorname{ran}V\), the
map has real Kraus operators \(V^\dagger\) and
\(\ket0\bra{q_k}\), whose squared products sum to
\(VV^\dagger+\sum_k\proj{q_k}=\opid_{\mathcal K}\).
It is therefore CPTP and real. Moreover,
\(\chan C(V\rho V^\dagger)=\rho\).
Applying \(\chan C\) to an optimal approximation to
\(\widetilde\rho\) preserves reachability and contracts the
trace distance, proving the reverse inequality.
The equality holds for both free-superchannel classes,
since real postprocessing is permitted and both classes
are closed under composition on matching types.
In particular, the five-dimensional simulator cannot
improve the pure-state preparation error by using the
additional output levels. By Eq.~\eqref{eq:cost-error-equivalence},
the smoothed preparation costs are also invariant under such
an embedding, including at zero error.

\paragraph{Quantitative lower bound on the smoothed cost.}
The proof of Proposition~\ref{prop:profile-incompleteness}
already gives \(c_{\varepsilon_*}(\chan A)=s\) and
\(c_{\varepsilon_*}(\chan B)>s\).
Here we derive an explicit certificate for the latter.
If \(e_t(\chan B)\leq\varepsilon_*\), the CQ maximum
formula, embedding invariance, and the support function
in Eq.~\eqref{eq:profile-support} imply
\[
 \frac{d^2+sz^2-\sqrt{d^2t^2+s^2z^2}}{2H}
 \leq\varepsilon_*.
\]
Since \(2H\varepsilon_*=H(H-s)\), rearrangement gives
\[
\begin{aligned}
 \sqrt{d^2t^2+s^2z^2}
 &\geq d^2+sz^2-H(H-s)\\
 &=s[H+(1-s)z^2].
\end{aligned}
\]
The strict gap in Eq.~\eqref{eq:profile-gap} implies that
the right-hand side is strictly larger than \(s\), which
is the value of the left-hand side at \(t=s\).
Both sides are nonnegative. Squaring and solving for the
nonnegative strength \(t\) yields
\begin{equation}
 c_{\varepsilon_*}(\chan B)\geq
 \frac{s}{d}\sqrt{[H+(1-s)z^2]^2-z^2}>s.
\label{eq:profile-cost-gap}
\end{equation}
The radicand is strictly greater than
\(1-z^2=d^2>0\), so the bound is well defined.
Since strength one permits exact preparation, the
necessary inequality preceding Eq.~\eqref{eq:profile-cost-gap}
also holds at \(t=1\), ensuring that its lower bound
does not exceed one.

\paragraph{Numerical example and evaluation of the error curves.}
For \(d=s=1/5\), we have
\[
 H=\frac7{25},\qquad a=\frac25,\qquad b=\frac9{10},\qquad
 (w_0,w_1,w_2)=\left(\frac25,\frac12,\frac1{10}\right).
\]
The common profile and the exact error of \(\chan A\) are
\[
 g_{1/5,1/5}(x)=
 \begin{cases}
 \frac15+\frac25x,&0\leq x\leq\frac15,\\
 \frac1{10}+\frac9{10}x,&\frac15\leq x\leq1,
 \end{cases}
\]
\begin{equation}
 e_t(\chan A)=
 \begin{cases}
 \frac1{10}-\frac3{10}t,&0\leq t\leq\frac15,\\
 \frac1{20}(1-t),&\frac15\leq t\leq1.
 \end{cases}
\label{eq:profile-numeric-error-A}
\end{equation}
For \(\varepsilon_*=1/25\), the analytic certificates give
\[
\begin{aligned}
 e_{1/5}(\chan A)&=\frac1{25},&
 e_{1/5}(\chan B)&\geq\frac2{35},\\
 c_{1/25}(\chan A)&=\frac15,&
 c_{1/25}(\chan B)&\geq\frac{\sqrt{2161}}{125}.
\end{aligned}
\]

To compute the exact error of the pure-state branch,
use Eq.~\eqref{eq:profile-phase-error-equivalence} with
\(\theta_d=\arcsin d\). The scalar equation
\eqref{eq:phase-lagrange-equation} becomes
\[
 \frac{z^2}{(1+\lambda)^2}
 +\frac{t^2d^2}{(t^2+\lambda)^2}=1,
 \qquad 0<t<1.
\]
Its unique positive solution gives the projected coordinates
\((z/(1+\lambda),t^2d/(t^2+\lambda))\), as in
Eq.~\eqref{eq:phase-optimal-multiplier}. The exact error
of \(\chan B\) is then obtained by taking the maximum
in Eq.~\eqref{eq:profile-exact-error-B}. At the endpoints,
\(e_0(\chan B)=d/2\) and \(e_1(\chan B)=0\).
Evaluating the scalar equation at \(t=1/5\), and locating
the left endpoint of the feasible interval
\(\{t:e_t(\chan B)\leq1/25\}\) by bisection, gives
\[
\begin{aligned}
 e_{1/5}(\chan B)&\approx0.0677525190,\\
 c_{1/25}(\chan B)&\approx0.3729251124.
\end{aligned}
\]
These numerical values illustrate the exact inequalities
certified analytically above. Figure~\ref{fig:profile-costs}
evaluates the common profile, the pure-state profile,
and the exact error formulas for both channels and the
pure-state branch.

\paragraph{A qutrit-to-qutrit variant.}
Return to arbitrary \(0<d,s<1\) and define the qutrit states
\begin{equation}
 \rho_L=(1-a)\tau_{d/(1-a)}\oplus a,\qquad
 \rho_R=(1-b)\tau_1\oplus b,
\label{eq:profile-qutrit}
\end{equation}
where the final scalar block in each state is the real
flag on \(\ket2\).
Strict convexity gives \(H<d+(1-d)s\), so \(a<1-d\).
Moreover, \(H>s\) implies \(d/(1-a)>s\).
Thus \(s<d/(1-a)<1\), and both states are well defined.
Define two qutrit-to-qutrit CQ channels by
\[
\begin{aligned}
 \chan A'(X)&=(X_{00}+X_{22})\rho_L+X_{11}\rho_R,\\
 \chan B'(X)&=X_{00}\rho_L+X_{11}\rho_R
                  +X_{22}(\psi_d\oplus0).
\end{aligned}
\]
By Eq.~\eqref{eq:profile-flagged-error},
\[
 f_{\rho_L}(x)=\max\{x,d+ax\},\qquad
 f_{\rho_R}(x)=1-b+bx.
\]
The two affine functions \(d+ax\) and \(1-b+bx\)
intersect at \(x=s\), and their slopes satisfy \(a<b\).
Hence their maximum equals \(g_{d,s}(x)\), as defined
in Eq.~\eqref{eq:profile-common-envelope}. Because
\(1-b+bx\geq x\) on \([0,1]\), taking the additional
maximum with \(x\) does not change this envelope.
Strict convexity of \(h_d\) gives \(g_{d,s}\geq h_d\). The CQ formula therefore gives
\(f_{\chan A'}=f_{\chan B'}=g_{d,s}\).
The two channels have exact strengths \(\delta=d\) and
\(c=1\). Moreover, using the CQ and flagged-state
error formulas, together with embedding invariance,
\[
\begin{aligned}
 e_t(\chan A')&=\frac{g_{d,s}(t)-t}{2},\\
 e_t(\chan B')&=\max\left\{e_t(\chan A'),
                         e_t(\chan R_{\psi_d})\right\}.
\end{aligned}
\]
Hence both error curves, and consequently both smoothed
cost curves, agree with those of the respective
five-dimensional constructions. In fact, the general CQ
maximum formula in Eq.~\eqref{eq:profile-cq-max} and
Eq.~\eqref{eq:cost-error-equivalence} imply
\begin{equation}
c_\varepsilon(\chan T)=\max_j c_\varepsilon(\chan R_{\rho_j})
\label{eq:profile-cq-cost-max}
\end{equation}
for any CQ channel \(\chan T(X)=\sum_j X_{jj}\rho_j\)
in the computational basis: a strength is feasible
precisely when it is feasible for every output branch. In particular, the strict
error and cost separations persist at \(s\) and
\(\varepsilon_*\), respectively.

Routing input label \(2\) to \(0\) and leaving labels
\(0,1\) unchanged realizes \(\chan A'\) from \(\chan B'\)
by real preprocessing. The reverse conversion is
impossible even under \(\MRSC\), by the same error
monotonicity argument as in the proposition.
This variant reduces the output dimension from five
to three at the expense of one additional input label.

\end{document}